\documentclass[a4paper,11pt]{article}
\pdfoutput=1
\usepackage{jheppub}
\usepackage[utf8]{inputenc}
\usepackage{amsmath,amssymb,amsfonts}
\usepackage{bm}
\usepackage{microtype}
\usepackage{xcolor}
\microtypesetup{expansion=false}

\newcommand{\mucore}{\mu_{\mathrm{core}}}

\newcommand{\rstar}{r_\star}
\newcommand{\Rws}{\mathcal{R}_{\mathrm{ws}}}

\definecolor{hkteal}{rgb}{0,0.45,0.45}
\definecolor{sjlmag}{rgb}{0.75,0,0.6}

\definecolor{blue}{rgb}{0,0,0.5}

\title{\boldmath Effective Field Theory of Global Axion Strings\\[0.3em]
I. Derivation of the Worldsheet Action}

\author[a]{Heejoo Kim}
\author[a,b]{and Seung J. Lee}

\affiliation[a]{Quantum Universe Center, KIAS, Seoul 02455, Korea}
\affiliation[b]{School of Physics, KIAS, Seoul 02455, Korea}

\abstract{
For a global axion string of unit winding, the classical action of a complex scalar field is written as the sum of a worldsheet action and a bulk action for the Kalb--Ramond field. The solutions inside and outside a tube surrounding the string are matched at its surface. The radius $r_\star$ of the tube plays the role of a factorisation scale. We give a local prescription for subtracting the singular part of the string's own field, which defines the regular field acting on the string. Matching the dipole harmonic, which contains the translational zero modes of the straight string, requires treating the string position as a collective coordinate. To first order in the extrinsic curvature and in gradients of the regular axion field, we obtain the Nambu--Goto--Kalb--Ramond equation of motion. With the logarithm in the singular part of the axion field written as $\ln(r/r_\star)$, the tension entering this equation equals the energy per unit length of a straight string inside a cylinder of radius $r_\star/e$ up to power corrections. Its dependence on $r_\star$ cancels against that of the force exerted by the regular field. Once the prescription for the force is specified, the constant accompanying the logarithm in the tension can no longer be adjusted independently. We derive the worldsheet action through second order and show that no independent rigidity term remains in four space-time dimensions. For an unexcited core, the leading finite-width corrections are described by two operators proportional to the squares of the normal and tangential derivatives of the regular axion field, respectively. Integrating out the bulk axion field in the presence of several strings would yield their mutual interactions and provide a starting point for studying the evolution of string networks, which we leave to future work.
}

\begin{document}

\maketitle

\section{Introduction}
\label{sec:intro}
Axions radiated by global strings can account for an appreciable fraction of the dark matter in the Universe if the Peccei--Quinn symmetry is broken after inflation~\cite{Davis:1986,Davis:1989,Vilenkin:1994,Hindmarsh:1995}. A quantitative estimate of this fraction requires a calculation of the spectrum of axions emitted during the evolution of the string network. Such a calculation is complicated by the very large disparity between the width of a string and the Hubble radius at the time of the QCD transition. Denoting by $m_s$ the mass of the radial excitation of the Peccei--Quinn field and by $H$ the Hubble parameter, one finds that $\ln(m_s/H)\approx 70$ at this time. In numerical simulations of the underlying field theory one typically reaches values of this logarithm of order 8 or 9. There is considerable disagreement as to how the results of these simulations should be extrapolated to the physically relevant region. This accounts for much of the spread in the values of the axion mass obtained by requiring that axions make up the dark matter in the Universe~\cite{Gorghetto:2018,Gorghetto:2021,Buschmann:2022,Saikawa:2024,Benabou:2024,Hindmarsh:2019csc,Correia:2025,Klaer:2020}.

It is instructive to recall how the large logarithm enters the calculation of the energy of a single, straight string. Consider a string of unit winding and denote by $\eta$ the vacuum expectation value of the modulus of the complex scalar field. At distances $r\gg 1/m_s$ from the string the energy density is given, to a very good approximation, by $\eta^2/r^2$. Hence the contribution to the energy per unit length from an annulus $r_1<r<r_2$ is $2\pi\eta^2\ln(r_2/r_1)$. It depends only on the ratio of the two radii~\cite{Davis:1986,Hagmann:1991,Battye:1994}. The energy in question is the gradient energy of the phase of the scalar field, i.e., of the axion field.

Suppose now that we wish to calculate the motion of a circular string loop of radius $L$. What value of the string tension should be used in this calculation? It would appear natural to include in the tension the energy of the axion field out to a distance of order $L$ from the string. Even if the energy density of the straight string were known exactly, such a prescription would leave undetermined the constant accompanying the large logarithm $\ln(m_s L)$. The same axion field also exerts a force on the string. A prescription for calculating the tension must therefore be accompanied by a prescription for calculating this force.

At large distances a global string can be described by a Nambu--Goto action supplemented by a coupling to an antisymmetric tensor field, the Kalb--Ramond field, which is dual to the axion field~\cite{Kalb:1974,Lund:1976,Lee:1993}. The renormalisation of the string tension due to the interaction of the string with its own field has been studied extensively in this formalism~\cite{Dabholkar:1990,Battye:1994,Battye:1995,Battye:1996,Buonanno:1998}. A closely related problem arises in the effective theory of vortex lines in fluids and superfluids~\cite{Horn:2015}. Recently, the predictions of the Kalb--Ramond theory for the motion of string loops have been compared with numerical solutions of the field equations of the underlying scalar theory~\cite{Kaltschmidt:2026,Battye:2026b}. One goal of the present paper is to derive the equation of motion of a Nambu--Goto string with a Kalb--Ramond coupling by matching the two theories. In the process we will obtain expressions for both the tension and the force, including the finite terms accompanying the logarithms. A second goal is to calculate the leading corrections to the effective action due to the finite width of the string.

In studies of domain walls and local strings a useful starting point for the calculation of power corrections is to evaluate the action on the static solution expressed in coordinates adapted to the curved defect~\cite{Gregory:1988,Anderson:1997,BlancoPillado:2025,Aurrekoetxea:2026}. Expanding the volume element in powers of the extrinsic curvature, one encounters moments of the transverse energy density. For a global string the zeroth moment is logarithmically divergent. The higher moments are power divergent. For instance, cutting off the radial integration at a distance $L$, one finds that the second moment is of order $\eta^2 L^2$. Multiplying this result by two powers of the curvature, each of order $1/L$, one obtains a contribution of order $\eta^2$, however large the radius of curvature may be. This result is readily traced to the region $r\sim L$, where the expansion in powers of $r/L$ breaks down. In this region the phase of the scalar field must be determined by solving its equation of motion.

In this paper we use methods of effective field theory to separate the contributions from the two distance scales. We surround the worldsheet of the string by a tube of radius $\rstar$, chosen such that
\begin{equation}
    \frac{1}{m_s}\ll\rstar\ll L\,,
\end{equation}
where $L$ now denotes a typical length scale over which the geometry of the string or the ambient axion field varies. We expand in $\rstar/L$, counting the extrinsic curvature and the gradients of the ambient axion field at the string as first-order quantities.

Inside the tube we expand the complex scalar field about the solution for a straight string. Outside the tube we integrate out the radial excitation and describe the phase in terms of the Kalb--Ramond field $B$. Extending the bulk action to all of space and including the compensating subtraction in the worldsheet action, we obtain the decomposition
\begin{equation}
    \label{eq:intro split}
    S=\Gamma_{\rm w.s.}+S_{\rm bulk}\,.
\end{equation}
This rewriting of the action is exact. Approximations enter when we integrate out the radial excitation outside the tube and when we expand the two terms in~\eqref{eq:intro split}. The radius $\rstar$ plays the role of a factorisation scale. Its choice affects both the coefficients in the worldsheet action and the definition of the field acting on the string.

The Kalb--Ramond field produced by the string is singular on the worldsheet. In a neighbourhood of the string we separate the phase into a singular part, determined locally by the string, and a regular part, which is analytic at the position of the string. We denote the Kalb--Ramond field corresponding to the latter by $B_{\rm reg}$. It is the independent bulk field in the effective theory. Let $\bar{\vartheta}_1^i$ and $\bar{\mathcal{J}}_a$ denote the normal and tangential derivatives of the regular part of the phase, respectively, evaluated on the worldsheet.

An important step in the matching concerns the dipole term in the angular expansion of the fields inside the tube. A translation of the straight string gives rise to a zero mode in precisely this channel. Using a Wronskian relation we show that, for a prescribed string position, a solution regular at the origin cannot in general be matched to a given $\bar{\vartheta}_1^i$. Treating the position of the string as a collective coordinate introduces a term proportional to the translation mode in the field equations. Matching fixes its coefficient. We will show that the variation of the action under a displacement of the string is proportional to this coefficient. Setting it equal to zero gives
\begin{equation}
    \label{eq:intro eom}
    \big[\mucore(\rstar)-2\pi\eta^2\big]\,\kappa^i=4\pi\eta^2\,\tilde{\bar{\vartheta}}_1^i\,,
    \qquad
    \mucore(\rstar)=2\pi\eta^2\big[\ln(m_s\rstar)+0.0343\big]\,
\end{equation}
to first order in $\rstar/L$, for a string of unit winding. Here $\kappa^i$ is the trace of the extrinsic curvature in the $i$th normal direction, and the tilde denotes a rotation by $90^\circ$ in the normal plane. The second relation gives the energy per unit length of the straight string inside the tube for a quartic scalar potential, up to power corrections in $1/(m_s\rstar)$~\cite{Kaltschmidt:2026,Battye:2026b}.

Note that the coefficient of $\kappa^i$ in~\eqref{eq:intro eom} differs from this energy by $-2\pi\eta^2$. This includes a contribution of the axion field outside the tube distorted by the curvature of the string. To the accuracy indicated above one could equally well write this coefficient as $\mucore(\rstar/e)$. It would be incorrect, however, to conclude that the energy of the straight string should be cut off at a preferred distance $\rstar/e$. A change in $\rstar$ induces a change in the regular part of the axion field, which compensates the change in the coefficient of $\kappa^i$.

Our result for the worldsheet action through second order in $\rstar/L$ takes a particularly simple form if we use the lowest-order equation of motion to eliminate redundant operators. Omitting terms involving excitations of the internal modes, the radial excitations localised near the core, we find
\begin{equation}\label{eq:intro action}
\begin{split}
    \Gamma_{\rm w.s.}
    &=-\frac{2\sqrt{2}\,\pi\eta}{D!}
      \int d^D\!\sigma\,\epsilon^{a_1\cdots a_D}\frac{\partial X^{\mu_1}}{\partial\sigma^{a_1}}\cdots\frac{\partial X^{\mu_D}}{\partial\sigma^{a_D}}B_{{\rm reg}\,\mu_1\cdots\mu_D}
      \\[3pt]
    &\quad-\int d^D\!\sigma\,\sqrt{-\gamma}\,
      \big(\mu_c+\mu_{\mathcal{R}}\,\mathcal{R}
      +\mu_\parallel\,\gamma^{ab}\bar{\mathcal{J}}_a\bar{\mathcal{J}}_b
      +\mu_\perp\,\bar{\vartheta}_{1\,i}\bar{\vartheta}_1^i\big)\,.
\end{split}
\end{equation}
Here $X^\mu(\sigma)$ specifies the embedding of the $D$-dimensional worldsheet, $\gamma_{ab}$ is its induced metric and $\mathcal{R}$ the corresponding Ricci scalar. For a string in four space-time dimensions $D=2$. The four coefficients in the second line can be expressed in terms of the radial profile of the static vortex. Several features of this result deserve comment.

\begin{itemize}
\item The normalisation of the first term in~\eqref{eq:intro action} is fixed by the winding of the phase. For winding number $n$ the charge is $2\sqrt{2}\,\pi n\eta$, independently of the shape of the string and of the structure of its core. This result is exact to all orders in both $\rstar/L$ and $1/(m_s\rstar)$.

\item Of the three terms quadratic in the mean curvature and the normal derivative of the regular part of the phase, only one is independent. We have chosen to eliminate the two terms involving $\kappa^i$ by means of~\eqref{eq:intro eom}. The same result can be obtained by a redefinition of the position of the string. Moreover, for $D=2$ the integral of the curvature scalar is a topological invariant up to boundary terms. Hence the only new coefficients entering the local equations of motion at this order are $\mu_\parallel$ and $\mu_\perp$.

\item The cancellation of the dependence on $\rstar$ is particularly instructive in the case of $\mu_\perp$. In order to establish this cancellation one must combine contributions from the bulk action with those from both lines of~\eqref{eq:intro action}. We derive a differential equation for $\mu_\perp$, including the first power correction of relative order $1/(m_s\rstar)^2$. Its solution involves a single integration constant, which depends on the core profile.
\end{itemize}

We begin in Section~\ref{sec:global string and adaptive coord} with a discussion of the straight string solution and the choice of coordinates in the vicinity of a curved string. In Sections~\ref{sec:dual description} through \ref{sec:worldsheet and bulk actions} we introduce the dual description of the axion field, discuss the internal modes of the string and derive~\eqref{eq:intro split}. The matching of the solutions inside and outside the tube is discussed in Sections~\ref{sec:fields inside the tube} through \ref{sec:power counting}. In particular, we show that a calculation of the worldsheet action to order $N$ in $\rstar/L$ requires the solution inside the tube only to order $N-1$. In Section~\ref{sec:string eom} we derive the equation of motion of the string and show explicitly how the dependence on $\rstar$ cancels. In Section~\ref{sec:ws action second order} we use the first-order solution to calculate the worldsheet action to second order and study the scale dependence of $\mu_\perp$. Technical details of the derivations are collected in the Appendices. Readers primarily interested in the results for the motion of the string may wish to read Section~\ref{sec:tubular neighbourhood} and then proceed to Sections~\ref{sec:string eom} and \ref{sec:reduction}.

Our analysis is classical and refers to a single string of unit winding in flat space-time. Extending it to strings of winding number $n\geq2$ would require additional collective coordinates describing the splitting of the multiple zero of the scalar field (Section~\ref{sec:translation term}). In the bulk action we retain the first correction of order $1/m_s^2$ and neglect relative corrections of order $(m_s\rstar)^{-4}$ in the matching. We have checked the cancellation of the dependence on the matching radius explicitly only for the equation of motion~\eqref{eq:intro eom} and for the terms determining the scale dependence of $\mu_\perp$.


\section{The global string in adaptive variables}
\label{sec:global string and adaptive coord}
\subsection{String from field theory}\label{sec:string from field theory}

Here we consider formulating an effective action for a global topological string carrying a massless scalar radiation field arising in a field theory
\begin{equation}\label{eq:complex field theory action}
    S=-\int \sqrt{-g}\,d^{4}\!x\left(\partial_\mu\phi^*\partial^\mu\phi+V(\phi,\phi^*)\right)
\end{equation}
of a complex scalar field $\phi$ with a $U(1)$-symmetric potential such as
\begin{equation}\label{def:example V}
    V(\phi,\phi^*)=\frac{\lambda}{2}\left(|\phi|^2-\eta^2\right)^2~.
\end{equation}

A global string corresponds to configurations in which the phase of the field, $\theta(x)\equiv \arg\phi(x)$, winds by $2\pi n$ ($n$ being a nonzero integer) around a given spatial line. At the core of the string, the field $\phi$ must vanish, while away from the core the phase $\theta$ acts as a well-defined massless degree of freedom. Although the action~\eqref{eq:complex field theory action} also contains the radial mode $|\phi|$, this mode is heavy and typically remains near its vacuum value $\eta$ far from the string, so only the phase degree of freedom contributes to the long-distance dynamics. For the following, we assume a generic potential $V(\phi,\phi^*)\equiv V(|\phi|^2)$ with the $U(1)$ symmetry, $V'(\eta^2)=0$ and $V''\!(\eta^2)>0$ so the stable vacuum lies at $|\phi|^2=\eta^2$, and $V\!(\eta^2)=0$. Also we work in a general $(D+2)$-dimensional spacetime with metric $g_{\mu\nu}={\rm diag}(-1,1,\cdots,1)$.

A static straight string has a field profile $\phi$ satisfying the equation of motion written in the Cartesian coordinates $u\equiv(u^1,u^2)$ normal to the string as
\begin{equation}\label{eq:straight string equation}
    -\delta^{ij}\frac{\partial^2}{\partial u^i\partial u^j}\phi+\frac{\partial V}{\partial \phi^*}(\phi,\phi^*)=0~.
\end{equation}

With $r$ and $\varphi$ denoting the radial distance from the string and a polar angle around it, we take the static straight string of winding number $n$ to be the vortex profile with uniform winding, $\phi=F(r)\,e^{i(n\varphi+\theta_{\rm V})}$, for some constant phase $\theta_{\rm V}$ and a real radial profile $F(r)$. Since $\Theta\equiv n\varphi$ solves $\nabla^2\Theta=0$, any other phase configuration with the same winding and the same $F$ adds energy. For such a field configuration, Eq.~\eqref{eq:straight string equation} becomes
\begin{equation}\label{eq:vortex eq - F(r)}
    \left[-\frac{d^2}{dr^2}-\frac{1}{r}\frac{d}{dr}+\frac{n^2}{r^2} + V'(F^2)\right]F=0~.
\end{equation}
The profile $F$ interpolates between $F=0$ at $r=0$ and $F=\eta$ as $r\rightarrow\infty$ (appendix~\ref{app:coreprofile}). The profile tending to the vacuum $\eta$ at $r\rightarrow\infty$ can be expanded as
\begin{equation}\label{def:F profile expansion}
\begin{split}
    F=&\,\sum_{p=0}^{\infty}\frac{f_p}{(m_s^2r^2)^{p}}\qquad(f_0\equiv\eta)\\[3pt]
    =&\,\eta\left[1-\frac{n^2}{(m_sr)^2}-\frac{n^2\left(\left(8+n^2\right)V''\!(\eta^2)+2n^2V^{(3)}\!(\eta^2)\,\eta^2\right)}{2V''\!(\eta^2)\,(m_sr)^4}+\mathcal{O}\!\left(\frac{1}{(m_sr)^{6}}\right)\right]~,
\end{split}
\end{equation}
where $m_s^2\equiv 2\eta^2V''\!(\eta^2)$ is the squared mass of perturbations of the norm $|\phi|$ around the vacuum $\eta$. Near $r=0$, we have
\begin{equation}\label{eq:F small r}
    F=c_{\rm V}\,r^n\left(1+\frac{V'(0)}{4(n+1)}\,r^2+\mathcal{O}(r^4)\right)~,\qquad c_{\rm V}\neq0~.
\end{equation}

\subsection{Adaptive coordinates and variables}\label{sec:adaptive coord and variables}

The effective action for the string is obtained by integrating out the field profile along the co-dimensions. To separate the coordinates along the string worldsheet from those spanning the transverse directions, we introduce adaptive coordinates. In $(D+2)$-dimensional spacetime, a topological string worldsheet is a $D$-dimensional submanifold on which the complex scalar field $\phi$ vanishes and its phase $\arg\phi$ winds by integer multiples of $2\pi$ around. We parametrise the worldsheet as $X^\mu(\sigma)$, with $\sigma=(\sigma^1,\cdots,\sigma^D)$. Then, the tangent vectors ${e_a}^\mu \equiv \partial X^\mu / \partial \sigma^a$, and a set of space-like normal vectors ${n_i}^\mu(\sigma)$ ($i=1,2$) orthogonal to the tangent space set a natural adaptive coordinate system. Such a system exists because a codimension-two orientable manifold embedded in a flat space has a trivial normal bundle. We let the normal vectors form an orthonormal frame $g_{\mu\nu} {n_i}^\mu {n_j}^\nu = \delta_{ij}$. Locally, in the vicinity of the string within a $\sim$ curvature radius $\Rws$ of the worldsheet, we assign a point $x^\mu$ the adaptive coordinates $\zeta^A\equiv(\sigma^1,\cdots,\sigma^D,u^1,u^2)$ via a coordinate transformation $x^\mu \leftrightarrow \zeta^A$
\begin{equation}\label{eq:coord. transform around CS}
    x^\mu=X^\mu(\sigma)+u^1\,{n_1}^\mu(\sigma)+u^2\,{n_2}^\mu(\sigma)~.
\end{equation}
For a treatment of the adaptive coordinates, we set the index conventions: Lower Latin indices $a,b,c,\ldots$ run from $1$ to $D$ and label directions tangent to the string worldsheet; Lower Latin indices $i,j,k,\ldots$ label the normal-frame basis vectors ${n_i}^\mu$ and are either $1$ or $2$; capital Latin indices $A,B,C,\ldots$ run from $1$ to $D+2$, with $A=1,\cdots,D$ corresponding to $a=1,\cdots,D$ and $A=D+1,\,D+2$ corresponding to $i=1,\,2$. The indices $a,b,c,\ldots$ are raised and lowered by the worldsheet metric $\gamma_{ab} \equiv g_{\mu\nu} {e_a}^\mu {e_b}^\nu$, the indices $i,j,k,\ldots$ are raised and lowered by $\delta_{ij}$, and the indices $A,B,C,\ldots$ are raised and lowered by the spacetime metric $G_{AB}\equiv g_{\mu\nu}(\partial x^\mu/\partial\zeta^A)(\partial x^\nu/\partial\zeta^B)$ in the adaptive coordinate. The effective action is obtained by rewriting the field-theory action in terms of the adaptive coordinates $\zeta^A$ and subsequently performing the integration over the transverse coordinates $u^i$.

We write a general field configuration $\phi=R\,e^{i(\Theta+\vartheta)}$ around a string of winding number $n$ using $\Theta\equiv n\varphi$ and single-valued real fields $R(\sigma,u)$ and $\vartheta(\sigma,u)$. Here we introduce polar coordinates $(r,\varphi)$ defined at each $\sigma$ with $u\equiv r\,(\cos\varphi,\sin\varphi)$. The action in the adaptive coordinates takes the form (appendix~\ref{app:adaptive coord. geo.})
\begin{equation}\label{eq:complex phi action in R theta}
\begin{split}
    S=-\int d^D\!\sigma\sqrt{-\gamma}\int d^2\!u\,\mathcal{D}&\,\left\{
    G^{ab}\,\mathfrak{D}_aR\,\mathfrak{D}_bR+\delta^{ij}\frac{\partial R}{\partial u^i}\frac{\partial R}{\partial u^j}+V(R^2)\right.\\[3pt]
    &\qquad\left.+R^2\,G^{ab}\mathcal{J}_a\mathcal{J}_b+R^2\,\delta^{ij}\left(\frac{\partial\vartheta}{\partial u^i}+n\frac{\partial\varphi}{\partial u^i}\right)\left(\frac{\partial\vartheta}{\partial u^j}+n\frac{\partial\varphi}{\partial u^j}\right)
    \right\}~,
\end{split}
\end{equation}
where
\begin{equation}\label{def:J_a}
    \mathcal{J}_a \equiv\mathfrak{D}_a\vartheta-n\Omega_a~.
\end{equation}
Here $\gamma$ is the determinant of the worldsheet metric $\gamma_{ab}(\sigma)$ and $\mathcal{D}(\sigma,u)=\det(\mathbf{1}+u\cdot\mathbf{K})$ is the Jacobian determinant of Eq.~\eqref{def:mathcalD}, with $\mathbf{K}_i$ the extrinsic curvature along the normal ${n_i}^\mu$ (appendix~\ref{app:adaptive coord. geo.}). $\Omega_a(\sigma)=\omega_{a\,12}$ is the only component of the normal connection $\omega_{a\,ij}(\sigma) \equiv n_{i\mu;\nu} {e_a}^\nu {n_j}^\mu$, an antisymmetric symbol $\omega_{a\,ij}=-\omega_{a\,ji}$ characterising the rotation of the normal frame. $\mathfrak{D}_a$ denotes the covariant derivative along the worldsheet
\begin{equation}\label{def:covariant der. along the worldsheet}
    \mathfrak{D}_a \equiv\frac{\partial}{\partial\sigma^a}-u^k{\omega_{ak}}^i\frac{\partial}{\partial u^i}=\frac{\partial}{\partial\sigma^a}-\Omega_a\frac{\partial}{\partial\varphi}~,
\end{equation}
and the second equality comes from $\omega_{a\,ij}=\Omega_a\epsilon_{ij}$, with $\epsilon_{ij}$ the Levi-Civita symbol of the normal plane, $\epsilon_{12}=1$.

The variables $X^\mu$, $R$ and $\vartheta$ describe $\phi$ redundantly when $\vartheta$ is allowed to be infinite at a point. A transverse translation of the string can be absorbed into a change of $R$ and $\vartheta$. It is removed by requiring $\vartheta$ to be finite at $u=0$, since the $\delta\vartheta$ that would compensate a change $\delta X^\mu=\varepsilon^i{n_i}^\mu$ in the field configuration is $(n/r)(\varepsilon^2\cos\varphi-\varepsilon^1\sin\varphi)$, and is singular at $u=0$. Translations of the string are therefore carried by $X^\mu$, which is the collective coordinate. Reparametrisations of $\sigma$ and rotations of the normal frame remain as gauge symmetries.

\subsection{Tubular neighbourhood}\label{sec:tubular neighbourhood}

For the straight static string of \S~\ref{sec:string from field theory}, $\phi=F\,e^{i(\Theta+\theta_{\rm V})}$, the energy per unit length consists of two parts. The first is the finite bare tension of the core,
\begin{equation}
\mu_0 = 2\pi\int_0^\infty r\,dr\left[F'^2 + V(F^2)\right] < \infty~.
\label{eq:baretension}
\end{equation}
The second is the contribution of the phase gradient,
\begin{equation}
\mu_{\mathrm{phase}}(L)=2\pi\int_0^L r\,dr\,\frac{n^2}{r^2}F^2 \simeq 2\pi\int^L r\,dr\,\frac{n^2\eta^2}{r^2} = 2\pi n^2\eta^2\,\ln\!\left(m_sL\right)~,
\label{eq:mucloud}
\end{equation}
which grows logarithmically with the infrared cutoff $L$. This is the length beyond which the straight-string picture does not hold, such as the inter-string separation, a loop size, or a curvature radius. The logarithm is the defining feature of global strings~\cite{Davis:1986,Hagmann:1991,Battye:1994,Hindmarsh:1995,Gorghetto:2018}.

A curved string can be described by freezing the field to the vortex profile transported along the worldsheet, and expanding in the extrinsic curvature. This is done for domain walls and local strings~\cite{Gregory:1988,Anderson:1997,BlancoPillado:2025,Aurrekoetxea:2026}. For $R=F$ and $\vartheta=0$, the terms of Eq.~\eqref{eq:complex phi action in R theta} without derivatives along the worldsheet give
\begin{equation}
S_{\mathrm{frozen}} = -\int d^D\!\sigma\,\sqrt{-\gamma}\int d^2\!u\;\mathcal{D}\;\mathcal{E}_{\mathrm{T}}~,\qquad \mathcal{E}_{\mathrm{T}}(r)\equiv F'^2+\frac{n^2}{r^2}F^2+V(F^2)~.
\label{eq:coreaction_frozen}
\end{equation}
Here $\mathcal{E}_{\mathrm{T}}$ is the transverse energy density of the vortex. We expand $\mathcal{D}$ in powers of $u\cdot\mathbf{K}$ and integrate over the polar angle $\varphi$. The terms with $m$ powers of $\mathbf{K}$ then come with the radial moment
\begin{equation}
I_\varepsilon^m(r)\equiv2\pi\int_0^{r}\!dr'\,r'^{\,1+m}\,\mathcal{E}_{\mathrm{T}}(r')
\label{def:I_Epsilon^ell}
\end{equation}
of the transverse energy density, where $r$ is the radius up to which the integral over $u$ is taken. Only even $m$ appear, since the integral over $\varphi$ of a product of an odd number of the $u^i$ vanishes. For a profile localised within a finite width, as for domain walls and local strings, these moments converge as $r\rightarrow\infty$. For the global string, $\mathcal{E}_{\mathrm{T}}\rightarrow n^2\eta^2/r^2$ at large $r$ by Eq.~\eqref{def:F profile expansion}. For $m=0$, this gives the logarithm of Eq.~\eqref{eq:mucloud}, $I_\varepsilon^0(L)\simeq\mu_0+\mu_{\rm phase}(L)$. For the curvature corrections, $m\geq2$, the logarithm becomes a power,
\begin{equation}
I_\varepsilon^m(L) \simeq 2\pi\int^{L}\!dr\,r^{1+m}\,\frac{n^2\eta^2}{r^2} = \frac{2\pi n^2\eta^2}{m}\,L^{m}\qquad(m=2,4,\cdots)~.
\label{eq:powerdiv}
\end{equation}
This power growth is an artefact of extending the expansion in $u\cdot\mathbf{K}$ beyond its domain of validity. The adaptive coordinates, and with them Eq.~\eqref{eq:coreaction_frozen}, hold only within $\sim\Rws$ of the worldsheet. The far field at $r\gtrsim\Rws$ instead adjusts non-locally, with its phase solving its own equation of motion.

Curvature corrections must therefore be computed only where the expansion is valid. We choose a radius $\rstar$, in a frame co-moving with the string where the vortex appears circular, satisfying
\begin{equation}\label{eq:tube hierarchy}
    \frac{1}{m_s}\ll\rstar\ll L~,
\end{equation}
and call the region $r<\rstar$ the tubular neighbourhood of the string, or the tube. The condition $m_s\rstar\gg1$ places the core of the vortex, of width $\sim1/m_s$, deep inside the tube. It also keeps the radial mode outside the tube close to its vacuum value $\eta$ (Eq.~\eqref{def:F profile expansion}). The condition $\rstar\ll L$ makes $|u\cdot\mathbf{K}|\ll1$ inside the tube once $L\lesssim\Rws$. Inside the tube, we make the geometric expansion, and the moments $I_\varepsilon^m(\rstar)$ are finite. Outside the tube, we keep the phase as an explicit bulk degree of freedom, which becomes local only after dualisation to the Kalb--Ramond field~\cite{Kalb:1974}. The radius $\rstar$ is our choice, and physical results do not depend on it. The $\rstar$-dependence of the coefficients obtained inside the tube, such as that of $I_\varepsilon^m(\rstar)$, must therefore cancel against that of the bulk contribution from outside the tube. Only the $\rstar$-independent combinations are physical.

The tube also sets the expansion parameter. Inside the tube, each power of $\mathbf{K}$ in $\mathcal{D}$ comes with a power of $u$, and $|u|<\rstar$. The geometric expansion inside the tube is thus an expansion in $\rstar/L$. The bulk field near the string brings small parameters of the same kind, through the gradient of its phase. To identify them, we separate the phase near the string into two parts.

The winding makes the total phase $\Theta+\vartheta$ singular at the very location of the string. This is an effect of the string's own field, and not a feature of the bulk field the string moves in. Accordingly, we write $\vartheta=\vartheta_{\rm sing}+\vartheta_{\rm reg}$. The singular part $\vartheta_{\rm sing}$ is the part of $\vartheta$ fixed locally by the string. Together with $\Theta$, it carries the singularity of the phase at the worldsheet. The regular part $\vartheta_{\rm reg}$ is the rest. It is regular at the worldsheet, and describes the bulk field the string moves in. The exact definition of this split, by analyticity at the worldsheet, will be introduced in \S~\ref{sec:reg and sing}. Near the worldsheet, we write
\begin{equation}\label{eq:theta reg near the worldsheet}
    \vartheta_{\rm reg}=\bar{\vartheta}_0+\bar{\vartheta}_{1i}\,u^i+\mathcal{O}(u^2)~,
\end{equation}
so that $\bar{\vartheta}_0(\sigma)$ is the value of the regular part at the string, and $\bar{\vartheta}_1^i(\sigma)$ is its gradient across the worldsheet. Along the worldsheet, the corresponding gradient is
\begin{equation}\label{def:J bar}
    \bar{\mathcal{J}}_a\equiv\frac{\partial\bar{\vartheta}_0}{\partial\sigma^a}-n\Omega_a~,
\end{equation}
which is $\mathcal{J}_a$ of Eq.~\eqref{def:J_a} with $\vartheta$ replaced by $\bar{\vartheta}_0$. We let $L$ denote the length scale set by the geometry of the worldsheet and by this regular part of the phase gradient at the string. That is, $L$ is the shortest of the curvature radii of the worldsheet $\Rws$, the length scales corresponding to the inverse of the gradients $\bar{\vartheta}_1^i$ and $\bar{\mathcal{J}}_a$, and the lengths over which the curvature and these gradients vary.

Derivatives along the worldsheet act on a field around the string through $\mathfrak{D}_a$ of Eq.~\eqref{def:covariant der. along the worldsheet}. On a tensor $f^{i_1\cdots i_k}(\sigma)$ of the normal bundle, they act through the covariant derivative in the normal bundle,
\begin{equation}\label{def:cov der. in normal bundle}
    D_a f^{i_1\cdots i_k}\equiv\frac{\partial f^{i_1\cdots i_k}}{\partial\sigma^a}+\sum_{s=1}^k{\omega_{aj}}^{i_s} f^{i_1\cdots i_{s-1}\,j\,i_{s+1}\cdots i_k}~.
\end{equation}
We define the order of a quantity as the power of $\rstar/L$ that it carries. For example,
\begin{enumerate}
    \item $\mathbf{K}$ is of first order.
    \item $\bar{\vartheta}_1^i$ and $\bar{\mathcal{J}}_a$ are of first order.
    \item The covariant worldsheet derivative $D_a$ acting on a tensor of the normal bundle, and $\mathfrak{D}_a$ acting on a field that is single-valued around the string, raise the order by one.
    \item A transverse derivative of the vortex, such as $\partial_{u^i}\Theta=n\,\partial_{u^i}\varphi$, does not raise the order.
\end{enumerate}
In particular, $\Omega_a$ is not counted on its own. A rotation of the normal frame by $\delta\theta(\sigma)$ changes $\Omega_a$ to $\Omega_a-\partial\delta\theta/\partial\sigma^a$, where $\delta\theta(\sigma)$ is an arbitrary function. In a covariant manner, $\Omega_a$ therefore enters only through $\mathcal{J}_a$, $D_a$ and $\mathfrak{D}_a$, and we count those.

\section{Separating the string from the bulk}
\subsection{Dual description}\label{sec:dual description}

Here we present the dual description of the whole action, Eq.~\eqref{eq:complex phi action in R theta}, in terms of a $D$-form field $B_{\mu_1\cdots\mu_D}$~\cite{Kalb:1974,Lee:1993}. The winding $\Theta$ in the phase $\vartheta+\Theta$ is a non-local feature of the field around the string. In the dual description, it is localised in the coupling of $B$ to the string worldsheet. We only outline the procedure here, and give the derivation in appendix~\ref{app:full field dualisation}.

We replace $\partial_\mu\vartheta$ by an independent vector field $A_\mu$. The $D$-form $B$ enters as a Lagrange multiplier, which imposes that $A_\mu$ is the gradient of a single-valued field. We then integrate out $A_\mu$ instead of $B$. In the resulting action, $B$ appears in the bulk through its field strength
\begin{equation}\label{def:H}
    H_{\mu_0\cdots\mu_D}\equiv\left(D+1\right)\partial_{[\mu_0}B_{\mu_1\cdots\mu_D]}=\sum_{k=0}^{D}\,(-1)^k\,\partial_{\mu_k}B_{\mu_0\cdots\hat{\mu}_k\cdots\mu_D}~,
\end{equation}
where $\hat{\mu}_k$ means that $\mu_k$ is omitted. We also use its dual,
\begin{equation}\label{def:H tilde}
    \widetilde{H}^\rho\equiv\frac{1}{D!}\epsilon^{\mu_1\cdots\mu_D\nu\rho}\,\partial_\nu B_{\mu_1\cdots\mu_D}~,
\end{equation}
where $\epsilon^{\mu_1\cdots\mu_{D+2}}$ is the Levi-Civita symbol with $\epsilon^{01\cdots(D+1)}=1$. The two satisfy $\widetilde{H}^\mu\widetilde{H}_\mu=-H^2/(D+1)!$, with $H^2\equiv H^{\mu_0\cdots\mu_D}H_{\mu_0\cdots\mu_D}$. The whole action becomes
\begin{equation}\label{eq:whole action dualised}
\begin{split}
    S=&\,-\int d^D\!\sigma\sqrt{-\gamma}\int d^2\!u\,\mathcal{D}\left[\,
    G^{ab}\,\mathfrak{D}_aR\,\mathfrak{D}_bR+\delta^{ij}\frac{\partial R}{\partial u^i}\frac{\partial R}{\partial u^j}+V(R^2)\,\right]\\[3pt]
    &\,-\,\eta^2\int d^{D+2}\!x\, \frac{H^2}{2\,(D+1)!\,R^2}
    -\frac{2\sqrt{2}\,\pi n \eta }{D!}\int d^D\!\sigma\,\epsilon^{a_1\cdots a_D}\frac{\partial X^{\mu_1}}{\partial\sigma^{a_1}}\cdots\frac{\partial X^{\mu_D}}{\partial\sigma^{a_D}}\,B_{\mu_1\cdots\mu_D}~,
\end{split}
\end{equation}
where $\epsilon^{a_1\cdots a_D}$ is the Levi-Civita symbol on the worldsheet with $\epsilon^{1\cdots D}=1$, and $\sigma$ is oriented so that ${e_1}^\mu,\cdots,\,{e_D}^\mu$, ${n_1}^\mu$ and ${n_2}^\mu$ form a positively oriented basis. On solutions, the two descriptions are related by
\begin{equation}\label{eq:duality relation}
    \widetilde{H}_\mu=-\frac{\sqrt{2}}{\eta}\,R^2\,\partial_\mu\!\left(\vartheta+\Theta\right)~.
\end{equation}

Equation~\eqref{eq:whole action dualised} is an exact rewriting of Eq.~\eqref{eq:complex phi action in R theta}. Far from the string, where $R\rightarrow\eta$, its bulk term becomes the canonically normalised $-\int d^{D+2}x\,H^2/(2\,(D+1)!)$. The winding no longer appears in the bulk term. It enters only through
\begin{equation}\label{eq:vorticity at the worldsheet}
    \epsilon^{\mu_1\cdots\mu_D\nu\rho}\,\partial_\nu\partial_\rho\Theta=2\pi n\int d^D\!\sigma\,\epsilon^{a_1\cdots a_D}\frac{\partial X^{\mu_1}}{\partial\sigma^{a_1}}\cdots\frac{\partial X^{\mu_D}}{\partial\sigma^{a_D}}\delta^{D+2}\!\left(x-X(\sigma)\right)~,
\end{equation}
which vanishes except on the worldsheet, around which $\Theta$ winds by $2\pi n$. This gives the last term of Eq.~\eqref{eq:whole action dualised}, the Kalb--Ramond coupling of $B$ to the worldsheet. The coupling sits exactly on $X^\mu(\sigma)$. Its coefficient, $2\sqrt{2}\,\pi n\eta$, is the charge of the string under $B$. This charge is fixed by the winding number $n$ and the vacuum value $\eta$. It depends neither on the radial profile $F$ nor on the geometry of the worldsheet.

\subsection{Localised modes}\label{sec:localised modes}

Unlike an ideal, infinitely thin string, the string has a vortex structure, which can be excited. We describe the excitation by a fluctuation $a(\sigma,u)$ of the norm on top of the vortex profile $F(r)$ of Eq.~\eqref{eq:vortex eq - F(r)},
\begin{equation}\label{eq:R=F+a}
    R(\sigma,u)=F(r)+a(\sigma,u)~.
\end{equation}
On a straight worldsheet, $\mathbf{K}=0$, the normal frame can be chosen with $\Omega_a=0$. There, the terms of Eq.~\eqref{eq:complex phi action in R theta} linear in $a$ alone vanish by Eq.~\eqref{eq:vortex eq - F(r)}. The terms quadratic in $a$ and $\vartheta$ are (appendix~\ref{app:localised modes})
\begin{equation}\label{eq:a theta quad action}
\begin{split}
    S_{a,\vartheta}^{(2)}=-\int d^D\!\sigma\sqrt{-\gamma}\int d^2\!u&\,\left\{
    \gamma^{ab}\frac{\partial a}{\partial\sigma^a}\frac{\partial a}{\partial\sigma^b}+\delta^{ij}\frac{\partial a}{\partial u^i}\frac{\partial a}{\partial u^j}+\mathcal{U} a^2+\frac{4nF}{r^2}\,a\,\frac{\partial\vartheta}{\partial\varphi}\right.\\[3pt]
    &\qquad\left.+F^2\left( \gamma^{ab}\frac{\partial\vartheta}{\partial\sigma^a}\frac{\partial\vartheta}{\partial\sigma^b}+\delta^{ij}\frac{\partial\vartheta}{\partial u^i}\frac{\partial\vartheta}{\partial u^j} \right)
    \right\}~,
\end{split}
\end{equation}
with
\begin{equation}\label{def:U}
    \mathcal{U}\equiv\frac{n^2}{r^2}+V'(F^2)+2F^2V''(F^2)~.
\end{equation}
The term $4nF\,a\,r^{-2}\partial_\varphi\vartheta$ mixes $a$ and $\vartheta$ of the same nonzero angular momentum around the string.

We expand $a$ in angular harmonics, $\partial_\varphi^2a=-k^2a$ with $k\geq0$. In each harmonic, we expand it in the eigenfunctions $\psi_{kp}(r)$ of
\begin{equation}\label{def:A_k}
    \mathcal{A}_k\equiv -\frac{d^2}{dr^2}-\frac{1}{r}\frac{d}{dr}+\frac{k^2}{r^2}+\mathcal{U}~,\qquad\mathcal{A}_k\psi_{kp}=m_{kp}^2\psi_{kp}~,
\end{equation}
which are taken to be real and are labelled by $p$. At large $r$, $\mathcal{U}$ tends to $m_s^2$. An eigenfunction with $m_{kp}<m_s$ then decays as $\exp[-(m_s^2-m_{kp}^2)^{1/2}r]$, up to a power of $r$, and so it is localised on the string within the decay length $(m_s^2-m_{kp}^2)^{-1/2}$. The eigenfunctions with $m_{kp}>m_s$ oscillate at large $r$, and form a continuum (appendix~\ref{app:localised modes}). We write
\begin{equation}\label{eq:expanding a}
    a(\sigma,u)=\sum_{k\geq0}\sum_{p}\lambda_{kp}^{i_1\cdots i_k}(\sigma)\,\psi_{kp}(r)\,\hat{u}_{i_1}\cdots\hat{u}_{i_k}~,
\end{equation}
where $\hat{u}^i\equiv u^i/r$, and $\lambda_{kp}^{i_1\cdots i_k}$ is a real symmetric traceless tensor of the normal plane. For $k\geq1$, it carries the two independent components of the harmonic $k$ (appendix~\ref{app:localised modes}). The sum over $p$ includes an integral over the continuum. We normalise the eigenfunctions with $k=0$ as $2\pi\int_0^\infty dr\,r\,\psi_{0p}\psi_{0p'}=\delta_{pp'}$, with $\delta_{pp'}$ a Dirac delta in the continuum, so that the kinetic term of $\lambda_{0p}$ is normalised as that of $R$. The internal excitations of the global vortex have been studied in Ref.~\cite{BlancoPillado:2021}.

For $k\geq1$, the mixing term couples the harmonic $k$ of $a$ with the harmonic $k$ of $\partial_\varphi\vartheta$, already on a straight worldsheet. $(a,\vartheta)$ then form a coupled system, whose normal modes are not the $\psi_{kp}$. For $k=0$, $a$ decouples from $\vartheta$, and the $\psi_{0p}$ are normal modes with masses $m_{0p}$. We therefore keep as internal modes of the string only modes with $k=0$, and among them only those localised well inside the tube, with decay lengths well below $\rstar$. We denote the set of kept modes by ${\rm loc}$, and write
\begin{equation}\label{eq:expanding a - (1)}
    a=a_{\rm loc}+a_{\rm ext}~,\qquad a_{\rm loc}(\sigma,r)\equiv\sum_{p\in{\rm loc}}\lambda_{0p}(\sigma)\,\psi_{0p}(r)~.
\end{equation}
The rest, $a_{\rm ext}$, contains the harmonics $k\geq1$ and the modes with $k=0$ that are not kept. It has no component along the kept modes. We do not decompose $a_{\rm ext}$ into modes. Its harmonics $a_{{\rm ext}\,k}^{i_1\cdots i_k}(\sigma,r)$, defined as in Eq.~\eqref{eq:expanding a}, are solved for together with $\vartheta$. $a_{\rm loc}$ thus carries the internal excitations of the string that we keep track of, and $a_{\rm ext}$ carries the radial mode extended outside the string. Only finitely many modes are kept. For the potential of \S~\ref{sec:string from field theory}, the bound states of $\mathcal{A}_0$ accumulate below $m_s$, and their decay lengths grow without bound (appendix~\ref{app:localised modes}).

We count the amplitudes $\lambda_{0p}$ of the kept modes as of first order. The modes oscillate at the frequencies $m_{0p}$, of the order of $m_s$. A worldsheet derivative of $\lambda_{0p}$ therefore brings no power of $\rstar/L$ by itself. When such a derivative multiplies a quantity varying on the scale $L$, however, an integration by parts moves it onto that quantity, where it raises the order by one.

Substituting Eq.~\eqref{eq:expanding a - (1)} into Eq.~\eqref{eq:complex phi action in R theta} splits the action as $S=S_{\rm loc}+S_{\rm mix}+S_{\rm ext}$. Here $S_{\rm ext}$ collects the terms without $a_{\rm loc}$. It is Eq.~\eqref{eq:complex phi action in R theta} with $R$ replaced by $R_{\rm ext}\equiv F+a_{\rm ext}$,
\begin{equation}\label{eq:R_ext theta action}
    S_{\rm ext}=-\int d^{D+2}\!x\left[\partial_\mu R_{\rm ext}\,\partial^\mu R_{\rm ext}+V(R_{\rm ext}^2)+R_{\rm ext}^2\,\partial_\mu\!\left(\vartheta+\Theta\right)\partial^\mu\!\left(\vartheta+\Theta\right)\right]~.
\end{equation}
$S_{\rm loc}$ collects the terms with $a_{\rm loc}$ but without $a_{\rm ext}$, and is the action of the localised modes. $S_{\rm mix}$ collects the terms with both, and couples the localised modes to $a_{\rm ext}$. On a straight worldsheet, the part of $S_{\rm loc}$ quadratic in $a$ and $\vartheta$ is the free action of the localised modes,
\begin{equation}\label{eq:S_loc free}
    S_{\rm loc}^{(2)}=-\int d^D\!\sigma\sqrt{-\gamma}\sum_{p\in{\rm loc}}\left(\gamma^{ab}\frac{\partial\lambda_{0p}}{\partial\sigma^a}\frac{\partial\lambda_{0p}}{\partial\sigma^b}+m_{0p}^2\lambda_{0p}^2\right)~.
\end{equation}
$S_{\rm mix}$ has no part quadratic in $a$ and $\vartheta$ there, since $a_{\rm ext}$ has no component along the kept modes (appendix~\ref{app:localised modes}).

We define the modes in the variables $R$ and $\vartheta$, and not in the dual description of Eq.~\eqref{eq:whole action dualised}. Expanding Eq.~\eqref{eq:whole action dualised} in $a$ at fixed $B$ replaces $n^2/r^2$ in $\mathcal{U}$ by $-3n^2/r^2$. The operator replacing $\mathcal{A}_0$ is then unbounded from below, and has no lowest mode on which to truncate the expansion (appendix~\ref{app:localised modes}). We therefore keep $R$ and $\vartheta$ inside the tube, and dualise only the field outside it.

\subsection{Bulk outside the tube}\label{sec:bulk outside the tube}

Outside the tube, $r>\rstar$, we eliminate $a_{\rm ext}$ and dualise the phase. There, every term of $S_{\rm loc}$ and $S_{\rm mix}$ carries $a_{\rm loc}$, which is exponentially small, since the kept modes have decay lengths well below $\rstar$. The field outside the tube is therefore described by the part of $S_{\rm ext}$ at $r>\rstar$, which we denote by $S_{\rm ext}|_{r>\rstar}$.

At $r>\rstar$, $R_{\rm ext}=F+a_{\rm ext}$ stays close to $\eta$, and its deviation from $\eta$ has the mass $m_s$. It is sourced by the phase gradient, through the last term of Eq.~\eqref{eq:R_ext theta action}. At frequencies below $m_s$, it does not propagate, and follows its source. We take $a_{\rm ext}$ outside the tube to be slaved to the phase in this way. That is, we solve the equation of motion of $R_{\rm ext}$ by iteration from $R_{\rm ext}=\eta$, order by order in $1/m_s^2$ (appendix~\ref{app:bulk outside the tube}). This gives
\begin{equation}\label{eq:R_ext sol.}
    R_{\rm ext}=\eta-\eta\,\frac{\partial_\mu\!\left(\vartheta+\Theta\right)\partial^\mu\!\left(\vartheta+\Theta\right)}{m_s^2}+\mathcal{O}\!\left(m_s^{-4}\right)~.
\end{equation}
Each order in $1/m_s^2$ brings either two more derivatives acting on the phase gradient, or two more powers of the phase gradient. Outside the tube, the phase gradient is at most of the order of $n/\rstar$, and it varies on the scale $\rstar$ or longer. The expansion is thus in powers of $n^2/(m_s\rstar)^2\ll1$. Substituting Eq.~\eqref{eq:R_ext sol.} into $S_{\rm ext}|_{r>\rstar}$ gives an action of the phase alone,
\begin{equation}\label{eq:R_ext theta action - (1)}
    S_{\rm ext}|_{r>\rstar}=-\int_{r>\rstar}\!d^{D+2}\!x\,\eta^2\left[\partial_\mu\!\left(\vartheta+\Theta\right)\partial^\mu\!\left(\vartheta+\Theta\right)-\frac{\left(\partial_\mu\!\left(\vartheta+\Theta\right)\partial^\mu\!\left(\vartheta+\Theta\right)\right)^2}{m_s^2}+\mathcal{O}\!\left(m_s^{-4}\right) \right]~.
\end{equation}
Its leading term is the action of a free massless phase, and the term in $1/m_s^2$ is the first correction from the slaved $a_{\rm ext}$.

We dualise Eq.~\eqref{eq:R_ext theta action - (1)} as in \S~\ref{sec:dual description}, now on $r>\rstar$ only. We replace $\partial_\mu\vartheta$ there by an independent vector field $A_\mu$, and $B$ enters as a Lagrange multiplier. Since the region $r>\rstar$ excludes the worldsheet, the constraint imposed by $B$ there only makes $A_\mu$ the gradient of a field that may wind around the string. A term on the cylinder $r=\rstar$ sets this field there equal to $\vartheta$ inside the tube, up to a constant. As $\vartheta$ is single-valued inside the tube, $A_\mu=\partial_\mu\vartheta$ outside it, with $\vartheta$ single-valued and continuous at $r=\rstar$ (appendix~\ref{app:bulk outside the tube}). Integrating out $A_\mu$ then gives the dual action
\begin{equation}\label{eq:R_ext theta action dualised}
\begin{split}
    S_{\rm ext}^{\rm dual}|_{r>\rstar}=&\,-\int_{r>\rstar}\!d^{D+2}x\left[\frac{H^2}{2\,(D+1)!}-\frac{\left(H^2\right)^2}{4\eta^2m_s^2\left((D+1)!\right)^2}+\mathcal{O}\!\left(m_s^{-4}\right)\right]\\[3pt]
    &\,+\frac{\sqrt{2}\,\eta}{D!}\oint_{r=\rstar}\!d\Sigma_\nu\,B_{\mu_1\cdots\mu_D}\,\epsilon^{\mu_1\cdots\mu_D\nu\rho}\,\partial_\rho\!\left(\vartheta+\Theta\right)~,
\end{split}
\end{equation}
where $d\Sigma_\nu\equiv-\partial_\nu r\,\rstar\,\mathcal{D}\sqrt{-\gamma}\,d^D\!\sigma\,d\varphi$ is the surface element of the cylinder $r=\rstar$, pointing toward the string. On solutions, Eq.~\eqref{eq:duality relation} holds at $r>\rstar$ with $R$ replaced by $R_{\rm ext}$. At leading order, the bulk term is the canonically normalised $-\int d^{D+2}x\,H^2/(2\,(D+1)!)$ of \S~\ref{sec:dual description}. Its term in $(H^2)^2$ comes from the slaved $a_{\rm ext}$. The last term lives on the cylinder $r=\rstar$. It couples $B$ to the phase $\vartheta+\Theta$ there, and through $\Theta$ it carries the winding of the string.

We have neglected $S_{\rm mix}$ outside the tube. Near the core, where $a_{\rm loc}$ is not small, $S_{\rm mix}$ shifts $a_{\rm ext}$. At the frequencies $m_{0p}$ of the kept modes, below $m_s$, this shift decays outside the core within the decay lengths of the modes, well below $\rstar$. Outside the tube, $a_{\rm ext}$ then stays slaved to the phase. Nonlinear terms can, however, source $a_{\rm ext}$ at frequencies above $m_s$. For example, the term of $V(R^2)$ cubic in $a$ contains $a_{\rm loc}^2a_{\rm ext}$, which sources $a_{\rm ext}$ at the frequency $2m_{0p}$. This frequency exceeds $m_s$ if $m_{0p}>m_s/2$. Such a shift propagates into the bulk as massive radiation of the radial mode, which the slaved solution misses. We do not treat this channel, and leave it to future work. Where it matters, $a_{\rm ext}$ has to remain dynamical at those frequencies, instead of being slaved to the phase.

\subsection{Worldsheet and bulk actions}\label{sec:worldsheet and bulk actions}

We now assemble the action. Inside the tube, we keep $S_{\rm ext}$ in the variables $R_{\rm ext}$ and $\vartheta$, and denote its part at $r<\rstar$ by $S_{\rm w.s.}\equiv S_{\rm ext}|_{r<\rstar}$. It contains $S_{\rm frozen}$ of Eq.~\eqref{eq:coreaction_frozen} restricted to the tube, with the finite moments $I_\varepsilon^m(\rstar)$ of Eq.~\eqref{def:I_Epsilon^ell}. Outside the tube, $S_{\rm ext}|_{r>\rstar}$ is replaced by its dual, Eq.~\eqref{eq:R_ext theta action dualised}. The action then becomes
\begin{equation}\label{eq:action assembled}
    S=S_{\rm loc}+S_{\rm mix}+S_{\rm w.s.}+S_{\rm ext}^{\rm dual}|_{r>\rstar}~.
\end{equation}

The last term of Eq.~\eqref{eq:R_ext theta action dualised} lives on the cylinder $r=\rstar$. We rewrite it as an integral over the tube and a term on the worldsheet by continuing $B$ inside the tube and applying Stokes' theorem (appendix~\ref{app:worldsheet and bulk actions}). Then by extending the integral at $r>\rstar$ in Eq.~\eqref{eq:R_ext theta action dualised} to the whole space and subtracting the integral over $r<\rstar$ as a separate term, we get the action split into
\begin{equation}\label{eq:effective action}
    S=\Gamma_{\rm w.s.}+S_{\rm bulk}~,
\end{equation}
where 
\begin{equation}\label{eq:bulk action}
    S_{\rm bulk}\equiv-\int d^{D+2}x\left[\frac{H^2}{2\,(D+1)!}-\frac{\left(H^2\right)^2}{4\eta^2m_s^2\left((D+1)!\right)^2}+\mathcal{O}\!\left(m_s^{-4}\right)\right]
\end{equation}
is the dual bulk action over the whole space, and
\begin{equation}\label{def:Gamma_ws}
\begin{split}
    \Gamma_{\rm w.s.}\equiv&\,S_{\rm loc}+S_{\rm mix}+S_{\rm w.s.}-\frac{2\sqrt{2}\,\pi n \eta }{D!}\int d^D\!\sigma\,\epsilon^{a_1\cdots a_D}\frac{\partial X^{\mu_1}}{\partial\sigma^{a_1}}\cdots\frac{\partial X^{\mu_D}}{\partial\sigma^{a_D}}\,B_{\mu_1\cdots\mu_D}\\[3pt]
    &\,+\int_{r<\rstar}\!d^{D+2}x\left[\frac{H^2}{2\,(D+1)!}-\frac{\left(H^2\right)^2}{4\eta^2m_s^2\left((D+1)!\right)^2}+\mathcal{O}\!\left(m_s^{-4}\right)-\sqrt{2}\,\eta\,\widetilde{H}^\rho\,\partial_\rho\!\left(\vartheta+\Theta\right)\right]
\end{split}
\end{equation}
collects the terms localised on the string.

\section{Matching at the tube}
\subsection{Fields inside the tube}\label{sec:fields inside the tube}

The variables of the effective theory are $X$, $a_{\rm loc}$ and $B$, with $a_{\rm ext}$ at $r>\rstar$ being the solution of Eq.~\eqref{eq:eom for R_ext} (\S~\ref{sec:bulk outside the tube}). Inside the tube, $\vartheta$ and $a_{\rm ext}$ are thus set to the solution of their equations of motion for given $X$, $a_{\rm loc}$ and $B$. The solution is finite at $u=0$, as required in \S~\ref{sec:adaptive coord and variables}. At $r=\rstar$, $\vartheta$ and $\partial_r\vartheta$ are continuous with the bulk field described by $B$, and $a_{\rm ext}$ and $\partial_ra_{\rm ext}$ with the solution of Eq.~\eqref{eq:eom for R_ext}. The continuity of $\vartheta$ is the equation of motion of $B$ on the cylinder $r=\rstar$ (\S~\ref{sec:bulk outside the tube}), and that of $\partial_r\vartheta$ is the equation of motion of the value of $\vartheta$ there (appendix~\ref{app:fields inside the tube}).

Since $X$ carries the translations of the string (\S~\ref{sec:adaptive coord and variables}), the equations of motion of the harmonic $k=1$ are imposed only for variations of $a_{\rm ext}$ and $\vartheta$ orthogonal to a translation. An infinitesimal translation $\delta X^\mu=\varepsilon^i{n_i}^\mu$ at fixed $a$ and $\vartheta$ changes $\phi$ by $\delta\phi=-\varepsilon^i(\partial_{u^i}F+iF\,\partial_{u^i}\Theta)\,e^{i(\Theta+\vartheta)}$. This is in general not orthogonal to the changes $\delta\phi=(\delta a_{\rm ext}+iF\,\delta\vartheta)\,e^{i(\Theta+\vartheta)}$ by the variations $(\delta a_{\rm ext},\delta\vartheta)$. We impose the orthogonality,
\begin{equation}\label{eq:leaving X translation untouched}
    \int_{r<\rstar}d^2u\left(\frac{\partial F}{\partial u^i}\,\delta a_{\rm ext}+F^2\,\frac{\partial\Theta}{\partial u^i}\,\delta\vartheta\right)=0~.
\end{equation}
With it, the equations of $a_{\rm ext}$ and $\vartheta$ hold up to terms proportional to $\partial_{u^i}F$ and $F^2\partial_{u^i}\Theta$, respectively, with common coefficients $c^i(\sigma)$.

The equations of motion are solved as a power series in $\mathbf{K}$, in the derivatives of the bulk field at the string, in the amplitudes $\lambda_{0p}$ and in worldsheet derivatives. We expand $\vartheta$ in harmonics as $a$ in Eq.~\eqref{eq:expanding a},
\begin{equation}\label{def:theta_k^i1...ik}
    \vartheta(\sigma,u)=\sum_{k\geq0}\vartheta_k^{i_1\cdots i_k}(\sigma,r)\,\hat{u}_{i_1}\cdots\hat{u}_{i_k}~,
\end{equation}
with real symmetric traceless tensors $\vartheta_k^{i_1\cdots i_k}$. At each order of the series, the harmonic $k$ of $(a_{\rm ext},\vartheta)$ obeys, by the terms quadratic in $a_{\rm ext}$ and $\vartheta$ in Eq.~\eqref{eq:a theta quad action},
\begin{equation}\label{eq:radial equations}
\begin{split}
    &\mathcal{A}_k\,a_{{\rm ext}\,k}+\frac{2nkF}{r^2}\,\tilde{\vartheta}_k=\cdots~,\\[3pt]
    &-\frac{1}{r}\frac{\partial}{\partial r}\left(rF^2\frac{\partial\vartheta_k}{\partial r}\right)+\frac{k^2F^2}{r^2}\,\vartheta_k-\frac{2nkF}{r^2}\,\tilde{a}_{{\rm ext}\,k}=\cdots~,
\end{split}
\end{equation}
where, for a symmetric traceless tensor $T_k$ of rank $k$, $\tilde{T}_k$ is the one with $T_k^{i_1\cdots i_k}\partial_\varphi(\hat{u}_{i_1}\cdots\hat{u}_{i_k})=k\,\tilde{T}_k^{i_1\cdots i_k}\hat{u}_{i_1}\cdots\hat{u}_{i_k}$ (appendix~\ref{app:fields inside the tube}). The right-hand sides include the terms with $a_{\rm loc}$, those with worldsheet derivatives and those of higher order in $a_{\rm ext}$ or $\vartheta$, as well as the curvature corrections. For $k=1$, they also include the terms $c^iF'$ and $(n/r)F^2\tilde{c}^i$, which come from $c^i\partial_{u^i}F$ and $c^iF^2\partial_{u^i}\Theta$ above.

\subsection{Regular and singular parts: finite solutions}\label{sec:reg and sing}

Here we count the constants of the solution inside the tube, and write the conditions at $r=\rstar$ in terms of the regular and singular parts of the bulk field introduced in \S~\ref{sec:tubular neighbourhood}. Inside the tube, the solution of Eqs.~\eqref{eq:radial equations} is a particular solution, driven by their right-hand sides, plus solutions of the homogeneous equations that are finite at $u=0$. The amplitudes of the latter are the constants to be fixed at $r=\rstar$. Near $u=0$, $F=c_{\rm V}\,r^n(1+\mathcal{O}(r^2))$ by Eq.~\eqref{eq:F small r}, and $\mathcal{U}=n^2/r^2+\mathcal{O}(1)$ by Eq.~\eqref{def:U}. The homogeneous solutions then behave as $a_{{\rm ext}\,k}\propto r^{n+t}$ and $\vartheta_k\propto r^t$, with $t\in\{k,\,-k,\,k-2n,\,-k-2n\}$ (appendix~\ref{app:finite solutions}). They are finite at $u=0$ for $t\geq0$. There are thus two finite solutions for $k=0$ and for $k\geq2n$, and one, with $t=k$, for $1\leq k<2n$.

Near $r=\rstar$, where $F\simeq\eta$, the first of Eqs.~\eqref{eq:radial equations} gives $a_{{\rm ext}\,k}\simeq-2nk\eta\,\tilde{\vartheta}_k/(m_sr)^2$, the harmonic $k$ of the $a_{\rm ext}$ slaved to the phase outside the tube (appendix~\ref{app:bulk outside the tube}). The other terms of $a_{{\rm ext}\,k}$ grow or decay as $e^{\pm m_sr}/\sqrt{m_sr}$, and are not slaved to $\vartheta$. Outside the tube, the solution of Eq.~\eqref{eq:eom for R_ext} carries no growing term, and at most a decaying one, which is exponentially small there. The continuity of $a_{\rm ext}$ and $\partial_ra_{\rm ext}$ therefore requires the solution inside the tube to have no growing term at $r=\rstar$ (appendix~\ref{app:finite solutions}). Its decaying term is suppressed there by $e^{-m_s\rstar}$, so that $a_{{\rm ext}\,k}$ is slaved to $\vartheta_k$ near $r=\rstar$. The second of Eqs.~\eqref{eq:radial equations} then becomes $-r^{-1}\partial_r(r\,\partial_r\vartheta_k)+k^2\vartheta_k/r^2\simeq0$, up to corrections in $1/(m_sr)^2$, in $\mathbf{K}$ and in worldsheet derivatives. Near $r=\rstar$, $\vartheta_k$ is thus a combination of $r^k$ and $r^{-k}$ ($1$ and $\ln r$ for $k=0$). The bulk field obeys the same equations there, except for the translation term of $k=1$, which acts only inside the tube. Without this term, the continuity of $\vartheta$ and $\partial_r\vartheta$ at $r=\rstar$ makes the solution inside the tube and the bulk field the same combination. Its $r^{-k}$ component is not the solution $\sim r^{-k}$ near $u=0$, which finiteness excludes. It is a field produced by the string: continued inward under the bulk equations, it becomes singular at $u=0$, as if sourced there.

We attribute this field to the singular part $\vartheta_{\rm sing}$ of \S~\ref{sec:tubular neighbourhood}, and now define the split. Near the string, we write each function, harmonic by harmonic, as a sum of powers of $r$, possibly multiplied by powers of $\ln(r/\rstar)$. In the harmonic $k$, the terms analytic at $u=0$ are those in $r^{k+2j}$ ($j\geq0$) without logarithm. The singular part $\vartheta_{\rm sing}$ consists of the terms of the bulk field $\vartheta$ not analytic at $u=0$, i.e.\ those in $r^{k-2j}$ ($j\geq1$), including the $r^{-k}$ term, and those with logarithms. It also contains terms in $r^{k+2j}$ ($j\geq1$), whose coefficients are fixed so that the regular part $\vartheta_{\rm reg}\equiv\vartheta-\vartheta_{\rm sing}$ solves the equation of motion of a free massless phase (appendix~\ref{app:reg and sing}),
\begin{equation}\label{eq:theta reg eom}
    \frac{\partial}{\partial\zeta^A}\!\left(\sqrt{-\gamma}\,\mathcal{D}\,G^{AB}\,\frac{\partial\vartheta_{\rm reg}}{\partial\zeta^B}\right)=0~.
\end{equation}
Since $\vartheta_{\rm sing}$ carries all the terms not analytic at $u=0$, $\vartheta_{\rm reg}$ is analytic there. Eq.~\eqref{eq:theta reg eom} holds at $r\geq\rstar$ and, with $\vartheta_{\rm reg}$ continued by its Taylor series, also at $r<\rstar$ (appendix~\ref{app:reg and sing}). The split is a convention. Another choice, e.g.\ another scale of the logarithms, only moves terms regular at $u=0$ between $\vartheta_{\rm sing}$ and $\vartheta_{\rm reg}$, which redefines the couplings of $\Gamma_{\rm w.s.}$.

Since $\vartheta_{\rm reg}$ is analytic at $u=0$, it has a Taylor series there. The terms of order $k+2j$ ($j\geq1$) of this series contribute to $\vartheta_{{\rm reg}\,k}$ through traces (appendix~\ref{app:reg and sing}). Only the traceless Taylor coefficients
\begin{equation}\label{def:theta bar}
    \bar{\vartheta}_k^{i_1\cdots i_k}\equiv\frac{1}{k!}\left[\frac{\partial^k\vartheta_{\rm reg}}{\partial u_{i_1}\cdots\partial u_{i_k}}\right]^{\rm traceless}_{u=0}
\end{equation}
of order $k$ are independent in harmonic $k$ of $\vartheta_{{\rm reg}\,k}$, where $[\cdots]^{\rm traceless}$ denotes the traceless part in $i_1,\cdots,i_k$. Eq.~\eqref{eq:theta reg eom} fixes the others in terms of the $\bar{\vartheta}_k$, their worldsheet derivatives and the curvature. For $k=0$ and $1$, the $\bar{\vartheta}_k$ are $\bar{\vartheta}_0$ and $\bar{\vartheta}_1^i$ of Eq.~\eqref{eq:theta reg near the worldsheet}. With the logarithms written as $\ln(r/\rstar)$ on both sides, the matching of $\vartheta$ and $\partial_r\vartheta$ at $r=\rstar$ states, in each harmonic $k$: (\emph{a}) the $r^k$ coefficient of the homogeneous part inside the tube equals $\bar{\vartheta}_k$, when the particular solutions are taken without a term in $r^k$; (\emph{b}) the $r^{-k}$ coefficient of the solution inside the tube (coefficient of $\ln(r/\rstar)$ for $k=0$) equals that of $\vartheta_{\rm sing}$. For $k=1$, the translation term adds terms proportional to $c^i$ to both equalities (\S~\ref{sec:translation term}).

For a given bulk field, i.e.\ given $\bar{\vartheta}_k$, the absence of the growing term at $r=\rstar$ and the equality (\emph{a}) are two conditions on the solution inside the tube in each harmonic sector. Meanwhile, the equality (\emph{b}) does not constrain the solution, but determines the term in $r^{-k}$ of $\vartheta_{\rm sing}$, i.e.\ the field the string produces, from the solution. For $k=0$ and for $k\geq2n$, there are two finite solutions providing two coefficients for the two conditions. For $1\leq k<2n$, however, there is a single finite solution with one coefficient, to which its $r^k$ part coefficient and its growing term at $r=\rstar$ are both proportional. If its growing term does not vanish, the first condition sets the amplitude to zero (exponentially suppressed), and the $r^k$ part coefficient cannot match non-zero $\bar{\vartheta}_k$. In \S~\ref{sec:translation term}, we show with a Wronskian that this is the case for $k=1$, and that the translation term supplies the missing constant. For $n\geq2$, the harmonics $2\leq k<2n$ have no such term (\S~\ref{sec:translation term}).

Correspondingly, we split the dual field. We define $B_{\rm reg}$ as the $B$ whose $\widetilde{H}$, given by Eq.~\eqref{def:H tilde}, is
\begin{equation}\label{def:H tilde reg}
    \widetilde{H}_{{\rm reg}\,\mu}\equiv-\sqrt{2}\,\eta\,\partial_\mu\vartheta_{\rm reg}~.
\end{equation}
Such a $B_{\rm reg}$ exists by Eq.~\eqref{eq:theta reg eom}. It is analytic at $u=0$, and its Taylor coefficients there set the $\bar{\vartheta}_k$, up to a constant in $\bar{\vartheta}_0$ that does not enter the action. The rest, $B_{\rm sing}\equiv B-B_{\rm reg}$, carries the part of $B$ dual to $\partial_\mu\Theta$ (appendix~\ref{app:reg and sing}). It is fixed through (\emph{b}) by the solution inside the tube, i.e.\ by $X$, $a_{\rm loc}$ and $B_{\rm reg}$.  $B_{\rm reg}$ thus is the independent bulk variable of the effective theory.

At the string, $\widetilde{H}_{\rm reg}$ carries $\bar{\mathcal{J}}_a$ and $\bar{\vartheta}_1^i$. At $u=0$, in a normal frame with $\Omega_a=0$ at the $\sigma$ considered, its components are $-\sqrt{2}\,\eta\,\bar{\mathcal{J}}_a$ along the worldsheet and $-\sqrt{2}\,\eta\,\bar{\vartheta}_{1i}$ across it. These are of first order (\S~\ref{sec:tubular neighbourhood}). Since $L$ includes the lengths over which the regular part of the phase gradient varies, each further derivative in Eq.~\eqref{def:theta bar} raises the order by one, and $\bar{\vartheta}_k$ is of order $k$ for $k\geq1$.

\subsection{The translation term: Wronskian}\label{sec:translation term}

Here we treat the harmonic $k=1$ at first order. We first show with a Wronskian the case anticipated in \S~\ref{sec:reg and sing}. We then include the translation term, which supplies the missing coefficient, and the curvature term, which enters in the same form. The matching at $r=\rstar$ then fixes the coefficient of the translation term, $c^i$.

A translation $\delta X^\mu=\varepsilon^i{n_i}^\mu$ changes $\phi$ by the $\delta\phi$ given in \S~\ref{sec:fields inside the tube}. The same $\delta\phi$ is induced by $(\delta a_{{\rm ext}\,1}^i,\delta\vartheta_1^i)=-(F'\varepsilon^i,\,(n/r)\tilde{\varepsilon}^i)$. By the derivative of Eq.~\eqref{eq:vortex eq - F(r)}, $(F'\varepsilon^i,\,(n/r)\tilde{\varepsilon}^i)$ solves the homogeneous Eqs.~\eqref{eq:radial equations} with $k=1$ (appendix~\ref{app:translation term}). Its Wronskian with $(a_{{\rm ext}\,1},\vartheta_1)$ is $\varepsilon_iW^i$, where
\begin{equation}\label{def:W}
    W^i\equiv r\left(a^i_{{\rm ext}\,1}F''-F'\frac{\partial a^i_{{\rm ext}\,1}}{\partial r}\right)+\frac{nF^2}{r}\frac{\partial\left(r\,\tilde{\vartheta}^i_1\right)}{\partial r}~.
\end{equation}
If $(a_{{\rm ext}\,1},\vartheta_1)$ solves the homogeneous equations, $W^i$ does not depend on $r$. For the solution finite at $u=0$, as $F=\mathcal{O}(r^n)$ by Eq.~\eqref{eq:F small r}, $W^i$ vanishes at $r\rightarrow0$, and so it vanishes everywhere. Near $r=\rstar$, the homogeneous solutions are combinations of a term in $r$, a term in $r^{-1}$, and the growing and decaying terms of \S~\ref{sec:reg and sing}. Since $W^i$ does not depend on $r$, we evaluate it for each at $m_sr\rightarrow\infty$. There, the term $r\alpha^i$ in $\vartheta_1$, with $a_{{\rm ext}\,1}$ slaved to it, gives $W^i=2n\eta^2\tilde{\alpha}^i$. The term in $r^{-1}$ and the decaying term give $W^i=0$ (appendix~\ref{app:translation term}). Without a growing term, the finite solution thus has $\alpha^i=0$. That is, with $(a_{\rm ext},\vartheta)$ alone, the harmonic $k=1$ cannot be matched to nonzero $\bar{\vartheta}_1$.

We now include the right-hand sides of Eqs.~\eqref{eq:radial equations} with $k=1$. Besides the translation terms $c^iF'$ and $(n/r)F^2\tilde{c}^i$, they consist of terms from the curvature, at first order. With $\kappa_i\equiv\gamma^{ab}K_{iab}$, the Jacobian of Eq.~\eqref{def:mathcalD} is $\mathcal{D}=1+u^i\kappa_i+\mathcal{O}(\mathbf{K}^2)$. Its term $u^i\kappa_i$ adds $\kappa^iF'$ and $(n/r)F^2\tilde{\kappa}^i$ to the right-hand sides for $a_{{\rm ext}\,1}$ and $\vartheta_1$, respectively (appendix~\ref{app:translation term}). These have the form of the translation term, with $c^i$ replaced by $\kappa^i$. With both, Eqs.~\eqref{eq:radial equations} give
\begin{equation}\label{eq:d_r W^i with translation term}
    \frac{\partial W^i}{\partial r}=r\left({F'}^2+\frac{n^2F^2}{r^2}\right)\left(c^i+\kappa^i\right)~.
\end{equation}
The solutions finite at $u=0$ now form a two-parameter family, with the amplitude of the homogeneous one and $c^i$. Both the absence of the growing term at $r=\rstar$ and the equality (\emph{a}) can then be met.

Near $r=\rstar$, inside the tube, $\vartheta_1^i$ is a particular solution driven by $c^i+\kappa^i$, plus the homogeneous terms $r\alpha^i$ and $r^{-1}\beta^i$, and the growing and decaying terms. Outside, the bulk field is the particular solution driven by $\kappa^i$, plus $r\bar{\vartheta}_1^i$ and $r^{-1}q^i$. We take the particular solutions without terms in $r$, $r^{-1}$ and $e^{\pm m_sr}/\sqrt{m_sr}$. Their leading terms, $-(n/2)(\tilde{c}^i+\tilde{\kappa}^i)\,r\ln(r/\rstar)$ inside and $-(n/2)\tilde{\kappa}^i\,r\ln(r/\rstar)$ outside, are not analytic at $u=0$. Outside, the particular solution thus belongs to $\vartheta_{\rm sing}$, like the term $r^{-1}q^i$. The terms in $\kappa^i$ are the same on both sides of $r=\rstar$, while the terms in $c^i$ are present only inside. The continuity of $\vartheta$ and $\partial_r\vartheta$ at $r=\rstar$ therefore shifts the equalities (\emph{a}) and (\emph{b}) by terms in $c^i$ (appendix~\ref{app:translation term}),
\begin{equation}\label{eq:k=1 matching}
    \alpha^i=\bar{\vartheta}_1^i+\frac{n}{4}\,\tilde{c}^i\left(1+\mathcal{O}\!\left((m_s\rstar)^{-2}\right)\right)~,\qquad q^i=\beta^i+\frac{n}{4}\,\rstar^2\,\tilde{c}^i\left(1+\mathcal{O}\!\left((m_s\rstar)^{-2}\right)\right)~.
\end{equation}

The growing term is absent at $r=\rstar$ if and only if $W^i$, without a growing term contribution, takes at $r=\rstar$ the value that the bulk field gives there (appendix~\ref{app:translation term}). In the bulk field, the term $r\bar{\vartheta}_1^i$ gives $2n\eta^2\tilde{\bar{\vartheta}}_1^i$, as above, and the term $r^{-1}q^i$ gives zero. Its particular solution gives $(n^2\eta^2/2)(1+2n^2/(m_s\rstar)^2)\,\kappa^i$ at $r=\rstar$, up to terms of relative order $(m_s\rstar)^{-4}$. Inside the tube, $W^i$ vanishes at $r=0$, and Eq.~\eqref{eq:d_r W^i with translation term} gives its value at $r=\rstar$. The growing term is thus absent if and only if
\begin{equation}\label{eq:c with curvature}
    \left(c^i+\kappa^i\right)\int_0^{\rstar}\!dr\,r\left({F'}^2+\frac{n^2F^2}{r^2}\right)=2n\eta^2\,\tilde{\bar{\vartheta}}_1^i+\frac{n^2\eta^2}{2}\left(1+\frac{2n^2}{(m_s\rstar)^2}\right)\kappa^i~.
\end{equation}
This fixes $c^i$ at first order in terms of $\bar{\vartheta}_1$ and $\kappa$, i.e.\ of $B_{\rm reg}$ and $X$. In \S~\ref{sec:string eom}, we show that the variation of the action under a translation of the string is proportional to $c^i$, so that the equation of motion of $X$ is $c^i=0$.

For $n\geq2$, the harmonics $2\leq k<2n$ have no counterpart of $c^i$. The solutions excluded there by the finiteness at $u=0$ correspond to splitting the $n$-fold zero of $\phi$ into separate zeros. Their treatment needs additional collective coordinates, which we leave to future work. We take $n=1$ from here on, keeping $n$ in the formulas just to show where the winding enters.

\subsection{Power counting}\label{sec:power counting}

The worldsheet action $\Gamma_{\rm w.s.}$ of Eq.~\eqref{def:Gamma_ws} involves the solution inside the tube, and $B$ inside the tube, whose continuation in \S~\ref{sec:worldsheet and bulk actions} is yet to be fixed. Here we count the orders in $\rstar/L$ of the solution, fix the continuation of $B$, and count the order of its $\widetilde{H}$ inside the tube. From these, we find to which order each is needed for $\Gamma_{\rm w.s.}$ at a given order. The details are given in appendix~\ref{app D}.

The vortex is invariant under a rotation of the normal plane combined with a constant shift of its phase, so that the left-hand sides of Eqs.~\eqref{eq:radial equations} do not mix harmonics. A harmonic $k\geq1$ of the solution inside the tube therefore arises only through the following: $\mathcal{D}$ and $G^{ab}$, in which each power of $u$ comes with one power of $\mathbf{K}$; the $\bar{\vartheta}_k$, through the equality (\emph{a}); the translation term, whose coefficient $c^i$ is of first order by Eq.~\eqref{eq:c with curvature}; and products of harmonics, whose orders add. The harmonic $k$ of the solution is thus of order $k$. By the equality (\emph{b}), so is the harmonic $k$ of $\vartheta_{\rm sing}$. A transverse derivative of these harmonics does not raise the order, since they vary with $u$ on the scale $r$ or less. A worldsheet derivative raises it by one, so that $D_a\vartheta_k$ is of order $k+1$.

The harmonic $k=0$ is counted separately. Its equations have no source of zeroth order, since the vortex solves the equations of motion on a straight string. They have no source of first order either. Such a source would be linear in a quantity of first order, but those of harmonic $k=1$, such as $\mathbf{K}$, $\bar{\vartheta}_1^i$ and $c^i$, do not enter the harmonic $k=0$, and the others give no such source (appendix~\ref{app:power counting k=0}). The lowest sources are thus of second order. As in \S~\ref{sec:reg and sing}, the two homogeneous solutions finite at $u=0$ are fixed by the absence of the growing term at $r=\rstar$ and by the equality (\emph{a}). That of $a_{{\rm ext}\,0}$ has a growing term at $r=\rstar$, since otherwise it would be a zero mode of $\mathcal{A}_0$, which the vortex does not have (appendix~\ref{app:power counting k=0}). Its amplitude is thus set to zero, up to exponentially small terms. That of $\vartheta_0$ is a constant, set to $\bar{\vartheta}_0$ by the equality (\emph{a}). Hence $a_{{\rm ext}\,0}$ and $\vartheta_0-\bar{\vartheta}_0$ are of second order. We count $\vartheta_0-\bar{\vartheta}_0$ rather than $\vartheta_0$, since a constant shift of $\vartheta$ is a symmetry of the action. The harmonic $k=0$ of $\mathcal{J}_a$ thus differs from $\bar{\mathcal{J}}_a$ by $\partial_{\sigma^a}(\vartheta_0-\bar{\vartheta}_0)$, which is of third order.

The action $S$ does not depend on $B$ inside the tube, since Eq.~\eqref{eq:action assembled} involves $B$ only at $r\geq\rstar$. Yet, $\Gamma_{\rm w.s.}$ and $S_{\rm bulk}$ do, in ways that cancel each other. We fix the continuation so that, at each order in $\rstar/L$, $B$ inside the tube is the solution of the equations of motion of $S_{\rm bulk}$ alone, i.e.\ without the coupling to the worldsheet, that is regular at $u=0$ and equals the bulk field at $r=\rstar$. At leading order in $1/m_s^2$, $S_{\rm bulk}$ of Eq.~\eqref{eq:bulk action} is $\int d^{D+2}x\,\widetilde{H}^\rho\widetilde{H}_\rho/2$, by $\widetilde{H}^\mu\widetilde{H}_\mu=-H^2/(D+1)!$ (\S~\ref{sec:dual description}). Its equations of motion then state $\partial_\mu\widetilde{H}_\nu-\partial_\nu\widetilde{H}_\mu=0$. By Eq.~\eqref{def:H tilde reg}, $\widetilde{H}_{{\rm reg}\,\mu}=-\sqrt{2}\,\eta\,\partial_\mu\vartheta_{\rm reg}$, with $\vartheta_{\rm reg}$ analytic at $u=0$. $B_{\rm reg}$ thus solves these equations near the string, including at $u=0$, and is continued as itself.

For $B_{\rm sing}$, we use the components of $B$ in the adaptive coordinates. At leading order in $\rstar/L$, $\widetilde{H}$ is then computed as if the string were straight and $B$ depended on $u$ alone (appendix~\ref{app:continuation}). The component $B_{1\cdots D}\equiv B_{\sigma^1\cdots\sigma^D}$ gives $\widetilde{H}$ across the worldsheet, and the equations of motion make it obey the Laplace equation in $u$. The components $B_{j\,b_2\cdots b_D}$, with one index across and $b_2<\cdots<b_D$ along the worldsheet, give $\widetilde{H}$ along the worldsheet through their curls in $u$, which the equations of motion keep independent of $u$. We thus continue the harmonic $k$ of $B_{{\rm sing}\,1\cdots D}$ as $(r/\rstar)^k$ times its value at $r=\rstar$. In particular, the part dual to the winding, which grows as $\ln r$ outside the tube, is continued as a constant. On each $\sigma$, we extend the curl of each $B_{{\rm sing}\,j\,b_2\cdots b_D}$ to a constant, the integral of $B_{{\rm sing}\,j\,b_2\cdots b_D}\,du^j$ along the circle $r=\rstar$, in the direction of increasing $\varphi$, divided by $\pi\rstar^2$. The rest of $B_{\rm sing}$ does not enter $\widetilde{H}$ at this order. The field of the string is thus cut off at $r=\rstar$ in $S_{\rm bulk}$, and replaced inside the tube by a regular solution without source. Its source is spread over the cylinder $r=\rstar$, as for a classical electron modelled as a charged shell. Since the continued harmonics $k\geq1$ of $B_{{\rm sing}\,1\cdots D}$ vanish at $u=0$, the Kalb--Ramond coupling, which involves only $B_{1\cdots D}$ at $u=0$, sees $B_{\rm sing}$ only through its average over the circle $r=\rstar$.

With this continuation, $\widetilde{H}$ inside the tube is of first order at least, and its first-order part is uniform. By Eq.~\eqref{eq:theta reg near the worldsheet}, the first-order part of $\widetilde{H}_{\rm reg}$ there has the uniform components $-\sqrt{2}\,\eta\,\bar{\mathcal{J}}_a$ and $-\sqrt{2}\,\eta\,\bar{\vartheta}_{1i}$ of \S~\ref{sec:reg and sing}. For $B_{\rm sing}$, the harmonic $k=0$ of $B_{{\rm sing}\,1\cdots D}$, continued as a constant, gives no $\widetilde{H}$. Its harmonic $k=1$, of first order as that of $\vartheta_{\rm sing}$, is continued linearly in $u$, and gives a uniform $\widetilde{H}$ across the worldsheet. The constant curls give a uniform $\widetilde{H}$ along the worldsheet, which is of first order (appendix~\ref{app:continuation}). Consequently, the terms of $S_{\rm bulk}$ of higher order in $1/m_s^2$, which are at least quartic in $\widetilde{H}$, do not contribute to $\Gamma_{\rm w.s.}$ through second order.

We need the continuation only at leading order in $\rstar/L$. By Eq.~\eqref{eq:cylinder term}, the Kalb--Ramond coupling and the term in $\widetilde{H}^\rho\partial_\rho(\vartheta+\Theta)$ of $\Gamma_{\rm w.s.}$ sum to the last term of Eq.~\eqref{eq:R_ext theta action dualised}, which involves $B$ only at $r=\rstar$, and so does not depend on the continuation. $\Gamma_{\rm w.s.}$ thus depends on the continuation only through its terms in $H^2$ and $(H^2)^2$. As $B_{\rm reg}$ is continued as itself, only the continuation of $B_{\rm sing}$ has corrections, which come from the worldsheet derivatives and the curvature. The zeroth-order part of the continued $B_{\rm sing}$, the part dual to the winding continued as a constant, has no field strength whatever the geometry (appendix~\ref{app:continuation}). It does not depend on $u$, and its worldsheet derivatives cannot enter $\widetilde{H}$, since $B_{1\cdots D}$ already carries all the $D$ worldsheet indices. The corrections thus act only on the parts of first order and higher, and change $\widetilde{H}$ inside the tube at second order. As $\widetilde{H}$ there has no zeroth-order part, they change the terms in $H^2$ at third order, and those in $(H^2)^2$ at fifth order.

We now count to which order the solution inside the tube is needed. For given $X$, $a_{\rm loc}$ and $B$ at $r\geq\rstar$, $\Gamma_{\rm w.s.}$ is stationary at the solution under changes of $\vartheta$ and $a_{\rm ext}$ inside the tube that obey Eq.~\eqref{eq:leaving X translation untouched} and keep $a_{\rm ext}$ at $r=\rstar$ fixed. Indeed, the solution solves the equations of motion inside the tube up to the translation term, and the continuity of $\partial_r\vartheta$ at $r=\rstar$ is the equation of motion of the value of $\vartheta$ there (\S~\ref{sec:fields inside the tube}). A change of $\vartheta$ and $a_{\rm ext}$ inside the tube of order $N$ thus changes $\Gamma_{\rm w.s.}$ at order $2N$ through the terms quadratic in it, at order $N+1$ through the translation term, and at order $N+k$ through the change of the harmonic $k$ of $a_{\rm ext}$ at $r=\rstar$ (appendix~\ref{app:order N}). It also changes $B_{\rm sing}$, which changes $\Gamma_{\rm w.s.}$ only at order $N+1$ (appendix~\ref{app:order N}). Hence $\Gamma_{\rm w.s.}$ through order $N\geq1$ needs the solution inside the tube only through order $N-1$, except for $a_{{\rm ext}\,0}$ at $r=\rstar$, which it needs through order $N$. The latter is given by the solution of Eq.~\eqref{eq:eom for R_ext} with the bulk $\vartheta$ through order $N-1$, whose singular part is fixed by the solution inside the tube through order $N-1$ (appendix~\ref{app:order N}).

The solution inside the tube is the one at $a_{\rm loc}=0$ plus a response to $a_{\rm loc}$. Each source of the response carries a factor of first order besides $a_{\rm loc}$, so that the response is of second order (appendix~\ref{app:order N}). $\Gamma_{\rm w.s.}$ through second order thus needs only the solution at $a_{\rm loc}=0$ through first order, i.e.\ $\vartheta_0=\bar{\vartheta}_0$ and the harmonic $k=1$ of \S~\ref{sec:translation term}, and $a_{{\rm ext}\,0}$ at $r=\rstar$ through second order. We use them in \S~\ref{sec:ws action second order} to obtain $\Gamma_{\rm w.s.}$ through second order.

\section{Equation of motion of the string}\label{sec:string eom}

Up to here, $X$ has been arbitrary, and $c^i$ of Eq.~\eqref{eq:c with curvature} is in general nonzero. Here we derive the equation of motion of $X$ from the variation of the action under a translation of the string. We then write it as that of a Nambu--Goto string with a Kalb--Ramond coupling, with a tension fixed by the vortex, and show that it does not depend on $\rstar$, as required in \S~\ref{sec:tubular neighbourhood}. We use it in \S~\ref{sec:ws action second order} to reduce the worldsheet action at second order. The details are given in appendix~\ref{app F}.

Variations of $X$ along the worldsheet are reparametrisations of $\sigma$, which are gauge symmetries (\S~\ref{sec:adaptive coord and variables}). We thus consider a translation $\delta X^\mu=\varepsilon^i{n_i}^\mu$, with arbitrary $\varepsilon^i(\sigma)$. At fixed $a$ and $\vartheta$, it changes $\phi$ as the change $(\delta a_{{\rm ext}\,1}^i,\delta\vartheta_1^i)=-(F'\varepsilon^i,\,(n/r)\tilde{\varepsilon}^i)$ at fixed $X$ does (\S~\ref{sec:translation term}). Since the action depends on $X$, $a$ and $\vartheta$ only through $\phi$, it changes by the same amount under the two. This change of $a_{\rm ext}$ and $\vartheta$ extends outside the tube. Inside the tube, their equations of motion hold up to the translation term, and outside the tube without it. The surface terms at $r=\rstar$ from the two sides cancel by the continuity of $a_{\rm ext}$, $\vartheta$ and their radial derivatives (appendix~\ref{app:translation variation}). The change of the action thus comes from the translation term alone,
\begin{equation}\label{eq:translation variation}
    \delta S=2\pi\int d^D\!\sigma\sqrt{-\gamma}\;\varepsilon_i\,c^i\,I~,\qquad I\equiv\int_0^{\rstar}\!dr\,r\left({F'}^2+\frac{n^2F^2}{r^2}\right)~.
\end{equation}
As $I>0$, the equation of motion of $X$ is $c^i=0$. With
\begin{equation}\label{def:M}
    M\equiv I-\frac{n^2\eta^2}{2}\left(1+\frac{2n^2}{(m_s\rstar)^2}\right)~,
\end{equation}
Eq.~\eqref{eq:c with curvature} reads $c^iI=2n\eta^2\tilde{\bar{\vartheta}}_1^i-M\kappa^i$. The equation of motion of $X$ is therefore
\begin{equation}\label{eq:X eom first order}
    M\kappa^i=2n\eta^2\,\tilde{\bar{\vartheta}}_1^i~.
\end{equation}

To interpret $M$, we relate it to the energy of the straight string. The energy per unit length inside the radius $L$, $I_\varepsilon^0(L)$ of Eq.~\eqref{def:I_Epsilon^ell}, grows as $2\pi n^2\eta^2\ln L$ at $m_sL\gg1$, by Eq.~\eqref{eq:mucloud}. Removing this growth outside the tube defines the core tension at the scale $\rstar$,
\begin{equation}\label{def:mu core}
    \mucore(\rstar)\equiv\lim_{L\rightarrow\infty}\left[I_\varepsilon^0(L)-2\pi n^2\eta^2\ln\frac{L}{\rstar}\right]~.
\end{equation}
It equals the energy per unit length inside the tube, $I_\varepsilon^0(\rstar)$, up to terms of order $\eta^2(m_s\rstar)^{-2}$. For $n=1$ and the potential of Eq.~\eqref{def:example V}, $\mucore(\rstar)=2\pi\eta^2[\ln(m_s\rstar)+0.0343]$ (appendix~\ref{app:core tension}). By the Derrick identity of the vortex, which fixes its potential energy inside the tube, and by Eq.~\eqref{def:F profile expansion}, $2\pi M=\mucore(\rstar)-2\pi n^2\eta^2$ up to terms of order $\eta^2(m_s\rstar)^{-4}$ (appendix~\ref{app:core tension}), and Eq.~\eqref{eq:X eom first order} becomes
\begin{equation}\label{eq:NGKR}
    \left[\mucore(\rstar)-2\pi n^2\eta^2\right]\kappa^i=4\pi n\eta^2\,\tilde{\bar{\vartheta}}_1^i~.
\end{equation}
This is the equation of motion of a Nambu--Goto string with a Kalb--Ramond coupling. $\kappa_i=\gamma^{ab}K_{iab}$ contains the acceleration of the string and its spatial curvature with the same coefficient, as Lorentz invariance requires, so the inertia and the tension of the string are both $\mucore(\rstar)-2\pi n^2\eta^2$. The right-hand side is the force of the regular gradient on a string of winding $n$, perpendicular to the gradient. The part of $\vartheta_{\rm sing}$ driven by the curvature outside the tube supplies the further $-\pi n^2\eta^2[1+2n^2/(m_s\rstar)^2]$ in $2\pi M$, through its contribution to $W^i$ at $r=\rstar$ (Eq.~\eqref{eq:c with curvature}, \S~\ref{sec:translation term}).

The equation of motion does not depend on $\rstar$, as the $\rstar$-dependence of $M$, from inside the tube, cancels against that of $\bar{\vartheta}_1$, from the bulk field outside. By Eq.~\eqref{def:mu core}, $d\mucore/d\ln\rstar=2\pi n^2\eta^2$. Equivalently, $dM/d\ln\rstar=n^2\eta^2$ up to terms of order $\eta^2(m_s\rstar)^{-4}$, which needs the term in $(m_s\rstar)^{-2}$ present in $M$. The physical field $\vartheta$ does not depend on $\rstar$, but its split into $\vartheta_{\rm reg}$ and $\vartheta_{\rm sing}$ does, through the scale of the logarithm in $\vartheta_{\rm sing}$. At leading order, the part of $\vartheta_{\rm sing}$ driven by $\kappa^i$ is $-(n/2)\tilde{\kappa}^i\,r\ln(r/\rstar)$ (\S~\ref{sec:translation term}). With the scale changed to $\rstar'$, it is $-(n/2)\tilde{\kappa}^i\,r\ln(r/\rstar')$, and the remainder, $-(n/2)\tilde{\kappa}^i\,r\ln(\rstar'/\rstar)$, is linear in $r$ and moves to $\vartheta_{\rm reg}$. Hence $d\bar{\vartheta}_1^i/d\ln\rstar=-(n/2)\tilde{\kappa}^i$, and so $d\tilde{\bar{\vartheta}}_1^i/d\ln\rstar=(n/2)\kappa^i$. Both sides of Eq.~\eqref{eq:X eom first order} thus change by $n^2\eta^2\kappa^i\,d\ln\rstar$. Likewise, Ref.~\cite{Battye:2026b} made use of the renormalised tension and the renormalised force in the Kalb--Ramond equation of motion for comparison with field theory simulation. By Eq.~\eqref{def:mu core}, the constant in Eq.~\eqref{eq:NGKR} can also be absorbed into the scale, $\mucore(\rstar)-2\pi n^2\eta^2=\mucore(\rstar/e)$: for the regular field defined with $\ln(r/\rstar)$, the tension that multiplies $\kappa_i$ is the core tension at $\rstar/e$. The constant is therefore fixed once $\vartheta_{\rm reg}$ is defined, and is not by itself an offset of the physical tension.

\section{Worldsheet action at second order (n=1)}\label{sec:ws action second order}
\subsection{The collected action}\label{sec:collected action}

By \S~\ref{sec:power counting}, $\Gamma_{\rm w.s.}$ of Eq.~\eqref{def:Gamma_ws} through second order needs only the solution inside the tube at $a_{\rm loc}=0$ through first order, and $a_{{\rm ext}\,0}$ at $r=\rstar$ through second order. Here we evaluate it with these, and collect the result into worldsheet operators. We leave $S_{\rm loc}$, $S_{\rm mix}$ and the other terms with the amplitudes $\lambda_{0p}$ of the localised modes to future work. We also truncate in $1/(m_s\rstar)$. $S_{\rm bulk}$ of Eq.~\eqref{eq:bulk action} is kept through order $m_s^{-2}$, and its terms of order $m_s^{-4}$ are smaller than its leading term by a factor of order $(m_s\rstar)^{-4}$ (\S~\ref{sec:bulk outside the tube}). Without them, the action misses contributions of order $\eta^2\rstar^N(m_s\rstar)^{-4}$, up to logarithms of $m_s\rstar$, to the coefficient of an operator of order $N$. We therefore drop terms of this size in $\Gamma_{\rm w.s.}$. The details are given in appendix~\ref{app E}.

Besides $S_{\rm loc}$ and $S_{\rm mix}$, $\Gamma_{\rm w.s.}$ consists of $S_{\rm w.s.}$, the Kalb--Ramond coupling, and the integral over the tube in Eq.~\eqref{def:Gamma_ws}. In $S_{\rm w.s.}=S_{\rm ext}|_{r<\rstar}$, we expand $\mathcal{D}$ to second order in the curvature, substitute $R_{\rm ext}=F+a_{\rm ext}$ and the harmonics of $a_{\rm ext}$ and $\vartheta$, and integrate over $\varphi$ (appendix~\ref{app:S_ws second order}). The terms of $S_{\rm frozen}$ of Eq.~\eqref{eq:coreaction_frozen} inside the tube give $-\int d^D\!\sigma\sqrt{-\gamma}\,[I_\varepsilon^0(\rstar)+(\mathcal{R}/4)\,I_\varepsilon^2(\rstar)]$, where $\mathcal{R}\equiv\kappa_i\kappa^i-K_{iab}K^{iab}$ is the Ricci scalar of the worldsheet, by the Gauss equation. The phase gradient along the worldsheet gives $-2\pi\gamma^{ab}\bar{\mathcal{J}}_a\bar{\mathcal{J}}_b\int_0^{\rstar}dr\,rF^2$, since the harmonic $k=0$ of $\mathcal{J}_a$ is $\bar{\mathcal{J}}_a$ up to third order (\S~\ref{sec:power counting}). The harmonic $k=1$ gives terms quadratic in $a_{{\rm ext}\,1}$ and $\vartheta_1$, and terms linear in them and in $\kappa^i$, from the term $u^i\kappa_i$ of $\mathcal{D}$. Two terms at $r=\rstar$, with $a_{{\rm ext}\,0}$ and $a_{{\rm ext}\,1}$ there, are of the size we drop.

As noted in \S~\ref{sec:power counting}, the Kalb--Ramond coupling involves $B_{1\cdots D}$ only at $u=0$. Together with the term $-\sqrt{2}\,\eta\,\widetilde{H}^\rho\partial_\rho\Theta$ of the integral over the tube, it gives (appendix~\ref{app:coupling second order})
\begin{equation}\label{eq:coupling to the average}
    -2\sqrt{2}\,\pi n\eta\int d^D\!\sigma\,\langle B_{1\cdots D}\rangle~,
\end{equation}
where $\langle\cdots\rangle$ denotes the average over the circle $r=\rstar$. As $B_{\rm reg}$ is analytic at $u=0$, $\langle B_{{\rm reg}\,1\cdots D}\rangle$ is its value at $u=0$, plus $\rstar^2/4$ times its Laplacian in $u$ there, up to terms of fourth order. By Eq.~\eqref{def:H tilde reg}, this Laplacian is fixed by $\kappa^i$ and $\bar{\vartheta}_1^i$. This part of Eq.~\eqref{eq:coupling to the average} thus gives the Kalb--Ramond coupling of $B_{\rm reg}$ at the worldsheet, and a term in $\kappa_i\tilde{\bar{\vartheta}}_1^i$. $\langle B_{{\rm sing}\,1\cdots D}\rangle$ is fixed by the solution inside the tube, through the equality (\emph{b}) of \S~\ref{sec:reg and sing}. We obtain it by integrating Eq.~\eqref{eq:B_sing average radial} with the bulk field near $r=\rstar$ obtained through first order. It gives a term of zeroth order, of order $\eta^2(m_s\rstar)^{-2}$, terms in $\mathcal{R}$ and in $\kappa_i\kappa^i$, of order $\eta^2\rstar^2$, and terms with $c^i$, which vanish on the equation of motion of $X$ (\S~\ref{sec:string eom}).

Inside the tube, $\widetilde{H}$ is of first order and uniform at this order (\S~\ref{sec:power counting}). The term in $(H^2)^2$ of the integral over the tube is thus of fourth order, and the terms in $H^2$ and in $\widetilde{H}^\rho\partial_\rho\vartheta$ are of second order. The components of $\widetilde{H}$ along the worldsheet are set by their fluxes through the disc $r<\rstar$, which are those of $-\sqrt{2}R^2\mathcal{J}_a/\eta$ (appendix~\ref{app:continuation}). Up to terms with $a_{\rm loc}$ and terms of the size we drop, they give $\pi\eta^2\rstar^2\gamma^{ab}\bar{\mathcal{J}}_a\bar{\mathcal{J}}_b$. The components across the worldsheet are set by the continuity of $B$ at $r=\rstar$, and give terms quadratic in $\vartheta_1$ at $r=\rstar$ (appendix~\ref{app:tube integral second order}).

Several of these terms are quadratic in $\kappa^i$ and $\bar{\vartheta}_1^i$. This is because $a_{{\rm ext}\,1}$ and $\vartheta_1$ inside the tube are linear in them at first order, through their source terms (Eqs.~\eqref{eq:k=1 equations}), through $c^i$ solving the Wronskian condition of Eq.~\eqref{eq:c with curvature} and through the matching at $r=\rstar$. The terms of $S_{\rm w.s.}$ with $a_{{\rm ext}\,1}$ and $\vartheta_1$, and those from the components of $\widetilde{H}$ across the worldsheet, are thus quadratic in $\kappa^i$ and $\bar{\vartheta}_1^i$. Collecting them together, including the terms in $\kappa_i\kappa^i$, in $\kappa_i\tilde{\bar{\vartheta}}_1^i$ and with $c^i$ from Eq.~\eqref{eq:coupling to the average}, we write the sum of the terms quadratic in $\kappa^i$ and $\bar{\vartheta}_1^i$ as $\int d^D\!\sigma\sqrt{-\gamma}\,\mathcal{P}$, with
\begin{equation}\label{def:P}
    \mathcal{P}=-\left(\mu_{\kappa\kappa}\,\kappa_i\kappa^i+\mu_{\kappa\tilde{\vartheta}}\,\kappa_i\tilde{\bar{\vartheta}}_1^i+\mu_{\vartheta\vartheta}\,\bar{\vartheta}_{1\,i}\bar{\vartheta}_1^i\right)~.
\end{equation}
The coefficients are integrals over the tube of the responses of $a_{{\rm ext}\,1}$ and $\vartheta_1$ to $\kappa^i$ and $\bar{\vartheta}_1^i$, and terms at $r=\rstar$ (appendix~\ref{app:quadratic form}). A term in $\kappa_i\bar{\vartheta}_1^i$ does not arise.

Collecting these, $\Gamma_{\rm w.s.}$ through second order, without the terms with the $\lambda_{0p}$, is
\begin{equation}\label{eq:Gamma_ws collected}
\begin{split}
    \Gamma_{\rm w.s.}=&\,-\frac{2\sqrt{2}\,\pi n \eta }{D!}\int d^D\!\sigma\,\epsilon^{a_1\cdots a_D}\frac{\partial X^{\mu_1}}{\partial\sigma^{a_1}}\cdots\frac{\partial X^{\mu_D}}{\partial\sigma^{a_D}}\,B_{{\rm reg}\,\mu_1\cdots\mu_D}\\[3pt]
    &\,-\int d^D\!\sigma\sqrt{-\gamma}\left(\mu_c+\mu_\mathcal{R}\,\mathcal{R}+\mu_\parallel\,\gamma^{ab}\bar{\mathcal{J}}_a\bar{\mathcal{J}}_b\right)+\int d^D\!\sigma\sqrt{-\gamma}\;\mathcal{P}~,
\end{split}
\end{equation}
with
\begin{equation}\label{eq:mu c R par}
    \mu_c=I_\varepsilon^0(\rstar)-\frac{4\pi n^4\eta^2}{(m_s\rstar)^2}~,\qquad\mu_\mathcal{R}=\frac{I_\varepsilon^2(\rstar)}{4}-\frac{\pi n^2\eta^2\rstar^2}{2}~,\qquad\mu_\parallel=-2\pi\int_0^{\rstar}\!dr\,r\left(\eta^2-F^2\right)~.
\end{equation}
In $\mu_c$ and $\mu_\mathcal{R}$, the first terms come from $S_{\rm w.s.}$, and the second from $\langle B_{{\rm sing}\,1\cdots D}\rangle$. $\mu_\parallel$ combines the terms from $S_{\rm w.s.}$ and from the components of $\widetilde{H}$ along the worldsheet.

The first line of Eq.~\eqref{eq:Gamma_ws collected} is the Kalb--Ramond coupling of the string to $B_{\rm reg}$, the independent bulk variable, and $\mu_c$ multiplies the Nambu--Goto term. For $D=2$, $\int d^2\sigma\sqrt{-\gamma}\,\mathcal{R}$ is topological by the Gauss--Bonnet theorem, and does not affect the local dynamics~\cite{Polyakov:1986}. $\mu_\parallel$ multiplies the square of the regular gradient along the worldsheet. By Eq.~\eqref{def:F profile expansion}, $\mu_\parallel\simeq-4\pi n^2\eta^2\ln(m_s\rstar)/m_s^2$ at $m_s\rstar\gg1$. All the coefficients depend on $\rstar$, and as stated in \S~\ref{sec:tubular neighbourhood}, this dependence must cancel against that of $S_{\rm bulk}$ and of the coupling to $B_{\rm reg}$. $B_{\rm reg}$ at the string depends on $\rstar$, since a change of $\rstar$ moves the part of $B_{\rm sing}$ constant in $r$ into $B_{\rm reg}$. In the next subsection, we reduce $\mathcal{P}$ by the equation of motion of $X$ of \S~\ref{sec:string eom}.

\subsection{Reduction by the EOM}\label{sec:reduction}

Using Eq.~\eqref{eq:X eom first order}, we can reduce the three couplings quadratic in $\kappa^i$ and $\bar{\vartheta}_1^i$ to one, $\bar{\vartheta}_{1\,i}\bar{\vartheta}_1^i$, leaving four operators in the second line of Eq.~\eqref{eq:Gamma_ws collected}. For this, we split $\mathcal{P}$ of Eq.~\eqref{def:P} as
\begin{equation}\label{eq:P split}
    \mathcal{P}=-\mu_\perp\,\bar{\vartheta}_{1\,i}\bar{\vartheta}_1^i+2\pi\varepsilon_i\left(2n\eta^2\,\tilde{\bar{\vartheta}}_1^i-M\kappa^i\right)~,
\end{equation}
where $2n\eta^2\tilde{\bar{\vartheta}}_1^i-M\kappa^i$ vanishes by the first-order equation of motion, and
\begin{equation}\label{def:mu perp}
    \mu_\perp\equiv\mu_{\vartheta\vartheta}+\Lambda\,\mu_{\kappa\tilde{\vartheta}}+\Lambda^2\mu_{\kappa\kappa}~,\quad\varepsilon^i\equiv\frac{1}{2\pi M}\left[\mu_{\kappa\kappa}\,\kappa^i+\left(\mu_{\kappa\tilde{\vartheta}}+\Lambda\,\mu_{\kappa\kappa}\right)\tilde{\bar{\vartheta}}_1^i\right]~,\quad\Lambda\equiv\frac{2n\eta^2}{M}~.
\end{equation}
The last term of Eq.~\eqref{eq:P split} is proportional to the first-order equation of motion. By Eq.~\eqref{eq:translation variation}, with $c^iI=2n\eta^2\tilde{\bar{\vartheta}}_1^i-M\kappa^i$, it is precisely the change of the action under the shift $X^\mu\rightarrow X^\mu+\varepsilon^i{n_i}^\mu$, which is of first order. Redefining $X^\mu$ by this shift removes the term, and changes the rest of the action only at third order. The redefined $X^\mu$ no longer sits exactly at the zero of the field. This reduces the three couplings to one, and $\Gamma_{\rm w.s.}$ through second order, without the terms with the $\lambda_{0p}$, becomes
\begin{equation}\label{eq:Gamma_ws reduced}
\begin{split}
    \Gamma_{\rm w.s.}=&\,-\frac{2\sqrt{2}\,\pi n \eta }{D!}\int d^D\!\sigma\,\epsilon^{a_1\cdots a_D}\frac{\partial X^{\mu_1}}{\partial\sigma^{a_1}}\cdots\frac{\partial X^{\mu_D}}{\partial\sigma^{a_D}}\,B_{{\rm reg}\,\mu_1\cdots\mu_D}\\[3pt]
    &\,-\int d^D\!\sigma\sqrt{-\gamma}\left(\mu_c+\mu_\mathcal{R}\,\mathcal{R}+\mu_\parallel\,\gamma^{ab}\bar{\mathcal{J}}_a\bar{\mathcal{J}}_b+\mu_\perp\,\bar{\vartheta}_{1\,i}\bar{\vartheta}_1^i\right)~.
\end{split}
\end{equation}
On the first-order equation of motion, $\mathcal{P}=-\mu_\perp\bar{\vartheta}_{1\,i}\bar{\vartheta}_1^i$. $\mu_\perp$ is thus given by the responses of $a_{{\rm ext}\,1}$ and $\vartheta_1$ there, and terms at $r=\rstar$ (appendix~\ref{app:reduction}). The terms of order $\eta^2/m_s^2$ written out in $\mu_{\kappa\kappa}$, $\mu_{\kappa\tilde{\vartheta}}$ and $\mu_{\vartheta\vartheta}$ of appendix~\ref{app:quadratic form} cancel in $\mu_\perp$.

No independent operator $\kappa_i\kappa^i$ survives. For $D=2$, as $\int d^2\sigma\sqrt{-\gamma}\,\mathcal{R}$ is topological, there is thus no rigidity operator at second order. The finite thickness of the string enters at this order through $\mu_\perp$, the coefficient of the square of the regular gradient across the string, and through $\mu_\parallel$, that along it. The separate values of $\mu_{\kappa\kappa}$, $\mu_{\kappa\tilde{\vartheta}}$ and $\mu_{\vartheta\vartheta}$ depend on the definition of the collective coordinate, here the zero of the field (\S~\ref{sec:adaptive coord and variables}), while $\mu_\perp$ does not.

As stated in \S~\ref{sec:collected action}, the four coefficients in Eq.~\eqref{eq:Gamma_ws reduced} depend on $\rstar$, and this dependence must cancel against that of $S_{\rm bulk}$ and of the coupling to $B_{\rm reg}$. Here, we work out this cancellation explicitly only for $\mu_\perp$. We call the change of a quantity with $\rstar$ at fixed physical field its running, and write the formulas for $n=1$. On the first-order equation of motion, $\kappa^i=\Lambda\tilde{\bar{\vartheta}}_1^i$. The logarithm in $\vartheta_{\rm sing}$ makes $\bar{\vartheta}_1^i$ and $\Lambda$ run,
\begin{equation}\label{eq:running}
    \frac{d\bar{\vartheta}_1^i}{d\ln\rstar}=\frac{\Lambda}{2}\,\bar{\vartheta}_1^i~,\qquad\frac{d\Lambda}{d\ln\rstar}=-\frac{\Lambda^2}{2}~,
\end{equation}
so that $\Lambda\bar{\vartheta}_1^i$, i.e.\ the curvature, does not run. The two relations are $d\bar{\vartheta}_1^i/d\ln\rstar=-\tilde{\kappa}^i/2$ and $dM/d\ln\rstar=\eta^2$ of \S~\ref{sec:string eom}, on the equation of motion. Writing
\begin{equation}\label{eq:mu perp form}
    \mu_\perp=\pi\eta^2\left[\frac{3\Lambda^2}{8}\,\rstar^2+\frac{\mathsf{R}(\rstar)}{m_s^2}\right]~,
\end{equation}
the first term is the leading term of $\mu_\perp$ at $m_s\rstar\gg1$, and its running is cancelled exactly by that of $S_{\rm bulk}$ with the continued field (appendix~\ref{app:running}). At order $\eta^2/m_s^2$, the running of the term in $\mathsf{R}$ cancels those of $S_{\rm bulk}$, including its term in $1/m_s^2$, and of the coupling to $B_{\rm reg}$ if and only if
\begin{equation}\label{eq:R flow}
    \frac{d\mathsf{R}}{d\ln\rstar}+\Lambda\,\mathsf{R}=-8-10\Lambda-\frac{3}{2}\Lambda^2~.
\end{equation}
With $2/\Lambda=M/\eta^2=\ln(m_s\rstar)+c_M$, where $c_M=-0.9657$ for the potential of Eq.~\eqref{def:example V} (appendix~\ref{app:core tension}), its general solution is
\begin{equation}\label{eq:R solution}
    \mathsf{R}=-\frac{8}{3}\ln(m_s\rstar)+c_0-3\Lambda+c_2\Lambda^2~,\qquad c_0=-10-\frac{8}{3}\,c_M~.
\end{equation}

The constant $c_2$ is not fixed by the running, as $\Lambda^2$ solves the homogeneous equation. It depends on the core profile, through Eq.~\eqref{eq:mu perp} of appendix~\ref{app:reduction}. On the equation of motion, $\Lambda^2\bar{\vartheta}_{1\,i}\bar{\vartheta}_1^i=\kappa_i\kappa^i$, which does not run. The term of $\mu_\perp$ with $c_2$ thus gives a term of the action that does not depend on $\rstar$, $-\pi c_2(\eta^2/m_s^2)\,\kappa_i\kappa^i$ on the equation of motion. It is the only constant in $\mu_\perp$ at this order that the running does not fix. This does not contradict the absence of an independent operator $\kappa_i\kappa^i$. This term arises only from rewriting $\Lambda^2\bar{\vartheta}_1^i\bar{\vartheta}_{1i}$ using the equation of motion, so the constant does not add an independent operator.

\section{Conclusions}
\label{sec:conclusions}

For a local string the tension entering the Nambu--Goto action can be calculated by integrating the energy density of the straight string over the plane transverse to it. For a global string this integral diverges logarithmically. Introducing an infrared cutoff of order the radius of curvature of the string gives the correct coefficient of the large logarithm in the tension. It does not enable one to calculate the constant accompanying the logarithm. An attempt to calculate finite-width corrections in the same way encounters power divergences already at second order in the extrinsic curvature. In both cases the difficulty arises because the axion field at large distances from a curved string cannot be inferred from the profile of a straight string.

In this paper we have derived the effective action of a global string by matching the theory of a complex scalar field onto a theory of a string coupled to a Kalb--Ramond field. The separation of the two contributions to the action in~\eqref{eq:effective action} involves an arbitrary distance $\rstar$, large compared with the width of the string but small compared with its radius of curvature. The winding of the phase fixes the normalisation of the Kalb--Ramond coupling exactly. In order to calculate the force on the string one must in addition specify how the singular part of its own field is to be subtracted. We have given a local prescription for performing this subtraction. It defines the regular field $B_{\rm reg}$ in terms of which the worldsheet action is expressed.

In the matching calculation the equation of motion of the string emerges as a consistency condition on the solution for the dipole harmonic. The two derivatives of the static vortex solution with respect to its position are zero modes of the linearised field equations. As a consequence, the boundary data for the dipole harmonic at the surface of the tube cannot be specified arbitrarily if the solution is required to be regular at the origin. In Section~\ref{sec:translation term} we have shown how this restriction is removed by treating the position of the string as a collective coordinate. The condition that the action be stationary with respect to variations of this coordinate then yields the Nambu--Goto--Kalb--Ramond equation of motion~\eqref{eq:NGKR}.

Of particular interest for applications is the coefficient of the mean curvature in this equation. For the quartic potential and a string of unit winding we find, up to power corrections in $1/(m_s\rstar)$,
\begin{equation}
    \mucore(\rstar)-2\pi\eta^2=2\pi\eta^2\big[\ln(m_s\rstar)-0.9657\big]\,.
\end{equation}
The two contributions to the constant in this expression have quite different origins. The finite part of the energy per unit length inside the tube, in units of $2\pi\eta^2$, is $0.0343$. Half of the $-1$ arises from the change in the axion field outside the tube induced by the curvature of the string. With our definition of the regular field both contributions are calculable. Taken by itself, however, the number $-0.9657$ has no physical significance. A change in the subtraction prescription moves a finite term from one side of~\eqref{eq:NGKR} to the other.

This observation is relevant to recent comparisons of the motion of string loops in the Kalb--Ramond theory and in numerical simulations of the underlying field theory~\cite{Kaltschmidt:2026,Battye:2026b}. There, as here, the tension and the force both depend on an arbitrary intermediate scale, and the two dependencies cancel in the equation of motion. In our formalism, an increase of the matching radius by a factor of two increases the tension of a string of unit winding by $2\pi\eta^2\ln 2$, to the accuracy quoted above. The force per unit length changes by $2\pi\eta^2\ln 2$ times the mean curvature, leaving the motion of the loop unaffected. Once the prescription for evaluating the force has been specified, the constant accompanying the logarithm in the tension can no longer be adjusted independently.

Our result for the worldsheet action to second order in $\rstar/L$ is given in~\eqref{eq:Gamma_ws reduced}. As a consequence of the power counting derived in Section~\ref{sec:power counting}, the first-order solution for the fields inside the tube suffices for this calculation. Details are given in Appendix~\ref{app E}. In four space-time dimensions the integral of the intrinsic curvature does not affect the local equations of motion, and terms involving the square of the mean curvature can be eliminated by a displacement of the worldsheet. There is thus no independent rigidity term at this order. In the absence of excitations of the internal modes, the leading effects of the finite width of the string on the local worldsheet dynamics are described by two coefficients, $\mu_\perp$ and $\mu_\parallel$. They measure the response of the string to gradients of the regular part of the axion field normal and tangential to the worldsheet, respectively. For $\mu_\perp$ we have traced the cancellation of the dependence on $\rstar$ between the bulk action, the Kalb--Ramond coupling and the local terms in the worldsheet action. Including corrections of relative order $1/(m_s\rstar)^2$, the cancellation holds if and only if $\mu_\perp$ obeys the evolution equation~\eqref{eq:R flow}. This equation determines $\mu_\perp$ up to a single constant fixed by the core profile.

In deriving the effective action we have dualised the phase of the scalar field only outside the tube. This distinction is important for the study of the internal modes of the string. Expanding the dual action in radial fluctuations at fixed $B$ would give rise to a fluctuation operator which is unbounded from below. In the original variables only the azimuthally symmetric radial fluctuations of a straight string decouple from the phase~\cite{BlancoPillado:2021}. In Section~\ref{sec:localised modes} we have identified those modes which are localised well inside the tube. We have not included their couplings in~\eqref{eq:Gamma_ws reduced}. In particular, the effective action given here does not describe the emission of massive radial quanta when the sum of the frequencies of two or more excitations exceeds $m_s$. Finally, extending the analysis to strings of winding number $n\geq 2$ would require additional collective coordinates describing the splitting of the multiple zero of the scalar field.

The application of these results to the calculation of the axion relic density requires a study of the motion of many strings and of the spectrum of the radiation they emit. The large logarithm relevant to this problem is $\ln(m_s/H)$, which is of order 70 at the QCD transition. The extrapolation of the results of field-theory simulations to this value remains a major source of uncertainty in the prediction of the axion mass~\cite{Gorghetto:2018,Buschmann:2022,Saikawa:2024,Benabou:2024,Correia:2025}. The cancellation of the matching radius $\rstar$ in the equation of motion of a single string leaves open the question of which length scales in a network determine the argument of the physical logarithm. To answer this question one must solve for the axion field sourced by the strings. We leave this problem for future work.

\section*{Acknowledgments}
We thank Alex Pomarol for his involvement in the initial stages of this work and for useful discussions.
H.K. thanks G\'eraldine Servant, Giovanni Villadoro and Keisuke Harigaya for useful discussions at an early stage of this work, and Dhong Yeon Cheong and Yvonne Wong for their hospitality during visits to the University of Chicago and UNSW Sydney, respectively, where parts of this work were completed.
S.J.L. is partly supported by the Samsung Science and Technology Foundation under
Project Number SSTF-BA2201-06.


\appendix

\section{Geometry and field variables}
\label{app A}

\subsection{Adaptive coordinate geometry}\label{app:adaptive coord. geo.}

Associated with each normal direction ${n_i}^\mu$ is an extrinsic curvature tensor
$K_{i\,ab} \equiv n_{i\mu;\nu} {e_a}^\mu {e_b}^\nu$, symmetric in $a\leftrightarrow b$. Plus, the string worldsheet has co-dimension greater than one, and consequently exhibits non-trivial geometry in the normal bundle. This additional geometric structure is encoded in the normal connection $\omega_{a\,ij}=n_{i\mu;\nu} {e_a}^\nu {n_j}^\mu$, which describes rotations of the normal frame along the worldsheet. One may note the anti-symmetry property of the connection in $i\leftrightarrow j$.

The Jacobian matrix for the coordinate transformation to the adaptive coordinates is
\begin{equation}
\begin{split}
    \frac{\partial x^\mu}{\partial\zeta^a}=\frac{\partial X^\mu}{\partial\sigma^a}+u^i\frac{\partial {n_i}^\mu}{\partial\sigma^a}={e_a}^\mu(\sigma)+u^i\frac{\partial {n_i}^\mu}{\partial\sigma^a}(\sigma),\quad\frac{\partial x^\mu}{\partial\zeta^i}={n_i}^\mu(\sigma)~.
\end{split}
\end{equation}
With these, using the decomposition of the metric into tangential and normal components,
\begin{equation}\label{eq:metric decomposition - CS}
    g_{\mu\nu}=\gamma^{ab}e_{a\mu}e_{b\nu}+\delta^{ij}n_{i\mu} n_{j\nu}~,
\end{equation}
the metric components $G_{AB}=g_{\mu\nu}(\partial x^\mu/\partial\zeta^A)(\partial x^\nu/\partial\zeta^B)$ in the adaptive coordinates are found as
\begin{equation}\label{eq:metric in adaptive coords - CS}
\begin{split}
    G_{a\,b}=&\left(\delta_a^c+u^i{K_{ia}}^c\right)\,\gamma_{cd}\,\left(\delta_b^d+u^j{{K_j}^d}_b\right) + u^i{\omega_{ai}}^k\delta_{k\ell}u^j{\omega_{bj}}^\ell~,\\[7pt]
    G_{i\,a}=&\,u^j\omega_{aji}~,\qquad G_{i\,j}=\delta_{ij}~.
\end{split}
\end{equation}

Noting the factorisation of the metric $G_{AB}$
\begin{equation}\label{eq:metric factorisation - CS}
    \mathbf{G}=\begin{pmatrix}
        \mathbf{A} & \mathbf{B} \\
        \mathbf{0} & \mathbf{C}
    \end{pmatrix}\begin{pmatrix}
        \mathbf{D} & \mathbf{0} \\
        \mathbf{0} & \mathbf{E}
    \end{pmatrix}\begin{pmatrix}
        \mathbf{A}^T & \mathbf{0} \\
        \mathbf{B}^T & \mathbf{C}^T
    \end{pmatrix}~,
\end{equation}
with $\mathbf{G}$ denoting the $(D+2)\times(D+2)$ matrix  with components $\mathbf{G}_{AB}=G_{AB}$, $\mathbf{A}$ and $\mathbf{D}$ denoting the $D\times D$ matrices with components $\mathbf{A}_{ab}=\delta_a^b+u^i {K_{i a}}^{b}$ and $\mathbf{D}_{ab}=\gamma_{ab}$, $\mathbf{B}$ denoting the $D\times 2$ matrix with components $\mathbf{B}_{a i}=u^j {\omega_{a j}}^{i}$, $\mathbf{C}$ the $2\times2$ matrix with components $\mathbf{C}_{ij}=\delta_i^j$, and $\mathbf{E}_{ij}=\delta_{ij}$, the Jacobian determinant is found as
\begin{equation}\label{eq:Jacobian for coord. transf. around CS}
    \left|\det_{\mu,A}\left(\frac{\partial x^\mu}{\partial \zeta^A}\right)\right|=\sqrt{\frac{\det_{AB}G_{AB}}{\det_{\mu\nu}g_{\mu\nu}}}=\sqrt{\frac{\left(\det\mathbf{A}\det\mathbf{C} \right)^2\det\mathbf{D}\,\det\mathbf{E}}{\det_{\mu\nu}g_{\mu\nu}}}=\sqrt{-\gamma}\,\mathcal{D}~.
\end{equation}
Here we define
\begin{equation}\label{def:mathcalD}
    \mathcal{D}(\sigma,u)\equiv\det\left(\mathbf{1}+u\cdot\mathbf{K}\right),
\end{equation}
with $\mathbf{K}_i(\sigma)$ denoting the $D\times D$ matrix with components ${K_{i a}}^{b}(\sigma)$ and $u\cdot\mathbf{K}\equiv u^i\mathbf{K}_i$. Similarly, the inverse metric follows from the factorisation as
\begin{equation}\label{eq:inv metric in adaptive coordinates - CS}
\begin{split}
    \mathbf{G}^{-1}&=\begin{pmatrix}
        {\mathbf{A}^{-1}}^T & \mathbf{0} \\
        -\left(\mathbf{A}^{-1}\,\mathbf{B}\,\mathbf{C}^{-1}\right)^T & {\mathbf{C}^{-1}}^T
    \end{pmatrix}\begin{pmatrix}
        \mathbf{D}^{-1} & \mathbf{0} \\
        \mathbf{0} & \mathbf{E}^{-1}
    \end{pmatrix}\begin{pmatrix}
        \mathbf{A}^{-1} & -\mathbf{A}^{-1}\,\mathbf{B}\,\mathbf{C}^{-1} \\
        \mathbf{0} & \mathbf{C}^{-1}
    \end{pmatrix}~,
\end{split}
\end{equation}
whose components are
\begin{equation}\label{eq:inv metric in adaptive coordinates - CS - components}
\begin{split}
    G^{a\,b}&={\left(\frac{1}{\mathbf{1}+u\cdot\mathbf{K}}\right)_c}^a\gamma^{cd}{\left(\frac{1}{\mathbf{1}+u\cdot\mathbf{K}}\right)_d}^b~,\\[7pt]
    G^{a\,i}&=-G^{ab}\,u^j\,{\omega_{bj}}^i~,\qquad G^{i\,j}=\delta^{ij}+G^{ab}\,u^k\,{\omega_{ak}}^i\,u^\ell\,{\omega_{b\ell}}^j~.
\end{split}
\end{equation}
With the Jacobian and the inverse metric, the spacetime measure and the kinetic terms of the action  Eq.~\eqref{eq:complex phi action in R theta} are obtained with
\begin{equation}\label{eq:df dot dh in adaptive coord.}
\begin{split}
    d^{D+2}x=&\,d^D\!\sigma \sqrt{-\gamma(\sigma)}\,d^2\!u\,\mathcal{D}(\sigma,u)\\[3pt]
    g^{\mu\nu}\partial_\mu f^*\partial_\nu h=&\,G^{AB}\frac{\partial f^*}{\partial\zeta^A}\frac{\partial h}{\partial\zeta^B}=G^{ab}\,\mathfrak{D}_a f^*\,\mathfrak{D}_b h + \delta^{ij}\frac{\partial f^*}{\partial u^i}\frac{\partial h}{\partial u^j}~.
\end{split}
\end{equation}

\section{Dualisation and split}
\label{app B}

\subsection{Full field dualisation}\label{app:full field dualisation}
Here we derive Eqs.~\eqref{eq:whole action dualised} and \eqref{eq:duality relation}. The $\vartheta$-dependent part of Eq.~\eqref{eq:complex phi action in R theta} is
\begin{equation}\label{eq:theta action}
    S_\vartheta=-\int d^{D+2}\!x \left[\, 2R^2\,\partial^\mu\Theta\,\partial_\mu\vartheta + R^2\,\partial^\mu\vartheta\,\partial_\mu\vartheta\, \right]~.
\end{equation}
For the dualisation, we replace $\partial_\mu\vartheta$ in Eq.~\eqref{eq:theta action} by an independent vector field $A_\mu$, and add a term with the $D$-form $B$, i.e.\ an antisymmetric tensor $B_{\mu_1\cdots\mu_D}$, and a constant $\beta$,
\begin{equation}\label{eq:A B action}
\begin{split}
    S_{A,\,B}=&\,-\int d^{D+2}\!x \left[\, 2R^2\,\partial^\mu\Theta\,A_\mu + R^2\,A^\mu A_\mu\, \right]+\frac{\beta}{D!}\int d^{D+2}\!x\, B_{\mu_1\cdots\mu_D}\,\epsilon^{\mu_1\cdots\mu_D\nu\rho}\,\partial_\nu A_\rho~.
\end{split}
\end{equation}
Varying $B$ gives $\epsilon^{\mu_1\cdots\mu_D\nu\rho}\,\partial_\nu A_\rho=0$ everywhere, including on the worldsheet $X$, so $A_\mu=\partial_\mu\vartheta$ with a single-valued $\vartheta$. This reduces Eq.~\eqref{eq:A B action} to Eq.~\eqref{eq:theta action}. Integrating the last term of Eq.~\eqref{eq:A B action} by parts instead turns the term into $-\beta\int d^{D+2}\!x\,\widetilde{H}^\rho A_\rho$, with $\widetilde{H}$ of Eq.~\eqref{def:H tilde}. Varying $A$ then gives
\begin{equation}\label{eq:varying A}
    A^\mu=-\frac{\beta\widetilde{H}^\mu}{2R^2}-\partial^\mu\Theta~.
\end{equation}
Substituting Eq.~\eqref{eq:varying A} and carrying out integration by parts, Eq.~\eqref{eq:A B action} becomes
\begin{equation}\label{eq:A B action: A -> H}
\begin{split}
    S_{A,\,B}=&\,\int d^{D+2}\!x\left[\, R^2\,\partial^\mu\Theta\,\partial_\mu\Theta+\frac{\beta^2\widetilde{H}^\mu\widetilde{H}_\mu}{4R^2} \,\right]
    -\frac{\beta}{D!}\int d^{D+2}\!x\,B_{\mu_1\cdots\mu_D}\epsilon^{\mu_1\cdots\mu_D\nu\rho}\,\partial_\nu\partial_\rho\Theta~.
\end{split}
\end{equation}

Here, $\epsilon^{\cdots\nu\rho}\,\partial_\nu\partial_\rho\Theta$ vanishes except on $X$, around which $\Theta$ winds by $2\pi n$. Stokes' theorem on an arbitrarily small disc in the normal plane around $u=0$ gives Eq.~\eqref{eq:vorticity at the worldsheet}. We also write $\widetilde{H}^\mu\widetilde{H}_\mu=-H^2/(D+1)!$, with $H$ of Eq.~\eqref{def:H}. We substitute Eq.~\eqref{eq:vorticity at the worldsheet}, and put $\beta=\sqrt{2}\,\eta$, so that the $H^2$ term is canonically normalised to $-H^2/(2\,(D+1)!)$ far from the string, where $R=|\phi|\rightarrow\eta$. The whole action ($S_{A,\,B}$ plus the terms dropped in Eq.~\eqref{eq:theta action}) then becomes Eq.~\eqref{eq:whole action dualised}. On solutions, Eq.~\eqref{eq:varying A} with $\beta=\sqrt{2}\,\eta$ holds together with $A_\mu=\partial_\mu\vartheta$, which gives Eq.~\eqref{eq:duality relation}.

\subsection{Localised modes}\label{app:localised modes}
Here we give the details of \S~\ref{sec:localised modes}. On a straight worldsheet, $\mathbf{K}=0$, with a normal frame having $\Omega_a=0$, the terms of Eq.~\eqref{eq:complex phi action in R theta} linear in $a$ alone are
\begin{equation}\label{eq:linear terms in a}
\begin{split}
    S_a^{(1)}=&\,-\int d^D\!\sigma\sqrt{-\gamma}\int d^2\!u\left\{ 2\delta^{ij}\frac{\partial r}{\partial u^i}F'\frac{\partial a}{\partial u^j}+2V'F\,a+2n^2F\,a\,\delta^{ij}\frac{\partial\varphi}{\partial u^i}\frac{\partial\varphi}{\partial u^j} \right\}\\[3pt]
    =&\,-\int d^D\!\sigma\sqrt{-\gamma}\int 4\pi\,dr\left\{ rF'\frac{\partial \bar{a}}{\partial r}+r\left(V'+\frac{n^2}{r^2}\right)F\,\bar{a} \right\}~,
\end{split}
\end{equation}
with the angular average $\bar{a}(r)$ of $a$ at radius $r$, and with $V'$ and $V''$ evaluated at $F^2$ here and below unless made explicit otherwise. After an integration by parts in $r$, they vanish by Eq.~\eqref{eq:vortex eq - F(r)}.

At $m_sr\gg1$, substituting Eq.~\eqref{def:F profile expansion} into Eq.~\eqref{def:U} and expanding the potential around $\eta^2$ gives
\begin{equation}\label{eq:U large r}
    \mathcal{U}=m_s^2-\frac{2n^2}{r^2}\left(1+\frac{\eta^2\,V^{(3)}\!(\eta^2)}{V''\!(\eta^2)}\right)+\mathcal{O}\!\left(\frac{1}{r^4}\right)~.
\end{equation}
With $\nu_k^2\equiv k^2-2n^2\big(1+\eta^2\,V^{(3)}\!(\eta^2)/V''\!(\eta^2)\big)$, the equation $\mathcal{A}_k\psi_{kp}=m_{kp}^2\psi_{kp}$ then becomes
\begin{equation}\label{eq:A_k large r}
    \left[\frac{d^2}{dr^2}+\frac{1}{r}\frac{d}{dr}-\frac{\nu_k^2}{r^2}-\left(m_s^2-m_{kp}^2\right)\right]\psi_{kp}=\mathcal{O}\!\left(\frac{\psi_{kp}}{r^4}\right)~.
\end{equation}
For $m_{kp}<m_s$, Eq.~\eqref{eq:A_k large r} is, up to its right-hand side, the modified Bessel equation of order $\nu_k$ in the variable $(m_s^2-m_{kp}^2)^{1/2}\,r$. Its solution that does not grow exponentially is
\begin{equation}\label{eq:psi_kp large r}
    \psi_{kp}\propto K_{\nu_k}\!\left(\sqrt{m_s^2-m_{kp}^2}\,r\right)\left[1+\mathcal{O}\!\left(\frac{1}{r^3}\right)\right]~,
\end{equation}
where $K_\nu(z)=\sqrt{\pi/(2z)}\,e^{-z}\left[1+\mathcal{O}(z^{-1})\right]$ as $z\rightarrow\infty$. The mode is thus localised within the decay length $(m_s^2-m_{kp}^2)^{-1/2}$. For $m_{kp}>m_s$, Eq.~\eqref{eq:A_k large r} is, up to its right-hand side, the ordinary Bessel equation of order $\nu_k$ in $(m_{kp}^2-m_s^2)^{1/2}\,r$. Its solutions oscillate with an amplitude decreasing as $((m_{kp}^2-m_s^2)^{1/2}\,r)^{-1/2}$, and form a continuum.

For $k=0$ and the potential of Eq.~\eqref{def:example V}, $V^{(3)}=0$ and $\nu_0^2=-2n^2<0$. The inverse-square term of Eq.~\eqref{eq:A_k large r} is then attractive, and binds infinitely many modes below $m_s$. At $1/m_s\ll r\ll(m_s^2-m_{0p}^2)^{-1/2}$, the solution of Eq.~\eqref{eq:psi_kp large r} oscillates in $\ln r$ with the period $2\pi/|\nu_0|$. The decay lengths of successive bound states therefore grow by a factor approaching $e^{\pi/|\nu_0|}$, and the masses $m_{0p}$ accumulate at $m_s$. Only finitely many of these modes have decay lengths well below $\rstar$.

Using a real amplitude $\Lambda_{0p}$ for a single $k=0$ mode $\psi_{0p}$ and complex amplitudes $\Lambda_{k\geq1\,p}$ for double $k\geq1$ modes $e^{\pm ik\varphi}\psi_{k\geq1\,p}$, Eq.~\eqref{eq:expanding a} reads
\begin{equation}\label{eq:expanding a complex}
    a(\sigma,u)=\sum_{k\geq0}\sum_{p}\Re[\Lambda_{kp}(\sigma)\,e^{-ik\varphi}]\,\psi_{kp}(r)~,
\end{equation}
with $\Lambda_{0p}\equiv \lambda_{0p}$ and, through $e^{-ik\varphi}=(\hat{u}_1-i\hat{u}_2)^k$,
\begin{equation}\label{def:lambda_kp^i1...ik}
    \Re[\Lambda_{kp}(\sigma)\,e^{-ik\varphi}]=\lambda_{kp}^{i_1\cdots i_k}(\sigma)\,\hat{u}_{i_1}\cdots\hat{u}_{i_k}~.
\end{equation} 

We substitute $a=a_{\rm loc}+a_{\rm ext}$ of Eq.~\eqref{eq:expanding a - (1)} into Eq.~\eqref{eq:a theta quad action}, and integrate by parts in $r$. The terms quadratic in $a_{\rm loc}$ give Eq.~\eqref{eq:S_loc free}, since the terms in $\partial_{u^i}a$ and $\mathcal{U}a^2$ combine into $2\pi\int dr\,r\,\psi_{0p}\,\mathcal{A}_0\psi_{0p'}=m_{0p}^2\,\delta_{pp'}$. The term linear in $a_{\rm loc}$ and in $\vartheta$ vanishes under the integral over $\varphi$, since $a_{\rm loc}$ has $k=0$. The terms with one factor of $a_{\rm loc}$ and one of $a_{\rm ext}$ are
\begin{equation}\label{eq:S_mix quadratic}
    -2\int d^D\!\sigma\sqrt{-\gamma}\sum_{p\in{\rm loc}}\left(\gamma^{ab}\frac{\partial\lambda_{0p}}{\partial\sigma^a}\frac{\partial}{\partial\sigma^b}+m_{0p}^2\lambda_{0p}\right)2\pi\int dr\,r\,\psi_{0p}\,a_{{\rm ext}\,0}~,
\end{equation}
where only the harmonic $k=0$ of $a_{\rm ext}$ survives the integral over $\varphi$. These terms vanish, since $a_{\rm ext}$ has no component along the kept modes.

Finally, we show why the modes are not defined in the dual description. Expanding Eq.~\eqref{eq:whole action dualised} in $a$ for a given $B$ gives the terms quadratic in $a$ as
\begin{equation}\label{eq:a-quad terms in dual action}
    S\supset-\int d^{D+2}\!x\left[G^{ab}\mathfrak{D}_aa\,\mathfrak{D}_ba+\delta^{ij}\frac{\partial a}{\partial u^i}\frac{\partial a}{\partial u^j}+\left(V'+2F^2V''-\frac{3\beta^2\widetilde{H}^\mu\widetilde{H}_\mu}{4\,F^4}\right)a^2\right]~,
\end{equation}
with $\beta=\sqrt{2}\,\eta$ of appendix~\ref{app:full field dualisation}. On the straight string, $\vartheta=0$ and, by Eq.~\eqref{eq:varying A} at $a=0$, $-\beta\widetilde{H}_\mu/(2F^2)=\partial_\mu\Theta$, so that $\beta^2\widetilde{H}^\mu\widetilde{H}_\mu/(4F^4)$ equals $n^2/r^2$. This expansion gives $-3n^2/r^2$ instead of $n^2/r^2$ in $\mathcal{U}$ going into Eq.~\eqref{def:A_k}. With $-3n^2/r^2$, the operator replacing $\mathcal{A}_0$ is unbounded from below. There is no lowest mode, and it is unclear how the mode truncation should proceed.

\subsection{Bulk outside the tube}\label{app:bulk outside the tube}
Here we give the details of \S~\ref{sec:bulk outside the tube}. We expand the potential around the vacuum as $V(R_{\rm ext}^2)=\sum_{q\geq2}v_q^\infty(R_{\rm ext}-\eta)^q$, where the superscript $\infty$ refers to the value $\eta$ of $F$ at $r\rightarrow\infty$. The sum starts at $q=2$, and $v_2^\infty=m_s^2$, by $V(\eta^2)=V'(\eta^2)=0$ and $m_s^2=2\eta^2V''(\eta^2)$. The equation of motion of $R_{\rm ext}$ from Eq.~\eqref{eq:R_ext theta action} can then be written as
\begin{equation}\label{eq:eom for R_ext}
    R_{\rm ext}-\eta=\frac{1}{m_s^2}\left[\partial_\mu\partial^\mu R_{\rm ext}-R_{\rm ext}\,\partial_\mu\!\left(\vartheta+\Theta\right)\partial^\mu\!\left(\vartheta+\Theta\right)-\sum_{q=3}^{\infty}\frac{q}{2}\,v_q^\infty\left(R_{\rm ext}-\eta\right)^{q-1}\right]~.
\end{equation}
Starting from $R_{\rm ext}=\eta$ on the right-hand side, we get $R_{\rm ext}-\eta$ at first order in $1/m_s^2$, which is Eq.~\eqref{eq:R_ext sol.}. Substituting it back into the right-hand side gives the terms of order $m_s^{-4}$, and so on. Each step brings one more factor of $1/m_s^2$, together with either two derivatives acting on the phase gradient, from $\partial_\mu\partial^\mu R_{\rm ext}$, or two more powers of the phase gradient, from the other terms. For $\vartheta\neq0$, in a normal frame with $\Omega_a=0$ at the $\sigma$ considered, $\partial_\mu(\vartheta+\Theta)\partial^\mu(\vartheta+\Theta)=n^2/r^2+2nr^{-2}\partial_\varphi\vartheta+\partial_\mu\vartheta\,\partial^\mu\vartheta$. Eq.~\eqref{eq:R_ext sol.} then gives $a_{\rm ext}=-2n\eta\,(m_sr)^{-2}\,\partial_\varphi\vartheta$ at linear order in $\vartheta$ and first order in $1/m_s^2$.

We dualise Eq.~\eqref{eq:R_ext theta action - (1)} as in appendix~\ref{app:full field dualisation}, with $\beta=\sqrt{2}\,\eta$, now on $r>\rstar$ only. We replace $\partial_\mu\vartheta$ there by an independent vector field $A_\mu$, and add
\begin{equation}\label{eq:B terms r>delta}
    \frac{\beta}{D!}\int_{r>\rstar}\!d^{D+2}x\,B_{\mu_1\cdots\mu_D}\epsilon^{\mu_1\cdots\mu_D\nu\rho}\partial_\nu A_\rho-\frac{\beta}{D!}\oint_{r=\rstar}\!d\Sigma_\nu\,B_{\mu_1\cdots\mu_D}\epsilon^{\mu_1\cdots\mu_D\nu\rho}\left(A_\rho-\partial_\rho\vartheta\right)~,
\end{equation}
with $d\Sigma_\nu$ of Eq.~\eqref{eq:R_ext theta action dualised}. Here $\vartheta$ in the second term is its value at $r=\rstar$ from inside the tube. Varying $B$ at $r>\rstar$ gives $\epsilon^{\mu_1\cdots\mu_D\nu\rho}\partial_\nu A_\rho=0$ there. As the region $r>\rstar$ excludes the worldsheet, this makes $A_\mu$ the gradient of a field that may wind around the string. Varying $B$ at $r=\rstar$ sets the components of $A_\rho-\partial_\rho\vartheta$ along the cylinder $r=\rstar$ to zero. The field thus equals $\vartheta$ at $r=\rstar$, up to a constant that does not enter the action. Since $\vartheta$ is single-valued inside the tube, the field does not wind around the string. Hence $A_\mu=\partial_\mu\vartheta$ at $r>\rstar$, with $\vartheta$ single-valued and continuous at $r=\rstar$. An integration by parts turns Eq.~\eqref{eq:B terms r>delta} into
\begin{equation}\label{eq:B terms r>delta - (1)}
    -\beta\int_{r>\rstar}\!d^{D+2}x\,\widetilde{H}^\rho A_\rho+\frac{\beta}{D!}\oint_{r=\rstar}\!d\Sigma_\nu\,B_{\mu_1\cdots\mu_D}\epsilon^{\mu_1\cdots\mu_D\nu\rho}\partial_\rho\vartheta~,
\end{equation}
with $\widetilde{H}$ of Eq.~\eqref{def:H tilde}.

We write $A_\rho=(A_\rho+\partial_\rho\Theta)-\partial_\rho\Theta$ in the first term of Eq.~\eqref{eq:B terms r>delta - (1)}. The terms with $A_\mu$ are then Eq.~\eqref{eq:R_ext theta action - (1)} with $\partial_\mu\vartheta$ replaced by $A_\mu$, and $-\beta\int_{r>\rstar}d^{D+2}x\,\widetilde{H}^\rho(A_\rho+\partial_\rho\Theta)$. They depend on $A_\mu$ only through $A_\mu+\partial_\mu\Theta$, and their variation gives
\begin{equation}\label{eq:A eom}
    \left(A_\mu+\partial_\mu\Theta\right)-\frac{2\left(A_\nu+\partial_\nu\Theta\right)\left(A^\nu+\partial^\nu\Theta\right)}{m_s^2}\left(A_\mu+\partial_\mu\Theta\right)+\mathcal{O}\!\left(m_s^{-4}\right)=-\frac{\beta\widetilde{H}_\mu}{2\eta^2}~.
\end{equation}
Eq.~\eqref{eq:A eom} is also the equation of motion of $A_\mu$ at fixed $R_{\rm ext}$, $-2R_{\rm ext}^2(A_\mu+\partial_\mu\Theta)=\beta\widetilde{H}_\mu$, with $R_{\rm ext}$ of Eq.~\eqref{eq:R_ext sol.} and $\partial_\mu\vartheta$ replaced by $A_\mu$ there. With $A_\mu=\partial_\mu\vartheta$, this is Eq.~\eqref{eq:duality relation} with $R=R_{\rm ext}$. The solution of Eq.~\eqref{eq:A eom} is
\begin{equation}\label{eq:A sol}
    A_\mu+\partial_\mu\Theta=-\frac{\widetilde{H}_\mu}{\sqrt{2}\,\eta}\left(1+\frac{\widetilde{H}^\nu\widetilde{H}_\nu}{\eta^2m_s^2}+\mathcal{O}\!\left(m_s^{-4}\right)\right)~.
\end{equation}
Substituting it, the terms with $A_\mu$ sum to $\int_{r>\rstar}d^{D+2}x\,[\widetilde{H}^\mu\widetilde{H}_\mu/2+(\widetilde{H}^\mu\widetilde{H}_\mu)^2/(4\eta^2m_s^2)+\mathcal{O}(m_s^{-4})]$. With $\widetilde{H}^\mu\widetilde{H}_\mu=-H^2/(D+1)!$, this is the first line of Eq.~\eqref{eq:R_ext theta action dualised}. The remaining term, $\beta\int_{r>\rstar}d^{D+2}x\,\widetilde{H}^\rho\partial_\rho\Theta$, is a total derivative, since $\epsilon^{\mu_1\cdots\mu_D\nu\rho}\partial_\nu\partial_\rho\Theta=0$ at $r>\rstar$. By Stokes' theorem, it becomes $(\beta/D!)\oint_{r=\rstar}d\Sigma_\nu\,B_{\mu_1\cdots\mu_D}\epsilon^{\mu_1\cdots\mu_D\nu\rho}\partial_\rho\Theta$. Together with the second term of Eq.~\eqref{eq:B terms r>delta - (1)}, it gives the last term of Eq.~\eqref{eq:R_ext theta action dualised}.

\subsection{Worldsheet and bulk actions}\label{app:worldsheet and bulk actions}
Here we fill in the step treating the last term of Eq.~\eqref{eq:R_ext theta action dualised} to arrive at Eq.~\eqref{eq:effective action}. Since the single-valuedness of $\vartheta$ makes $\epsilon^{\mu_1\cdots\mu_D\nu\rho}\partial_\nu\partial_\rho\vartheta=0$, taking the divergence of the integrand of the last term gives $D!\,\widetilde{H}^\rho\,\partial_\rho\!\left(\vartheta+\Theta\right)+B_{\mu_1\cdots\mu_D}\,\epsilon^{\mu_1\cdots\mu_D\nu\rho}\,\partial_\nu\partial_\rho\Theta$. Applying Stokes' theorem then gives
\begin{equation}\label{eq:cylinder term}
\begin{split}
    &\frac{\sqrt{2}\,\eta}{D!}\oint_{r=\rstar}\!d\Sigma_\nu\,B_{\mu_1\cdots\mu_D}\,\epsilon^{\mu_1\cdots\mu_D\nu\rho}\,\partial_\rho\!\left(\vartheta+\Theta\right)\\[3pt]
    &\qquad=-\sqrt{2}\,\eta\int_{r<\rstar}\!d^{D+2}x\,\widetilde{H}^\rho\,\partial_\rho\!\left(\vartheta+\Theta\right)-\frac{2\sqrt{2}\,\pi n \eta }{D!}\int d^D\!\sigma\,\epsilon^{a_1\cdots a_D}\frac{\partial X^{\mu_1}}{\partial\sigma^{a_1}}\cdots\frac{\partial X^{\mu_D}}{\partial\sigma^{a_D}}\,B_{\mu_1\cdots\mu_D}~.
\end{split}
\end{equation}
Its last term is the Kalb--Ramond coupling of Eq.~\eqref{eq:whole action dualised}, with the same charge $2\sqrt{2}\,\pi n\eta$.

\section{Matching inside the tube}
\label{app C}
\subsection{Fields inside the tube}\label{app:fields inside the tube}
Here we give the details of \S~\ref{sec:fields inside the tube}. The continuity of $\vartheta$ at $r=\rstar$ has two parts. The variation of $B$ at $r=\rstar$ makes the components of $\partial_\mu\vartheta$ along the cylinder equal to those of $A_\mu$ given by Eq.~\eqref{eq:A eom} from $\widetilde{H}$ there (appendix~\ref{app:bulk outside the tube}). This fixes $\vartheta$ at $r=\rstar$ up to a constant that does not enter the action. Meanwhile, $S_{\rm w.s.}$ and the last term of Eq.~\eqref{eq:R_ext theta action dualised} depend on the value of $\vartheta$ at $r=\rstar$. Its variation, together with that of $\vartheta$ at $r<\rstar$, yields
\begin{equation}\label{eq:delta S_ws theta}
    \delta S_{\rm w.s.}=\int_{r<\rstar}\!d^{D+2}x\,2\,\partial_\mu\!\left(R_{\rm ext}^2\,\partial^\mu(\vartheta+\Theta)\right)\delta\vartheta-\oint_{r=\rstar}\!d^D\!\sigma\,d\varphi\,\sqrt{-\gamma}\,\mathcal{D}\,2\rstar\,R_{\rm ext}^2\,\frac{\partial\vartheta}{\partial r}\,\delta\vartheta
\end{equation}
and
\begin{equation}\label{eq:delta cylinder term theta}
    \delta S_{\rm ext}^{\rm dual}|_{r>\rstar}=-\sqrt{2}\,\eta\oint_{r=\rstar}\!d^D\!\sigma\,d\varphi\,\sqrt{-\gamma}\,\mathcal{D}\,\rstar\,\partial_\nu r\,\widetilde{H}^\nu\,\delta\vartheta~.
\end{equation}
The terms in $S_{\rm loc}$ and $S_{\rm mix}$ carry $a_{\rm loc}$, which is exponentially small at $r=\rstar$. The vanishing variation of the total action with respect to $\delta\vartheta|_{r=\rstar}$ thus states
\begin{equation}\label{eq:normal derivative matching}
    R_{\rm ext}^2\,\frac{\partial\vartheta}{\partial r}\bigg|_{r=\rstar^-}=-\frac{\eta}{\sqrt{2}}\,\partial_\nu r\,\widetilde{H}^\nu\bigg|_{r=\rstar^+}~.
\end{equation}
Since Eq.~\eqref{eq:A eom} at $r>\rstar$ implies $-(\eta/\sqrt{2})\,\partial_\nu r\,\widetilde{H}^\nu=R_{\rm ext}^2\,\partial_\nu r\,A^\nu$, Eq.~\eqref{eq:normal derivative matching} means the continuity of $\partial_r\vartheta$ at $r=\rstar$.

The tilde of Eqs.~\eqref{eq:radial equations} is
\begin{equation}\label{def:T tilde}
    \tilde{T}_0=0~,\qquad\tilde{T}_k^{i_1\cdots i_k}\equiv\frac{1}{k}\sum_{s=1}^{k}{\epsilon^{i_s}}_{\ell}\,T_k^{i_1\cdots i_{s-1}\,\ell\,i_{s+1}\cdots i_k}\quad(k\geq1)~.
\end{equation}
Applying it twice gives minus the tensor, since $\partial_\varphi^2=-k^2$ on the harmonic $k$, and $A_{i_1\cdots i_k}\tilde{B}^{i_1\cdots i_k}=-\tilde{A}_{i_1\cdots i_k}B^{i_1\cdots i_k}$ by the antisymmetry of $\epsilon_{ij}$, so that $\tilde{A}_{i_1\cdots i_k}\tilde{B}^{i_1\cdots i_k}=A_{i_1\cdots i_k}B^{i_1\cdots i_k}$.

\subsection{Finite solutions}\label{app:finite solutions}
Here we give the details of the solutions of Eqs.~\eqref{eq:radial equations} near $u=0$ and near $r=\rstar$ used in \S~\ref{sec:reg and sing}. Near $u=0$, we look for solutions of the homogeneous equations of the form $a_{{\rm ext}\,k}\simeq\xi_k\,r^s$ and $\vartheta_k\simeq\chi_k\,r^t$, with constant symmetric traceless tensors $\xi_k$ and $\chi_k$. With $F=c_{\rm V}r^n(1+\mathcal{O}(r^2))$, the terms with $F^2$ in the second equation go as $r^{t+2n-2}$, and its term with $\tilde{a}_{{\rm ext}\,k}$ as $r^{s+n-2}$. They balance only if $s=n+t$. With $\mathcal{U}=n^2/r^2+\mathcal{O}(1)$, the leading terms of the two equations then give
\begin{equation}\label{eq:Frobenius system}
    \left(k^2+n^2-s^2\right)\xi_k+2nk\,c_{\rm V}\,\tilde{\chi}_k=0~,\qquad c_{\rm V}\left(k^2+n^2-s^2\right)\chi_k-2nk\,\tilde{\xi}_k=0~.
\end{equation}
For $k\geq1$, applying the tilde to the first equation, and using that the tilde applied twice gives minus the tensor, we find a nonzero solution only if $s^2=(n\mp k)^2$. With $s=n+t$, this gives $t\in\{k,-k,k-2n,-k-2n\}$. For $k=0$, the tilde vanishes and the two equations decouple. They give the same exponents, with $t\equiv s-n$ for the solution in $a_{{\rm ext}\,0}$. The solution is finite at $u=0$ for $t\geq0$, i.e.\ for $t=k$, for $t=k-2n$ if $k\geq2n$, and for $t=-k$ if $k=0$.

Near $r=\rstar$, $m_sr\gg1$ and $F\simeq\eta$ by Eq.~\eqref{def:F profile expansion}. The first of Eqs.~\eqref{eq:radial equations} is then solved by $a_{{\rm ext}\,k}\simeq-2nk\eta\,\tilde{\vartheta}_k/(m_sr)^2$. By the definition of the tilde, this is the harmonic $k$ of $a_{\rm ext}=-2n\eta\,(m_sr)^{-2}\partial_\varphi\vartheta$ of appendix~\ref{app:bulk outside the tube}. The other solutions solve the homogeneous part of the first equation, which at $m_sr\gg1$ is Eq.~\eqref{eq:A_k large r} with $m_{kp}=0$. They grow or decay as $e^{\pm m_sr}/\sqrt{m_sr}$, and are not slaved to $\vartheta$. Near $r=\rstar$, $a_{{\rm ext}\,k}$ inside the tube is thus the slaved term plus a growing term $\propto e^{m_sr}/\sqrt{m_sr}$ and a decaying term $\propto e^{-m_sr}/\sqrt{m_sr}$. Outside the tube, the solution of Eq.~\eqref{eq:eom for R_ext} is the slaved one, up to a decaying term. Once $\vartheta$ and $\partial_r\vartheta$ are continuous at $r=\rstar$, so are the slaved terms. The continuity of $a_{\rm ext}$ and $\partial_ra_{\rm ext}$ then sets the coefficient of the growing term inside the tube to zero, and the decaying term outside equal to the one inside.

\subsection{Regular and singular parts}\label{app:reg and sing}
Here we give the details of the split in \S~\ref{sec:reg and sing}. At $r\geq\rstar$, the equation of motion of $\vartheta$ from Eq.~\eqref{eq:R_ext theta action} is $\partial_\mu(R_{\rm ext}^2\,\partial^\mu(\vartheta+\Theta))=0$. In the adaptive coordinates, with $\vartheta=\vartheta_{\rm sing}+\vartheta_{\rm reg}$ and $R_{\rm ext}^2=\eta^2+(R_{\rm ext}^2-\eta^2)$, we write it as
\begin{equation}\label{eq:theta eom split}
\begin{split}
    \eta^2\,\frac{\partial}{\partial\zeta^A}\!\left(\sqrt{-\gamma}\,\mathcal{D}\,G^{AB}\,\frac{\partial\vartheta_{\rm reg}}{\partial\zeta^B}\right)=&\,-\eta^2\,\frac{\partial}{\partial\zeta^A}\!\left(\sqrt{-\gamma}\,\mathcal{D}\,G^{AB}\,\frac{\partial\!\left(\vartheta_{\rm sing}+\Theta\right)}{\partial\zeta^B}\right)\\[3pt]
    &\,-\frac{\partial}{\partial\zeta^A}\!\left(\sqrt{-\gamma}\,\mathcal{D}\,G^{AB}\left(R_{\rm ext}^2-\eta^2\right)\frac{\partial\!\left(\vartheta+\Theta\right)}{\partial\zeta^B}\right)~.
\end{split}
\end{equation}
The singular part $\vartheta_{\rm sing}$ consists of two kinds of terms. The first kind are the terms of $\vartheta$ not analytic at $u=0$, listed in \S~\ref{sec:reg and sing}, with the logarithms written as $\ln(r/\rstar)$. The second kind are terms in $r^{k+2j}$ ($j\geq1$) in the harmonic $k$. Their coefficients are fixed by requiring that the right-hand side of Eq.~\eqref{eq:theta eom split} has no term analytic at $u=0$. For a given solution $\vartheta$, this is a linear system on these coefficients, solved order by order in $\mathbf{K}$ and in worldsheet derivatives. Since $\vartheta_{\rm sing}$ carries all the terms of $\vartheta$ not analytic at $u=0$, and its terms of the second kind are analytic there, $\vartheta_{\rm reg}$ is analytic at $u=0$. Apart from the terms of the second kind, the part of the string's own field that is regular at $u=0$ is in $\vartheta_{\rm reg}$.

The left-hand side of Eq.~\eqref{eq:theta eom split} is then analytic at $u=0$, since $\vartheta_{\rm reg}$ and $\sqrt{-\gamma}\,\mathcal{D}\,G^{AB}$ are. The terms of the right-hand side not analytic at $u=0$ thus sum to zero. As the right-hand side has no term analytic at $u=0$ either, it vanishes, and so does the left-hand side. This gives Eq.~\eqref{eq:theta reg eom} at $r\geq\rstar$. Its left-hand side is a power series in $u$, as it is analytic at $u=0$. Its vanishing at all $r\geq\rstar$ implies that the coefficients of this series vanish. Eq.~\eqref{eq:theta reg eom} therefore holds also at $r<\rstar$, with $\vartheta_{\rm reg}$ continued there by its Taylor series.

Since $\hat{u}_i\hat{u}^i=1$, the term of order $k+2j$ of the Taylor series of $\vartheta_{\rm reg}$ at $u=0$ contributes to the harmonic $k$ through its $j$-fold trace. With the harmonics $\vartheta_{{\rm reg}\,k}^{i_1\cdots i_k}$ of $\vartheta_{\rm reg}$ defined as in Eq.~\eqref{def:theta_k^i1...ik}, this gives
\begin{equation}\label{eq:regular part harmonics}
    \vartheta_{{\rm reg}\,k}^{i_1\cdots i_k}=\sum_{j\geq0}\frac{r^{k+2j}}{4^j\,j!\,(k+j)!}\left[\frac{\partial^k(\nabla_\perp^2)^j\vartheta_{\rm reg}}{\partial u_{i_1}\cdots\partial u_{i_k}}\right]^{\rm traceless}_{u=0}~,
\end{equation}
where $\nabla_\perp^2\equiv\delta^{ij}\partial_{u^i}\partial_{u^j}$. The term with $j=0$ is $r^k\bar{\vartheta}_k$, with $\bar{\vartheta}_k$ of Eq.~\eqref{def:theta bar}. Eq.~\eqref{eq:theta reg eom} expresses $\nabla_\perp^2\vartheta_{\rm reg}$ through worldsheet derivatives and the curvature. It thus fixes the terms with $j\geq1$ in terms of the $\bar{\vartheta}_k$, their worldsheet derivatives and the curvature.

Since Eq.~\eqref{def:H tilde} is linear in $B$, the $\widetilde{H}$ of $B_{\rm sing}=B-B_{\rm reg}$ is $\widetilde{H}_{\rm sing}=\widetilde{H}-\widetilde{H}_{\rm reg}$. At $r\geq\rstar$, where $\widetilde{H}_\mu=-\sqrt{2}\,R_{\rm ext}^2\,\partial_\mu(\vartheta+\Theta)/\eta$ by Eq.~\eqref{eq:duality relation} with $R=R_{\rm ext}$, this gives
\begin{equation}\label{eq:H tilde sing}
    \widetilde{H}_{{\rm sing}\,\mu}=-\frac{\sqrt{2}}{\eta}\left[R_{\rm ext}^2\,\partial_\mu\!\left(\vartheta_{\rm sing}+\Theta\right)+\left(R_{\rm ext}^2-\eta^2\right)\partial_\mu\vartheta_{\rm reg}\right]~.
\end{equation}
In particular, $B_{\rm sing}$ carries the part of $B$ dual to $\partial_\mu\Theta$.

\subsection{The translation term: Wronskian}\label{app:translation term}
Here we give the details of \S~\ref{sec:translation term}. Differentiating Eq.~\eqref{eq:vortex eq - F(r)} with respect to $r$ gives $\mathcal{A}_1F'=2n^2F/r^3$, with $\mathcal{A}_1$ of Eq.~\eqref{def:A_k}. Since the tilde applied twice gives minus the vector (appendix~\ref{app:fields inside the tube}), $(a_{{\rm ext}\,1},\,\vartheta_1)$ set to $(F'\varepsilon^i,\,(n/r)\tilde{\varepsilon}^i)$ then solves the first of the homogeneous Eqs.~\eqref{eq:radial equations} with $k=1$. Direct substitution shows that it solves the second one.

At first order, with the terms in $\kappa^i$ coming from the term $u^i\kappa_i$ of $\mathcal{D}$ in Eq.~\eqref{eq:complex phi action in R theta}, and with the right-hand sides of \S~\ref{sec:translation term}, Eqs.~\eqref{eq:radial equations} with $k=1$ read
\begin{equation}\label{eq:k=1 equations}
\begin{split}
    &\mathcal{A}_1a^i_{{\rm ext}\,1}+\frac{2nF}{r^2}\,\tilde{\vartheta}^i_1=\left(c^i+\kappa^i\right)F'~,\\[3pt]
    &-\frac{1}{r}\frac{\partial}{\partial r}\left(rF^2\frac{\partial\vartheta^i_1}{\partial r}\right)+\frac{F^2}{r^2}\,\vartheta^i_1-\frac{2nF}{r^2}\,\tilde{a}^i_{{\rm ext}\,1}=\frac{n}{r}F^2\left(\tilde{c}^i+\tilde{\kappa}^i\right)~.
\end{split}
\end{equation}

The Wronskian of $(a_{{\rm ext}\,1},\vartheta_1)$ with the translation mode $(F'\varepsilon^i,\,(n/r)\tilde{\varepsilon}^i)$ is
\begin{equation}\label{eq:Wronskian with translation mode}
    r\left(a_{{\rm ext}\,1\,i}\frac{\partial(F'\varepsilon^i)}{\partial r}-F'\varepsilon_i\frac{\partial a^i_{{\rm ext}\,1}}{\partial r}\right)+rF^2\left(\vartheta_{1\,i}\frac{\partial}{\partial r}\!\left(\frac{n\tilde{\varepsilon}^i}{r}\right)-\frac{n\tilde{\varepsilon}_i}{r}\frac{\partial\vartheta^i_1}{\partial r}\right)=\varepsilon_iW^i~,
\end{equation}
where the equality uses $A_i\tilde{B}^i=-\tilde{A}_iB^i$ (appendix~\ref{app:fields inside the tube}). To differentiate it in $r$, we use Eqs.~\eqref{eq:k=1 equations} for $\partial_r(r\,\partial_ra_{{\rm ext}\,1})$ and $\partial_r(rF^2\partial_r\vartheta_1)$, and the homogeneous ones for the translation mode. The terms with $\mathcal{U}$ and with $1/r^2$ cancel between the two solutions. The terms with $2nF/r^2$ cancel by $A_i\tilde{B}^i=-\tilde{A}_iB^i$. This gives Eq.~\eqref{eq:d_r W^i with translation term}. Without the right-hand sides, $W^i$ does not depend on $r$.

Near $r=\rstar$, Eq.~\eqref{def:F profile expansion} gives $F=\eta+\mathcal{O}(\eta\,(m_sr)^{-2})$, $F'=\mathcal{O}(\eta\,m_s^{-2}r^{-3})$ and $F''=\mathcal{O}(\eta\,m_s^{-2}r^{-4})$. For $\vartheta_1=r\alpha^i$, with the slaved $a_{{\rm ext}\,1}=-2n\eta\,r\tilde{\alpha}^i/(m_sr)^2$ of \S~\ref{sec:reg and sing}, the last term of Eq.~\eqref{def:W} tends to $2n\eta^2\tilde{\alpha}^i$ at $m_sr\rightarrow\infty$, and the terms with $a_{{\rm ext}\,1}$ vanish. For $\vartheta_1\propto r^{-1}$, $\partial_r(r\tilde{\vartheta}_1)=0$, and the slaved $a_{{\rm ext}\,1}\propto r^{-3}$ gives terms that vanish at $m_sr\rightarrow\infty$. All the terms of the decaying solution vanish there too. Since $W^i$ does not depend on $r$ for homogeneous solutions, these limits are their values of $W^i$.

Near $r=\rstar$, with $\mathfrak{L}\equiv\ln(r/\rstar)$, the particular solution of Eqs.~\eqref{eq:k=1 equations} without terms in $r$, $r^{-1}$ and $e^{\pm m_sr}/\sqrt{m_sr}$ is
\begin{equation}\label{eq:particular soln for k=1 driven by translation}
\begin{split}
    a_{{\rm ext}\,1}^i=&\,\frac{n^2\eta}{m_s}\left(c^i+\kappa^i\right)\left[-\frac{\mathfrak{L}}{m_sr}+\frac{1}{(m_sr)^3}\left(4-n^2\left(2+\frac{3\eta\,v_3^\infty}{m_s^2}\right)\mathfrak{L}-2n^2\mathfrak{L}^2\right)+\cdots\right]~,\\[3pt]
    \vartheta_1^i=&\,-\frac{n}{2m_s}\left(\tilde{c}^i+\tilde{\kappa}^i\right)\left[m_sr\,\mathfrak{L}+\frac{2n^2}{m_sr}\left(2\mathfrak{L}+\mathfrak{L}^2\right)+\cdots\right]~,
\end{split}
\end{equation}
with $v_3^\infty$ of appendix~\ref{app:bulk outside the tube}, and the dots denoting terms of higher order in $m_s^{-2}$. Outside the tube, the translation term is absent, and the particular solution is Eq.~\eqref{eq:particular soln for k=1 driven by translation} with $c^i+\kappa^i$ replaced by $\kappa^i$. At $r=\rstar$, where $\mathfrak{L}=0$, its $\vartheta_1$ vanishes, and its $\partial_r\vartheta_1$ is $-(n/2)(\tilde{c}^i+\tilde{\kappa}^i)(1+\mathcal{O}((m_s\rstar)^{-2}))$ inside and $-(n/2)\tilde{\kappa}^i(1+\mathcal{O}((m_s\rstar)^{-2}))$ outside. We first take the solution inside without a growing term. Its decaying term is exponentially small at $r=\rstar$. With the homogeneous terms $r\alpha^i+r^{-1}\beta^i$ inside and $r\bar{\vartheta}_1^i+r^{-1}q^i$ outside, the continuity of $\vartheta$ and $\partial_r\vartheta$ at $r=\rstar$ requires
\begin{equation}\label{eq:k=1 continuity}
    \rstar\,\alpha^i+\frac{\beta^i}{\rstar}=\rstar\,\bar{\vartheta}_1^i+\frac{q^i}{\rstar}~,\qquad\alpha^i-\frac{\beta^i}{\rstar^2}-\frac{n}{2}\,\tilde{c}^i\left(1+\mathcal{O}\!\left((m_s\rstar)^{-2}\right)\right)=\bar{\vartheta}_1^i-\frac{q^i}{\rstar^2}~,
\end{equation}
where the terms in $\kappa^i$ have cancelled between the two sides. These give Eq.~\eqref{eq:k=1 matching}.

At $r=\rstar$, the term $r\alpha^i$ contributes $2n\eta^2\tilde{\alpha}^i$ to $W^i$. By Eqs.~\eqref{def:F profile expansion} and \eqref{eq:particular soln for k=1 driven by translation}, the particular solution contributes $(n^2\eta^2/2)(1+2n^2/(m_s\rstar)^2)(c^i+\kappa^i)$, up to terms of relative order $(m_s\rstar)^{-4}$. The term $r^{-1}\beta^i$ and the decaying term contribute nothing. With Eq.~\eqref{eq:k=1 matching}, the terms in $c^i$ cancel, and the sum is $2n\eta^2\tilde{\bar{\vartheta}}_1^i+(n^2\eta^2/2)(1+2n^2/(m_s\rstar)^2)\,\kappa^i$, the value of $W^i$ that the bulk field gives at $r=\rstar$ (\S~\ref{sec:translation term}). A growing term adds to $W^i$ a term proportional to its coefficient. The growing term is therefore absent at $r=\rstar$ if and only if $W^i$ takes there the value that the bulk field gives. Inside the tube, integrating Eq.~\eqref{eq:d_r W^i with translation term} from $W^i=0$ at $r=0$ gives $W^i=(c^i+\kappa^i)\int_0^{\rstar}dr\,r({F'}^2+n^2F^2/r^2)$ at $r=\rstar$, which leads to Eq.~\eqref{eq:c with curvature}.

\section{Power-counting}
\label{app D}
Here we give the details of \S~\ref{sec:power counting}.

\subsection{The harmonic $k=0$}\label{app:power counting k=0}
A source of first order in the equations of the harmonic $k=0$ would be linear in one of the quantities of first order, $\mathbf{K}$, $\bar{\mathcal{J}}_a$, $\bar{\vartheta}_1^i$, $c^i$, $a_{{\rm ext}\,1}$, $\vartheta_1$ and $\lambda_{0p}$. A term linear in $\mathbf{K}$, $\bar{\vartheta}_1^i$, $c^i$, $a_{{\rm ext}\,1}$ or $\vartheta_1$ is of harmonic $k=1$. A worldsheet scalar linear in $\bar{\mathcal{J}}_a$ needs a worldsheet derivative, which raises the order by one. In the equation of $\vartheta$, a term linear in $\lambda_{0p}$ with no other factor of first order would come from the term of Eq.~\eqref{eq:a theta quad action} linear in $a_{\rm loc}$ and in $\vartheta$. This term vanishes under the integral over $\varphi$, since $a_{\rm loc}$ has $k=0$ (appendix~\ref{app:localised modes}). In the equation of $a_{{\rm ext}\,0}$, such terms come from Eq.~\eqref{eq:S_mix quadratic}, and vanish since $a_{\rm ext}$ has no component along the kept modes.

The homogeneous equations with $k=0$ decouple (appendix~\ref{app:finite solutions}). That of $a_{{\rm ext}\,0}$ is $\mathcal{A}_0a_{{\rm ext}\,0}=0$. Its solution finite at $u=0$ behaves as $r^n$ there, and as a combination of $e^{\pm m_sr}/\sqrt{m_sr}$ at $m_sr\gg1$. Without the growing term, it would be an eigenfunction of $\mathcal{A}_0$ with eigenvalue zero, i.e.\ a zero mode of the vortex in $a$ with $k=0$. The vortex has no such mode. Its zero modes come from its broken symmetries: the translations, of harmonic $k=1$, and the constant shift of the phase, which is in $\vartheta$. The homogeneous solution of $\vartheta_0$ finite at $u=0$ is a constant. Up to exponentially small terms, $a_{{\rm ext}\,0}$ and $\vartheta_0-\bar{\vartheta}_0$ are thus the particular solutions driven by the sources of second order.

\subsection{Continuation of $B$}\label{app:continuation}
In the adaptive coordinates, Eq.~\eqref{def:H tilde} reads
\begin{equation}\label{eq:tilde H in adaptive coord}
    \widetilde{H}^C=\frac{1}{\sqrt{-\gamma}\,\mathcal{D}}\,\frac{1}{D!}\,\epsilon^{A_1\cdots A_DBC}\,\frac{\partial B_{A_1\cdots A_D}}{\partial\zeta^B}~,
\end{equation}
where $\epsilon^{A_1\cdots A_{D+2}}$ is the Levi-Civita symbol with $\epsilon^{1\cdots D\,D+1\,D+2}=1$. $\widetilde{H}$ thus has terms with $\partial_{u^i}B$, terms with $\partial_{\sigma^a}B$, and the curvature, through $\mathcal{D}$ and through the metric that lowers its index. The terms with $\partial_{\sigma^a}B$ are one order higher than those with $\partial_{u^i}B$. Each power of $\mathbf{K}$ comes with a power of $u$, so that the curvature corrections are of relative size $\rstar/L$ inside the tube, and are again one order higher. In a normal frame with $\Omega_a=0$ at the $\sigma$ considered, the worldsheet and normal directions decouple in the metric of Eq.~\eqref{eq:metric in adaptive coords - CS}, and $\widetilde{H}_i=\widetilde{H}^i$. At leading order in $\rstar/L$, $\widetilde{H}$ is then computed as if the string were straight and $B$ depended on $u$ alone. Up to worldsheet derivatives, Eq.~\eqref{eq:tilde H in adaptive coord} gives
\begin{equation}\label{eq:Htilde components}
    \sqrt{-\gamma}\,\mathcal{D}\,\widetilde{H}^i=-\epsilon^{ij}\frac{\partial B_{1\cdots D}}{\partial u^j}~,\qquad\sqrt{-\gamma}\,\mathcal{D}\,\widetilde{H}^a=(-1)^a\epsilon^{ij}\frac{\partial B_{j\,b_2\cdots b_D}}{\partial u^i}~,
\end{equation}
where $b_2<\cdots<b_D$ are the worldsheet indices other than $a$. With $\mathcal{D}=1$, the equations $\partial_\mu\widetilde{H}_\nu-\partial_\nu\widetilde{H}_\mu=0$ with $\mu$ and $\nu$ across the worldsheet make $B_{1\cdots D}$ harmonic in $u$. Those with $\mu$ across and $\nu$ along make $\widetilde{H}^a$, and so the curls $\epsilon^{ij}\partial_{u^i}B_{j\,b_2\cdots b_D}$, independent of $u$. The rest of $B$, i.e.\ the divergences in $u$ of the $B_{j\,b_2\cdots b_D}$ and the components $B_{ij\,b_3\cdots b_D}$, does not enter Eq.~\eqref{eq:Htilde components}. By Stokes' theorem, the flux of $\sqrt{-\gamma}\,\widetilde{H}^a$ through the disc $r<\rstar$ is $(-1)^a\oint_{r=\rstar}du^j\,B_{j\,b_2\cdots b_D}$, with the integral in the direction of increasing $\varphi$.

For $B_{\rm sing}$, the harmonic $k\geq1$ of $B_{{\rm sing}\,1\cdots D}$ at $r=\rstar$ is of order $k$, as that of $\vartheta_{\rm sing}$. At first order, only its harmonic $k=1$ thus contributes inside the tube. It is continued linearly in $u$, and Eq.~\eqref{eq:Htilde components} gives a uniform $\widetilde{H}^i_{\rm sing}$. The curls of the $B_{{\rm sing}\,j\,b_2\cdots b_D}$ are constant on each $\sigma$, and give a uniform $\widetilde{H}^a_{\rm sing}$, equal to $(-1)^a/(\pi\rstar^2\sqrt{-\gamma})$ times the integral of $B_{{\rm sing}\,j\,b_2\cdots b_D}\,du^j$ along the circle $r=\rstar$. This integral is that of $B$ minus that of $B_{\rm reg}$. For the integral of $B$, we use the $B$ of Eq.~\eqref{eq:whole action dualised}. Inside the disc $r<\rstar$, it differs from the continued $B$. By Eq.~\eqref{eq:duality relation}, its $\widetilde{H}$ is regular at $X$, where $R$ vanishes, so that this $B$ is regular in the disc. Stokes' theorem thus relates its integral along the circle to the flux of $\widetilde{H}^a=-\sqrt{2}R^2\mathcal{J}^a/\eta$ through the disc. Similarly, the integral of $B_{\rm reg}$ is related to the flux of $\widetilde{H}^a_{\rm reg}$. Both fluxes are of first order, and so is $\widetilde{H}^a_{\rm sing}$.

The corrections to this continuation at higher order in $\rstar/L$ come from the worldsheet derivatives and the curvature in Eq.~\eqref{eq:tilde H in adaptive coord}, and from the metric that lowers the index of $\widetilde{H}$. The equations of motion $\partial_\mu\widetilde{H}_\nu-\partial_\nu\widetilde{H}_\mu=0$ keep their form; only the expression of $\widetilde{H}$ in terms of $B$ changes. As $B_{\rm reg}$ is continued as itself, the corrections act only on $B_{\rm sing}$. To find their order, we choose the gauge of $B_{\rm sing}$ at $r\geq\rstar$. At zeroth order, Eq.~\eqref{eq:H tilde sing} gives there the field of a straight string, $\widetilde{H}_{{\rm sing}\,\mu}=-\sqrt{2}F^2\partial_\mu\Theta/\eta$. Since $\Theta$ does not depend on $\sigma$, its components along the worldsheet vanish. By Eq.~\eqref{eq:Htilde components}, it is given by a $B_{\rm sing}$ whose only component is $B_{{\rm sing}\,1\cdots D}=b(\sigma,r)$, with $\partial_rb=-\sqrt{2}\,n\sqrt{-\gamma}F^2/(\eta r)$. Since $\widetilde{H}$ fixes $B$ up to a gauge transformation, we take $B_{\rm sing}$ at $r\geq\rstar$ to be this one at zeroth order, so that its other components start at first order. The continuation is built from $B_{\rm sing}$ at $r=\rstar$. In this gauge, its zeroth-order part there is $b(\sigma,\rstar)$, of harmonic $k=0$, and the integrals of the $B_{{\rm sing}\,j\,b_2\cdots b_D}$ along the circle start at first order. With the rest of $B_{\rm sing}$ also taken to start at first order, the zeroth-order part of the continued $B_{\rm sing}$ is $b(\sigma,\rstar)$, the part dual to the winding, continued as a constant on each $\sigma$, and nothing else. It is a function of $\sigma$ alone, which in general varies along the worldsheet. Its derivatives along the worldsheet, however, do not enter Eq.~\eqref{eq:tilde H in adaptive coord}, since $B_{1\cdots D}$ already carries all the $D$ worldsheet indices. It thus gives no $\widetilde{H}$, even with the corrections kept. The corrections act only on the parts of the continued $B_{\rm sing}$ of first order and higher, and change $\widetilde{H}$ inside the tube at second order. Since $\widetilde{H}$ is gauge invariant, this holds in any gauge. As $\widetilde{H}$ inside the tube has no zeroth-order part, the terms in $H^2$ of Eq.~\eqref{def:Gamma_ws} change at third order, and those in $(H^2)^2$ at fifth order.

\subsection{Order $N$ needs $N-1$}\label{app:order N}
Let $X$, $a_{\rm loc}$ and $B$ at $r\geq\rstar$ be given, and change $\vartheta$ and $a_{\rm ext}$ inside the tube by an amount of order $N$. In $\Gamma_{\rm w.s.}$, they enter through $S_{\rm loc}$, $S_{\rm mix}$ and $S_{\rm w.s.}$, and through the last term of Eq.~\eqref{eq:R_ext theta action dualised}, to which the Kalb--Ramond coupling and the term in $\widetilde{H}^\rho\partial_\rho(\vartheta+\Theta)$ sum by Eq.~\eqref{eq:cylinder term}. The solution solves the equations of motion inside the tube up to the translation term, and the continuity of $\partial_r\vartheta$ at $r=\rstar$ is the equation of motion of the value of $\vartheta$ there (appendix~\ref{app:fields inside the tube}). The variation of $\Gamma_{\rm w.s.}$ linear in the change thus vanishes, except for two parts. The first comes from the translation term, which drops out for a change obeying Eq.~\eqref{eq:leaving X translation untouched}. For a change not obeying it, it gives terms of order $N+1$, since the $c^i$ are of first order. The second comes from the value of $a_{\rm ext}$ at $r=\rstar$, which is set by the solution of Eq.~\eqref{eq:eom for R_ext}, and not by an equation of motion from $\Gamma_{\rm w.s.}$. Varying $S_{\rm w.s.}$ with this value gives
\begin{equation}\label{eq:a_ext at rstar variation}
    -2\rstar\int d^D\!\sigma\sqrt{-\gamma}\int d\varphi\;\mathcal{D}\,\frac{\partial R_{\rm ext}}{\partial r}\,\delta a_{\rm ext}\bigg|_{r=\rstar}~.
\end{equation}
The integral over $\varphi$ pairs the harmonic $k$ of $\delta a_{\rm ext}$ with that of $\mathcal{D}\,\partial_rR_{\rm ext}$, which is of order $k$. A change of order $N$ in the harmonic $k$ of $a_{\rm ext}$ at $r=\rstar$ thus changes $\Gamma_{\rm w.s.}$ at order $N+k$. The terms quadratic in the change are of order $2N$.

The change also alters $B_{\rm sing}$, in two ways. First, by the equality (\emph{b}), $\vartheta_{\rm sing}$ at $r\geq\rstar$ depends, harmonic by harmonic, on the coefficients of $r^{-k}$ of $\vartheta$ near $r=\rstar$. A change of $\vartheta$ of order $N$ thus changes $B_{\rm sing}$ at $r\geq\rstar$ at order $N$, and so the continued components $B_{{\rm sing}\,1\cdots D}$ through their values at $r=\rstar$. Second, the integrals of the $B_{{\rm sing}\,j\,b_2\cdots b_D}$ along the circle $r=\rstar$, which fix the continued curls, are those of $B$ minus those of $B_{\rm reg}$ (appendix~\ref{app:continuation}). The latter stay fixed. The former are related to the flux of $-\sqrt{2}R^2\mathcal{J}^a/\eta$ through the disc $r<\rstar$, which a change of $R$ and $\vartheta$ of order $N$ changes only at order $N+1$, since $\mathcal{J}_a$ is of first order and its change carries a worldsheet derivative. These changes of $B_{\rm sing}$ reach $\Gamma_{\rm w.s.}$ through the Kalb--Ramond coupling and through the integral over $r<\rstar$ in Eq.~\eqref{def:Gamma_ws}.

The Kalb--Ramond coupling is $-2\sqrt{2}\,\pi n\eta\int d^D\!\sigma\,B_{1\cdots D}$ at $u=0$, and sees $B_{\rm sing}$ only through its average over the circle $r=\rstar$ (\S~\ref{sec:power counting}). In a normal frame with $\Omega_a=0$ at the $\sigma$ considered, Eqs.~\eqref{eq:Htilde components} and \eqref{eq:H tilde sing} give at $r\geq\rstar$, up to worldsheet derivatives,
\begin{equation}\label{eq:B_sing average radial}
    \frac{\partial\langle B_{{\rm sing}\,1\cdots D}\rangle_r}{\partial r}=-\frac{\sqrt{2}\sqrt{-\gamma}}{\eta\,r}\left\langle\mathcal{D}\left[R_{\rm ext}^2\,\frac{\partial\left(\vartheta_{\rm sing}+\Theta\right)}{\partial\varphi}+\left(R_{\rm ext}^2-\eta^2\right)\frac{\partial\vartheta_{\rm reg}}{\partial\varphi}\right]\right\rangle_r~,
\end{equation}
where $\langle\cdots\rangle_r$ is the average over the circle of radius $r$. Integrating it gives $\langle B_{{\rm sing}\,1\cdots D}\rangle_r$ up to a constant, which is analytic at $u=0$ and is absorbed into $B_{\rm reg}$. At leading order in $1/m_s^2$, $R_{\rm ext}^2=\eta^2$, and only $\vartheta_{\rm sing}$ enters the right-hand side. A change of $\vartheta_{\rm sing}$ of order $N$ enters it with a further factor of first order, since $\partial_\varphi$ removes its harmonic $k=0$, and its harmonic $k\geq1$ enters only with the harmonic $k$ of $\mathcal{D}$, which is of order $k$. The change of the coupling is thus of order $N+1$ at least.

At leading order in $1/m_s^2$, the integral over $r<\rstar$ in Eq.~\eqref{def:Gamma_ws} changes by
\begin{equation}\label{eq:inner integral change}
    -\int_{r<\rstar}\!d^{D+2}x\left(\widetilde{H}_\rho\,\delta\widetilde{H}^\rho+\sqrt{2}\,\eta\,\delta\widetilde{H}^\rho\,\partial_\rho\vartheta+\sqrt{2}\,\eta\,\delta\widetilde{H}^\rho\,\partial_\rho\Theta\right)~,
\end{equation}
with $\delta\widetilde{H}$ the induced change of $\widetilde{H}$, of order $N$ at least. The first two terms are of order $N+1$ at least, since $\widetilde{H}$ and $\partial_\rho\vartheta$ are of first order inside the tube. In a normal frame with $\Omega_a=0$ at the $\sigma$ considered, the third term is
\begin{equation}\label{eq:Theta term circles}
    -\sqrt{2}\,n\eta\int d^D\!\sigma\sqrt{-\gamma}\int_0^{\rstar}\frac{dr}{r}\oint_{|u|=r}du^i\,\delta\widetilde{H}_i~,
\end{equation}
up to terms with the curvature, of order $N+1$ at least. Inside the tube, the continued $B$ solves $\partial_\mu\widetilde{H}_\nu-\partial_\nu\widetilde{H}_\mu=0$ before and after the change, so that $\partial_\mu\delta\widetilde{H}_\nu-\partial_\nu\delta\widetilde{H}_\mu=0$, and the integral along each circle vanishes by Stokes' theorem.

At higher order in $1/m_s^2$, the integrand of Eq.~\eqref{eq:inner integral change} and the equations of motion of $S_{\rm bulk}$ contain more factors of $\widetilde{H}$, which is of first order inside the tube. In Eq.~\eqref{eq:B_sing average radial}, $R_{\rm ext}^2$ differs from $\eta^2$ through $a_{\rm ext}$ at $r\geq\rstar$. It is given by the solution of Eq.~\eqref{eq:eom for R_ext}, in terms of the geometry and of $\vartheta$ at $r\geq\rstar$ through $\mathcal{J}_a$ and $\partial_{u^i}\vartheta$. Without curvature, its terms linear in $\mathcal{J}_a$ and $\partial_{u^i}\vartheta$ come from $2\,\partial_{u^i}\Theta\,\partial_{u^i}\vartheta=2n\,\partial_\varphi\vartheta/r^2$ (appendix~\ref{app:bulk outside the tube}), which has no harmonic $k=0$. Its other terms with $\vartheta$ are at least quadratic in $\mathcal{J}_a$ and $\partial_{u^i}\vartheta$, or carry a factor of $\mathbf{K}$. A change of $\vartheta$ at $r\geq\rstar$ of order $N$ thus changes $a_{{\rm ext}\,k}$ there at order $N$ at least for $k\geq1$, and at order $N+1$ at least for $k=0$. With this, the change of $B_{\rm sing}$ still changes $\Gamma_{\rm w.s.}$ only at order $N+1$ at least.

In conclusion, $\Gamma_{\rm w.s.}$ through order $N\geq1$ needs $\vartheta$ and $a_{\rm ext}$ inside the tube, including their values at $r=\rstar$, through order $N-1$, and $a_{{\rm ext}\,0}$ at $r=\rstar$ through order $N$. The latter is given by the solution of Eq.~\eqref{eq:eom for R_ext}, in terms of the geometry and of $\vartheta$ at $r\geq\rstar$. By the previous paragraph, a change of $\vartheta$ at $r\geq\rstar$ of order $N$ changes it only at order $N+1$. Hence $a_{{\rm ext}\,0}$ at $r=\rstar$ through order $N$ needs $\vartheta$ at $r\geq\rstar$ only through order $N-1$, whose singular part is fixed by the solution inside the tube through order $N-1$, by the equality (\emph{b}).

The solution inside the tube is the one for $a_{\rm loc}=0$ plus a response to $a_{\rm loc}$. In the equations of motion, the response is driven by the terms of $S_{\rm loc}+S_{\rm mix}$ that depend on $\vartheta$ or $a_{\rm ext}$. Every term of $S_{\rm loc}$ contains $a_{\rm loc}$, of first order, and depends on $\vartheta$ only through $\mathcal{J}_a$ and $\partial_{u^i}\vartheta$, of first order at least. Its terms quadratic in them give sources that still contain $\mathcal{J}_a$ or $\partial_{u^i}\vartheta$ besides $a_{\rm loc}$. Its terms linear in them come from $2(2Fa_{\rm loc}+a_{\rm loc}^2)\,\partial_{u^i}\Theta\,\partial_{u^i}\vartheta$. Since $2Fa_{\rm loc}+a_{\rm loc}^2$ depends on $u$ only through $r$, while $\partial_{u^i}\Theta$ points along $\partial_{u^i}\varphi$ and $\partial_{u^i}\partial_{u^i}\Theta=0$ at $u\neq0$, the source they produce is proportional to $\partial_{u^i}[\mathcal{D}(2Fa_{\rm loc}+a_{\rm loc}^2)\,\partial_{u^i}\Theta]=(2Fa_{\rm loc}+a_{\rm loc}^2)\,\partial_{u^i}\mathcal{D}\,\partial_{u^i}\Theta$. It carries a factor of $\mathbf{K}$ besides $a_{\rm loc}$. Every term of $S_{\rm mix}$ contains a $\lambda_{0p}$ and $a_{\rm ext}$. Those with no other factor of first order are those of Eq.~\eqref{eq:S_mix quadratic}, which vanish. Each of the others contains, besides a $\lambda_{0p}$ and $a_{\rm ext}$, a further factor of first order at least. Differentiating it with respect to $a_{\rm ext}$ or $\vartheta$ removes one factor of $a_{\rm ext}$, $\mathcal{J}_a$ or $\partial_{u^i}\vartheta$, and leaves a $\lambda_{0p}$ together with another factor of first order at least. The sources of the response are thus of second order, and so is the response. Through the equality (\emph{b}), it changes the harmonic $k=0$ of $\vartheta_{\rm sing}$ at second order, and thus $a_{{\rm ext}\,0}$ at $r=\rstar$ only at third order.

\section{Second-order terms}
\label{app E}
Here we give the details of \S~\ref{sec:ws action second order}. We use the solution inside the tube at $a_{\rm loc}=0$, under the choice of normal frame having $\Omega_a=0$ at the $\sigma$ being considered.

\subsection{Terms of $S_{\rm w.s.}$}\label{app:S_ws second order}
$S_{\rm w.s.}=S_{\rm ext}|_{r<\rstar}$ is Eq.~\eqref{eq:complex phi action in R theta} with $R$ replaced by $R_{\rm ext}=F+a_{\rm ext}$, and with the integral over $u$ restricted to $r<\rstar$. To second order in $\mathbf{K}$,
\begin{equation}\label{eq:D second order}
    \mathcal{D}=1+u^i\kappa_i+\frac{1}{2}\,u^iu^j\mathcal{K}_{ij}+\mathcal{O}(\mathbf{K}^3)~,\qquad\mathcal{K}_{ij}\equiv\kappa_i\kappa_j-K_{iab}{K_j}^{ab}~.
\end{equation}
The terms with $\mathcal{J}_a$ are of second order, so that $G^{ab}=\gamma^{ab}$ suffices in them. The terms with $\mathfrak{D}_aR_{\rm ext}$ are of fourth order at least, since $\mathfrak{D}_aF=0$ and a worldsheet derivative raises the order by one. We substitute the harmonics of $\vartheta$ of Eq.~\eqref{def:theta_k^i1...ik} and those of $a_{\rm ext}$. Integrating over $\varphi$ with $\int d\varphi\,\hat{u}^i\hat{u}^j=\pi\delta^{ij}$, the integrals with an odd number of the $\hat{u}^i$ vanish. The terms linear in $a_{\rm ext}$ without phase gradient are integrated by parts in $u$. By Eq.~\eqref{eq:vortex eq - F(r)},
\begin{equation}\label{eq:tadpole}
\begin{split}
    &-\int_{r<\rstar}\!d^2u\,\mathcal{D}\left[2\delta^{ij}\frac{\partial F}{\partial u^i}\frac{\partial a_{\rm ext}}{\partial u^j}+2\left(V'(F^2)+\frac{n^2}{r^2}\right)F\,a_{\rm ext}\right]\\[3pt]
    &\qquad=2\int_{r<\rstar}\!d^2u\,a_{\rm ext}\delta^{ij}\frac{\partial\mathcal{D}}{\partial u^i}\frac{\partial F}{\partial u^j}-2\rstar F'(\rstar)\int d\varphi\,\mathcal{D}\,a_{\rm ext}\Big|_{r=\rstar}~.
\end{split}
\end{equation}
Through second order, with $a_{{\rm ext}\,1}$ and $\vartheta_1$ of first order, we find
\begin{equation}\label{eq:S_ws second order}
\begin{split}
    S_{\rm w.s.}=&\,\int d^D\!\sigma\sqrt{-\gamma}\,\bigg\{-I_\varepsilon^0(\rstar)-\frac{\mathcal{R}}{4}\,I_\varepsilon^2(\rstar)-2\pi\gamma^{ab}\bar{\mathcal{J}}_a\bar{\mathcal{J}}_b\int_0^{\rstar}\!dr\,rF^2\\[3pt]
    &\,-\pi\int_0^{\rstar}\!dr\,rF^2\left(\frac{\partial\vartheta_{1\,i}}{\partial r}\frac{\partial\vartheta_1^i}{\partial r}+\frac{\tilde{\vartheta}_{1\,i}\tilde{\vartheta}_1^i}{r^2}\right)\\[3pt]
    &\,-\pi\int_0^{\rstar}\!dr\,r\left(\frac{\partial a_{{\rm ext}\,1\,i}}{\partial r}\frac{\partial a_{{\rm ext}\,1}^i}{\partial r}+\frac{\tilde{a}_{{\rm ext}\,1\,i}\tilde{a}_{{\rm ext}\,1}^i}{r^2}+\mathcal{U}\,a_{{\rm ext}\,1\,i}a_{{\rm ext}\,1}^i+\frac{4nF}{r^2}\,\tilde{\vartheta}_{1\,i}a_{{\rm ext}\,1}^i\right)\\[3pt]
    &\,+2\pi\kappa_i\int_0^{\rstar}\!dr\left(rF'a_{{\rm ext}\,1}^i-nF^2\tilde{\vartheta}_1^i\right)\\[3pt]
    &\,-4\pi\rstar F'(\rstar)\,a_{{\rm ext}\,0}(\rstar)-2\pi\rstar^2F'(\rstar)\,\kappa_ia_{{\rm ext}\,1}^i(\rstar)\bigg\}~,
\end{split}
\end{equation}
with $\mathcal{U}$ of Eq.~\eqref{def:U}. Here $\mathcal{R}\equiv{\mathcal{K}_i}^i=\kappa_i\kappa^i-K_{iab}K^{iab}$ is the Ricci scalar of the worldsheet, related to extrinsic curvature by the Gauss equation. It enters through the average of $u^iu^j\mathcal{K}_{ij}/2$ over $\varphi$, which is $r^2\mathcal{R}/4$. In the terms with $\mathcal{J}_a$, we have replaced its $k=0$ harmonic by $\bar{\mathcal{J}}_a$ as they are equal up to third order.

By Eq.~\eqref{def:F profile expansion}, $F'(\rstar)\sim\eta/(m_s^2\rstar^3)$. By Eq.~\eqref{eq:R_ext sol.}, $a_{{\rm ext}\,0}(\rstar)$ is a combination of quantities ($\gamma^{ab}\bar{\mathcal{J}}_a\bar{\mathcal{J}}_b$ and $\delta^{ij}\partial_{u^i}\vartheta\,\partial_{u^j}\vartheta$) of second order times $\eta/m_s^2$. Similarly, $a_{{\rm ext}\,1}(\rstar)\sim\eta\,m_s^{-2}\,(\vartheta_1(\rstar)/r)/r$ is a quantity of first order times $\eta/(m_s^2\rstar)$. The last two terms of Eq.~\eqref{eq:S_ws second order} are thus quantities of second order times $\eta^2\rstar^2(m_s\rstar)^{-4}$, and we drop them.

\subsection{Coupling to the worldsheet}\label{app:coupling second order}
The Kalb--Ramond coupling is $-2\sqrt{2}\,\pi n\eta\int d^D\!\sigma\,B_{1\cdots D}|_{u=0}$ (appendix~\ref{app:order N}). By Eq.~\eqref{eq:Htilde components}, up to worldsheet derivatives,
\begin{equation}\label{eq:Theta term disc}
\begin{split}
    -\sqrt{2}\,\eta\int_{r<\rstar}\!d^{D+2}x\,\widetilde{H}^\rho\partial_\rho\Theta=&\,\sqrt{2}\,\eta\int d^D\!\sigma\int_{r<\rstar}\!d^2u\,\epsilon^{ij}\frac{\partial B_{1\cdots D}}{\partial u^j}\frac{\partial\Theta}{\partial u^i}\\[3pt]
    =&\,2\sqrt{2}\,\pi n\eta\int d^D\!\sigma\left(B_{1\cdots D}|_{u=0}-\langle B_{1\cdots D}\rangle\right)~,
\end{split}
\end{equation}
where the last equality uses $\epsilon^{ij}\partial_{u^j}B_{1\cdots D}\,\partial_{u^i}\Theta=-(n/r)\,\partial_rB_{1\cdots D}$. It thus gets summed up with the Kalb--Ramond coupling and gives Eq.~\eqref{eq:coupling to the average}.

As $B_{\rm reg}$ is analytic at $u=0$, $\langle B_{{\rm reg}\,1\cdots D}\rangle=B_{{\rm reg}\,1\cdots D}|_{u=0}+(\rstar^2/4)\,\nabla_\perp^2B_{{\rm reg}\,1\cdots D}|_{u=0}$ up to terms of fourth order, with $\nabla_\perp^2$ being the Laplacian in $u$ as in appendix~\ref{app:reg and sing}. By Eq.~\eqref{def:H tilde reg}, $\partial_{u^i}\widetilde{H}_{{\rm reg}\,j}-\partial_{u^j}\widetilde{H}_{{\rm reg}\,i}=0$. With $\sqrt{-\gamma}\,\mathcal{D}\,\widetilde{H}^i=-\epsilon^{ij}\partial_{u^j}B_{1\cdots D}$ of Eq.~\eqref{eq:Htilde components}, this gives $\delta^{ij}\partial_{u^i}(\mathcal{D}^{-1}\partial_{u^j}B_{{\rm reg}\,1\cdots D})=0$. As $\mathcal{D}=1$ and $\partial_{u^i}\mathcal{D}=\kappa_i$ at $u=0$ by Eq.~\eqref{eq:D second order}, $\nabla_\perp^2B_{{\rm reg}\,1\cdots D}=\kappa^i\partial_{u^i}B_{{\rm reg}\,1\cdots D}$ there. At $u=0$, $\widetilde{H}_{{\rm reg}\,i}=-\sqrt{2}\,\eta\,\bar{\vartheta}_{1\,i}$, so that $\partial_{u^i}B_{{\rm reg}\,1\cdots D}=-\sqrt{2}\,\eta\sqrt{-\gamma}\,\tilde{\bar{\vartheta}}_{1\,i}$, and
\begin{equation}\label{eq:B_reg average}
    \langle B_{{\rm reg}\,1\cdots D}\rangle=B_{{\rm reg}\,1\cdots D}|_{u=0}-\frac{\eta\,\rstar^2\sqrt{-\gamma}}{2\sqrt{2}}\,\kappa^i\tilde{\bar{\vartheta}}_{1\,i}~.
\end{equation}

For $\langle B_{{\rm sing}\,1\cdots D}\rangle$, we use Eq.~\eqref{eq:B_sing average radial}. Since $\vartheta_{\rm sing}=\vartheta-\vartheta_{\rm reg}$, its integrand is $\mathcal{D}[R_{\rm ext}^2\partial_\varphi(\vartheta+\Theta)-\eta^2\partial_\varphi\vartheta_{\rm reg}]$. We expand it through second order and through order $m_s^{-2}$, with Eq.~\eqref{eq:D second order}, with $R_{\rm ext}^2=\eta^2-2\eta^2\partial_\mu(\vartheta+\Theta)\partial^\mu(\vartheta+\Theta)/m_s^2$ from Eq.~\eqref{eq:R_ext sol.}, and with $\partial_\mu(\vartheta+\Theta)\partial^\mu(\vartheta+\Theta)=n^2/r^2+2nr^{-2}\partial_\varphi\vartheta+\delta^{ij}\partial_{u^i}\vartheta\,\partial_{u^j}\vartheta+\gamma^{ab}\bar{\mathcal{J}}_a\bar{\mathcal{J}}_b$ up to third order (appendix~\ref{app:bulk outside the tube}). Of the harmonics of $\vartheta$, only $\vartheta_1$ contributes, through its part of first order. Besides through $\bar{\mathcal{J}}_a$, $\vartheta_0$ enters only through $\partial_{u^i}\vartheta_0$. Yet, the part of $\vartheta_0$ that depends on $u$, i.e.\ $\vartheta_0-\bar{\vartheta}_0$, is of second order. $\vartheta_k$ with $k\geq2$ is of order $k$, and survives the average only together with other factors of harmonic $k$, which are of order $k$ at least. Thus we only consider the contribution of $\vartheta_1$.

At $r\geq\rstar$, $\vartheta$ obeys the equation of motion $\partial_\mu(R_{\rm ext}^2\,\partial^\mu(\vartheta+\Theta))=0$ of appendix~\ref{app:reg and sing}. In the adaptive coordinates, its terms entering the equation through $\mathcal{J}_a$ become of second order due to worldsheet derivatives. In contrast, its terms entering through the transverse derivatives survive, and the harmonic $k=1$ at first order obeys
\begin{equation}\label{eq:theta 1 bulk equation}
    \left(1-\frac{2n^2}{(m_sr)^2}\right)\left(\frac{\partial^2}{\partial r^2}+\frac{1}{r}\frac{\partial}{\partial r}-\frac{1}{r^2}\right)\vartheta_1^i+\frac{4n^2}{m_s^2r^3}\left(\frac{\partial}{\partial r}+\frac{1}{r}\right)\vartheta_1^i=-\frac{n}{r}\left(1-\frac{2n^2}{(m_sr)^2}\right)\tilde{\kappa}^i~.
\end{equation}
Up to terms of order $m_s^{-4}$, its general solution is
\begin{equation}\label{eq:theta 1 bulk}
    \vartheta_1^i=r\,\bar{\vartheta}_1^i\left(1+\frac{4n^2\mathfrak{L}}{(m_sr)^2}\right)+\frac{q^i}{r}-\frac{n}{2}\,\tilde{\kappa}^i\left(r\mathfrak{L}+\frac{2n^2}{m_s^2r}\left(2\mathfrak{L}+\mathfrak{L}^2\right)\right)~,
\end{equation}
with $\mathfrak{L}=\ln(r/\rstar)$ of appendix~\ref{app:translation term}. The terms in $\bar{\vartheta}_1^i$ and in $q^i$ are homogeneous solutions, and the terms in $\tilde{\kappa}^i$ are the particular solution outside the tube. The terms other than $r\bar{\vartheta}_1^i$ are in $\vartheta_{\rm sing}$, and $\vartheta_{\rm reg}=\bar{\vartheta}_0+r\bar{\vartheta}_1^i\hat{u}_i$ at first order. Inserting these into the integrand, averaging over $\varphi$ and integrating in $r$, with the constant absorbed into $B_{\rm reg}$ (appendix~\ref{app:order N}), gives at $r=\rstar$, where $\mathfrak{L}=0$,
\begin{equation}\label{eq:B_sing average}
\begin{split}
    \langle B_{{\rm sing}\,1\cdots D}\rangle=&\,-\frac{\sqrt{2}\,n^3\eta\sqrt{-\gamma}}{(m_s\rstar)^2}-\sqrt{2}\,n\eta\sqrt{-\gamma}\,\rstar^2\left(\frac{\mathcal{R}}{8}-\frac{\kappa_i\kappa^i}{16}\right)\\[3pt]
    &\,-\frac{\sqrt{2}\,n\eta\sqrt{-\gamma}}{(m_s\rstar)^2}\left(2\bar{\vartheta}_{1\,i}q^i+\frac{3n}{2}\,\kappa_i\tilde{q}^i+\frac{q_iq^i}{\rstar^2}\right)~,
\end{split}
\end{equation}
up to terms of third order and of order $m_s^{-4}$.

By Eq.~\eqref{eq:k=1 matching}, $q^i=\beta^i+(n/4)\,\rstar^2\tilde{c}^i(1+\mathcal{O}((m_s\rstar)^{-2}))$, where $\beta^i$ is the coefficient of $r^{-1}$ in the homogeneous part of the solution inside the tube. $\beta^i$ is fixed by the finiteness at $u=0$ and by the matching at $r=\rstar$, and depends linearly on the data of first order there, which have the dimension of an inverse length. As $\beta^i$ has the dimension of a length, the coefficient of this linear relation has the dimension of a squared length. The only length scale of the homogeneous equations is $1/m_s$ of the vortex profile (the matching boundary scale $\rstar$ enters only through the logarithms $\mathfrak{L}$). $\beta^i$ is thus of order $m_s^{-2}$ times a quantity of first order, up to powers of $\ln(m_s\rstar)$, and its terms in Eq.~\eqref{eq:B_sing average} are of order $m_s^{-4}$. We drop them. The term $(n/4)\,\rstar^2\tilde{c}^i$ gives
\begin{equation}\label{eq:B_sing c terms}
    -\sqrt{2}\,n^2\eta\sqrt{-\gamma}\,\frac{\rstar^2}{(m_s\rstar)^2}\left(\frac{\bar{\vartheta}_{1\,i}\tilde{c}^i}{2}-\frac{3n}{8}\,\kappa_ic^i+\frac{n}{16}\,c_ic^i\right)~,
\end{equation}
which vanishes when $c^i=0$, i.e.\ on the equation of motion of $X$ (\S~\ref{sec:string eom}).

With Eqs.~\eqref{eq:B_reg average}, \eqref{eq:B_sing average} and \eqref{eq:B_sing c terms}, Eq.~\eqref{eq:coupling to the average} becomes
\begin{equation}\label{eq:coupling collected}
\begin{split}
    &-2\sqrt{2}\,\pi n\eta\int d^D\!\sigma\,B_{{\rm reg}\,1\cdots D}|_{u=0}\\[3pt]
    &\qquad+4\pi n\eta^2\int d^D\!\sigma\sqrt{-\gamma}\left[\frac{n^3}{(m_s\rstar)^2}+n\rstar^2\left(\frac{\mathcal{R}}{8}-\frac{\kappa_i\kappa^i}{16}\right)+\frac{\rstar^2}{4}\,\kappa^i\tilde{\bar{\vartheta}}_{1\,i}\right]\\[3pt]
    &\qquad+\frac{4\pi n^3\eta^2\rstar^2}{(m_s\rstar)^2}\int d^D\!\sigma\sqrt{-\gamma}\left(\frac{\bar{\vartheta}_{1\,i}\tilde{c}^i}{2}-\frac{3n}{8}\,\kappa_ic^i+\frac{n}{16}\,c_ic^i\right)~.
\end{split}
\end{equation}
Its first term is the Kalb--Ramond coupling of $B_{\rm reg}$ in Eq.~\eqref{eq:Gamma_ws collected}, in the normal frame with $\Omega_a=0$.

\subsection{Field strength inside the tube}\label{app:tube integral second order}
In the normal frame with $\Omega_a=0$, the worldsheet and normal directions decouple in the metric of Eq.~\eqref{eq:metric in adaptive coords - CS}. With $H^2/(2\,(D+1)!)=-\widetilde{H}^\rho\widetilde{H}_\rho/2$, the rest of the integrand over $r<\rstar$ in Eq.~\eqref{def:Gamma_ws} is $-\widetilde{H}^\rho\widetilde{H}_\rho/2-\sqrt{2}\,\eta\,\widetilde{H}^\rho\partial_\rho\vartheta$, the term in $(H^2)^2$ being of fourth order. Recall the $k=0$ harmonic of the components of $\partial_\rho\vartheta$ along the worldsheet is $\bar{\mathcal{J}}_a$, up to third-order terms. Their $k\geq1$ harmonics do not contribute, since they vanish under the angular integration with the uniform $\widetilde{H}$. The terms of the integrand with components along the worldsheet are then written as
\begin{equation}\label{eq:H tilde along terms}
    -\frac{1}{2}\gamma^{ab}\widetilde{H}_a\widetilde{H}_b-\sqrt{2}\,\eta\,\gamma^{ab}\widetilde{H}_a\bar{\mathcal{J}}_b=\eta^2\gamma^{ab}\bar{\mathcal{J}}_a\bar{\mathcal{J}}_b-\frac{1}{2}\gamma^{ab}\left(\widetilde{H}_a+\sqrt{2}\,\eta\,\bar{\mathcal{J}}_a\right)\left(\widetilde{H}_b+\sqrt{2}\,\eta\,\bar{\mathcal{J}}_b\right)~,
\end{equation}
through second order. The uniform $\widetilde{H}_a$ is its flux through the disc $r<\rstar$ divided by $\pi\rstar^2$. By appendix~\ref{app:continuation}, this flux is that of $-\sqrt{2}R^2\mathcal{J}_a/\eta$, so that
\begin{equation}\label{eq:H tilde along}
    \widetilde{H}_a+\sqrt{2}\,\eta\,\bar{\mathcal{J}}_a=-\frac{\sqrt{2}}{\pi\eta\rstar^2}\,\bar{\mathcal{J}}_a\int_{r<\rstar}\!d^2u\left(R^2-\eta^2\right)~.
\end{equation}
These terms thus give
\begin{equation}\label{eq:H tilde along integral}
    \int d^D\!\sigma\sqrt{-\gamma}\,\gamma^{ab}\bar{\mathcal{J}}_a\bar{\mathcal{J}}_b\left[\pi\eta^2\rstar^2-\frac{1}{\pi\eta^2\rstar^2}\left(\int_{r<\rstar}\!d^2u\left(R^2-\eta^2\right)\right)^2\right]~.
\end{equation}
With $R^2-\eta^2\simeq F^2-\eta^2+2Fa_{\rm loc}$, the second term in the brackets has a part without $a_{\rm loc}$. By Eq.~\eqref{def:F profile expansion}, $\int_{r<\rstar}d^2u\,(F^2-\eta^2)\simeq-4\pi n^2\eta^2\ln(m_s\rstar)/m_s^2$, so that this part is of order $\eta^2\rstar^2(m_s\rstar)^{-4}$, up to logarithms, and we drop it. Its parts with $a_{\rm loc}$ are among the terms with the $\lambda_{0p}$ that we leave aside.

For the components across the worldsheet, Eq.~\eqref{eq:Htilde components} gives $\partial_\varphi B_{1\cdots D}=-\sqrt{-\gamma}\,\mathcal{D}\,u_i\widetilde{H}^i$. At $r\geq\rstar$, where $\widetilde{H}_\mu=-\sqrt{2}R_{\rm ext}^2\partial_\mu(\vartheta+\Theta)/\eta$, this is $\sqrt{2}\sqrt{-\gamma}\,F^2u_i\,\partial_r\vartheta_1^i/\eta$ through first order. Inside the tube, $\widetilde{H}^i$ is uniform at first order. As $B$ is continuous at $r=\rstar$,
\begin{equation}\label{eq:H tilde across}
    \widetilde{H}^i=-\frac{\sqrt{2}}{\eta}\,F(\rstar)^2\,\frac{\partial\vartheta_1^i}{\partial r}(\rstar)~.
\end{equation}
With $\int_{r<\rstar}d^2u\,\partial_{u^i}\vartheta=\pi\rstar\,\vartheta_{1\,i}(\rstar)$, the terms $-\widetilde{H}_i\widetilde{H}^i/2-\sqrt{2}\,\eta\,\widetilde{H}^i\partial_{u^i}\vartheta$ give
\begin{equation}\label{eq:H tilde across terms}
    \int d^D\!\sigma\sqrt{-\gamma}\left[2\pi\rstar F^2\,\vartheta_{1\,i}\frac{\partial\vartheta_1^i}{\partial r}-\frac{\pi\rstar^2}{\eta^2}\,F^4\,\frac{\partial\vartheta_{1\,i}}{\partial r}\frac{\partial\vartheta_1^i}{\partial r}\right]_{r=\rstar}~.
\end{equation}

\subsection{Terms quadratic in $\kappa$ and $\bar{\vartheta}_1$}\label{app:quadratic form}
At first order, $a_{{\rm ext}\,1}$ and $\vartheta_1$ inside the tube solve Eqs.~\eqref{eq:k=1 equations}. By Eq.~\eqref{eq:c with curvature}, $c^iI=2n\eta^2\tilde{\bar{\vartheta}}_1^i-M\kappa^i$, with $I$ and $M$ of Eqs.~\eqref{eq:translation variation} and \eqref{def:M}, i.e.\
\begin{equation}\label{eq:c in C}
    c^i=C_\vartheta\,\tilde{\bar{\vartheta}}_1^i+C_\kappa\,\kappa^i~,\qquad C_\vartheta\equiv\frac{2n\eta^2}{I}~,\qquad C_\kappa\equiv-\frac{M}{I}~.
\end{equation}
The sources are thus linear in $\kappa^i$ and $\bar{\vartheta}_1^i$, and so is the solution. We write it with the response functions $A_\kappa(r)$, $A_\vartheta(r)$, $\Phi_\kappa(r)$ and $\Phi_\vartheta(r)$ as
\begin{equation}\label{eq:response functions}
    a_{{\rm ext}\,1}^i=A_\kappa\,\kappa^i+A_\vartheta\,\tilde{\bar{\vartheta}}_1^i~,\qquad\vartheta_1^i=\Phi_\kappa\,\tilde{\kappa}^i+\Phi_\vartheta\,\bar{\vartheta}_1^i~.
\end{equation}
With primes denoting $d/dr$, Eqs.~\eqref{eq:k=1 equations} become
\begin{equation}\label{eq:response equations}
\begin{split}
    \mathcal{A}_1A_\kappa-\frac{2nF}{r^2}\,\Phi_\kappa=&\,\left(1+C_\kappa\right)F'~,\\[3pt]
    -\frac{1}{r}\left(rF^2\Phi_\kappa'\right)'+\frac{F^2}{r^2}\,\Phi_\kappa-\frac{2nF}{r^2}\,A_\kappa=&\,\frac{n}{r}\left(1+C_\kappa\right)F^2~,\\[3pt]
    \mathcal{A}_1A_\vartheta+\frac{2nF}{r^2}\,\Phi_\vartheta=&\,C_\vartheta F'~,\\[3pt]
    -\frac{1}{r}\left(rF^2\Phi_\vartheta'\right)'+\frac{F^2}{r^2}\,\Phi_\vartheta+\frac{2nF}{r^2}\,A_\vartheta=&\,-\frac{n}{r}\,C_\vartheta F^2~,
\end{split}
\end{equation}
with $\mathcal{A}_1$ of Eq.~\eqref{def:A_k}. The response functions are finite at $r=0$. Near $r=\rstar$, by Eq.~\eqref{eq:theta 1 bulk}, the bulk field gives
\begin{equation}\label{eq:response bulk}
    \Phi_\kappa=-\frac{n}{2}\left(r\mathfrak{L}+\frac{2n^2}{m_s^2r}\left(2\mathfrak{L}+\mathfrak{L}^2\right)\right)+\frac{q_\kappa}{r}~,\qquad\Phi_\vartheta=r\left(1+\frac{4n^2\mathfrak{L}}{(m_sr)^2}\right)+\frac{q_\vartheta}{r}~,
\end{equation}
up to terms of order $m_s^{-4}$, where the constants $q_\kappa$ and $q_\vartheta$ give $q^i=q_\kappa\tilde{\kappa}^i+q_\vartheta\bar{\vartheta}_1^i$. There, $A_\kappa\simeq2n\eta\,\Phi_\kappa/(m_sr)^2+d_\kappa\,e^{-m_sr}/\sqrt{m_sr}$ and $A_\vartheta\simeq-2n\eta\,\Phi_\vartheta/(m_sr)^2+d_\vartheta\,e^{-m_sr}/\sqrt{m_sr}$, with constants $d_\kappa$ and $d_\vartheta$ of the decaying terms (\S~\ref{sec:reg and sing}). The response functions inside the tube are matched to these forms in value and in $r$-derivative at $r=\rstar$.

This system is well-posed. For the response to $\kappa^i$, the homogeneous Eqs.~\eqref{eq:response equations} have four solutions, of which three are singular at $r=0$ for $n=k=1$ (\S~\ref{sec:reg and sing}). With their four amplitudes, and with $C_\kappa$, $q_\kappa$ and $d_\kappa$, there are seven constants. The finiteness at $r=0$ sets three amplitudes to zero, and the matching of $A_\kappa$, $\Phi_\kappa$ and their $r$-derivatives at $r=\rstar$ gives four conditions. The system thus determines $C_\kappa$, $q_\kappa$ and $d_\kappa$.

By Eq.~\eqref{eq:response functions}, and as the tilde applied twice gives minus the vector, $a_{{\rm ext}\,1}^i$, $\tilde{\vartheta}_1^i=-\Phi_\kappa\kappa^i+\Phi_\vartheta\tilde{\bar{\vartheta}}_1^i$, their $r$-derivatives and $c^i$ are combinations of $\kappa^i$ and $\tilde{\bar{\vartheta}}_1^i$. The terms quadratic in $\kappa^i$ and $\bar{\vartheta}_1^i$ are those of Eq.~\eqref{eq:S_ws second order} with $a_{{\rm ext}\,1}$ and $\vartheta_1$, Eq.~\eqref{eq:H tilde across terms}, and the terms of Eq.~\eqref{eq:coupling collected} in $\kappa_i\kappa^i$, in $\kappa^i\tilde{\bar{\vartheta}}_{1\,i}$ and with $c^i$. With $\tilde{A}_i\tilde{B}^i=A_iB^i$ and $A_i\tilde{B}^i=-\tilde{A}_iB^i$ (appendix~\ref{app:fields inside the tube}), each of them is a contraction of two such combinations. They thus combine into $\kappa_i\kappa^i$, $\kappa_i\tilde{\bar{\vartheta}}_1^i$ and $\tilde{\bar{\vartheta}}_{1\,i}\tilde{\bar{\vartheta}}_1^i=\bar{\vartheta}_{1\,i}\bar{\vartheta}_1^i$, and a term in $\kappa_i\bar{\vartheta}_1^i$ does not arise. We integrate the terms of Eq.~\eqref{eq:S_ws second order} with $a_{{\rm ext}\,1}$ and $\vartheta_1$ by parts in $r$, and use Eqs.~\eqref{eq:k=1 equations}. With Eq.~\eqref{eq:H tilde across terms}, their contribution to $\mathcal{P}$ is
\begin{equation}\label{eq:quadratic terms combined}
\begin{split}
    &\pi\left(\kappa^i-c^i\right)\int_0^{\rstar}\!dr\left(rF'a_{{\rm ext}\,1\,i}-nF^2\tilde{\vartheta}_{1\,i}\right)\\[3pt]
    &\qquad-\pi\rstar\left[a_{{\rm ext}\,1}^i\frac{\partial a_{{\rm ext}\,1\,i}}{\partial r}-F^2\vartheta_1^i\frac{\partial\vartheta_{1\,i}}{\partial r}+\frac{\rstar F^4}{\eta^2}\,\frac{\partial\vartheta_1^i}{\partial r}\frac{\partial\vartheta_{1\,i}}{\partial r}\right]_{r=\rstar}~.
\end{split}
\end{equation}
Substituting Eq.~\eqref{eq:response functions}, and adding the terms of Eq.~\eqref{eq:coupling collected}, we find the coefficients of Eq.~\eqref{def:P},
\begin{equation}\label{eq:mu kk kt tt}
\begin{split}
    \mu_{\kappa\kappa}=&\,\pi\bigg[-\left(1-C_\kappa\right)\int_0^{\rstar}\!dr\left(rF'A_\kappa+nF^2\Phi_\kappa\right)+\frac{\rstar}{2}\left(\left(A_\kappa^2\right)'-F^2\left(\Phi_\kappa^2\right)'+\frac{2\rstar F^4}{\eta^2}\,{\Phi_\kappa'}^2\right)_{r=\rstar}\\[3pt]
    &\qquad+\frac{n^2\eta^2\rstar^2}{4}-\frac{n^4\eta^2}{4m_s^2}\left(C_\kappa^2-6C_\kappa\right)\bigg]~,\\[3pt]
    \mu_{\kappa\tilde{\vartheta}}=&\,\pi\bigg[-\left(1-C_\kappa\right)\int_0^{\rstar}\!dr\left(rF'A_\vartheta-nF^2\Phi_\vartheta\right)+C_\vartheta\int_0^{\rstar}\!dr\left(rF'A_\kappa+nF^2\Phi_\kappa\right)\\[3pt]
    &\qquad+\rstar\left(\left(A_\kappa A_\vartheta\right)'+F^2\left(\Phi_\kappa\Phi_\vartheta\right)'-\frac{2\rstar F^4}{\eta^2}\,\Phi_\kappa'\Phi_\vartheta'\right)_{r=\rstar}\\[3pt]
    &\qquad-n\eta^2\rstar^2+\frac{n^3\eta^2}{2m_s^2}\left(4C_\kappa+3nC_\vartheta-nC_\kappa C_\vartheta\right)\bigg]~,\\[3pt]
    \mu_{\vartheta\vartheta}=&\,\pi\bigg[C_\vartheta\int_0^{\rstar}\!dr\left(rF'A_\vartheta-nF^2\Phi_\vartheta\right)+\frac{\rstar}{2}\left(\left(A_\vartheta^2\right)'-F^2\left(\Phi_\vartheta^2\right)'+\frac{2\rstar F^4}{\eta^2}\,{\Phi_\vartheta'}^2\right)_{r=\rstar}\\[3pt]
    &\qquad+\frac{n^3\eta^2}{4m_s^2}\left(8C_\vartheta-nC_\vartheta^2\right)\bigg]~.
\end{split}
\end{equation}

\subsection{Reduction by the equation of motion}\label{app:reduction}
By Eq.~\eqref{eq:c in C}, $C_\vartheta=-\Lambda C_\kappa$, with $\Lambda$ of Eq.~\eqref{def:mu perp}. With this, the terms of Eqs.~\eqref{eq:mu kk kt tt} combine in $\mu_\perp$ of Eq.~\eqref{def:mu perp}. The integrals combine into one, and the terms at $r=\rstar$ into those of
\begin{equation}\label{def:A Phi perp}
    A_\perp\equiv A_\vartheta+\Lambda A_\kappa~,\qquad\Phi_\perp\equiv\Phi_\vartheta-\Lambda\Phi_\kappa~.
\end{equation}
The terms of order $m_s^{-2}$ with $C_\vartheta$ and $C_\kappa$ cancel, since
\begin{equation}\label{eq:C terms cancel}
    \left(8C_\vartheta-nC_\vartheta^2\right)+2\Lambda\left(4C_\kappa+3nC_\vartheta-nC_\kappa C_\vartheta\right)-n\Lambda^2\left(C_\kappa^2-6C_\kappa\right)=0
\end{equation}
for $C_\vartheta=-\Lambda C_\kappa$. We thus find
\begin{equation}\label{eq:mu perp}
\begin{split}
    \mu_\perp=&\,\pi\bigg[-\Lambda\int_0^{\rstar}\!dr\left(rF'A_\perp-nF^2\Phi_\perp\right)+\rstar\left(A_\perp A_\perp'-F^2\Phi_\perp\Phi_\perp'+\frac{\rstar F^4}{\eta^2}\,{\Phi_\perp'}^2\right)_{r=\rstar}\\[3pt]
    &\qquad+\frac{n\eta^2\rstar^2}{4}\,\Lambda\left(n\Lambda-4\right)\bigg]~.
\end{split}
\end{equation}
On the equation of motion, $c^i=0$, i.e.\ $\kappa^i=\Lambda\tilde{\bar{\vartheta}}_1^i$, and Eq.~\eqref{eq:response functions} gives $a_{{\rm ext}\,1}^i=A_\perp\tilde{\bar{\vartheta}}_1^i$ and $\vartheta_1^i=\Phi_\perp\bar{\vartheta}_1^i$. $A_\perp$ and $\Phi_\perp$ are thus the responses on the equation of motion.

\subsection{Running of $\mu_\perp$}\label{app:running}
Here we derive Eq.~\eqref{eq:R flow}, for $n=1$. We change $\rstar$ to $\rstar e^s$ at fixed physical field, and keep the terms in $\bar{\vartheta}_{1\,i}\bar{\vartheta}_1^i$ on the equation of motion through order $\eta^2/m_s^2$.

On the equation of motion, $c^i=0$ and $\kappa^i=\Lambda\tilde{\bar{\vartheta}}_1^i$, so that $\tilde{\kappa}^i=-\Lambda\bar{\vartheta}_1^i$, $\kappa_i\tilde{\bar{\vartheta}}_1^i=\Lambda\bar{\vartheta}_{1\,i}\bar{\vartheta}_1^i$ and $\kappa_i\kappa^i=\Lambda^2\bar{\vartheta}_{1\,i}\bar{\vartheta}_1^i$. By Eq.~\eqref{eq:k=1 matching}, $q^i=\beta^i$, which is of order $m_s^{-2}$, up to powers of $\ln(m_s\rstar)$ (appendix~\ref{app:coupling second order}). We write $q^i=q\,\bar{\vartheta}_1^i$. At $r\geq\rstar$, Eq.~\eqref{eq:theta 1 bulk} then gives $\vartheta_1^i=\Phi_\perp\bar{\vartheta}_1^i$, with
\begin{equation}\label{eq:Phi perp bulk}
    \Phi_\perp=r\left(1+\frac{4\mathfrak{L}}{(m_sr)^2}\right)+\frac{q}{r}+\frac{\Lambda}{2}\left(r\mathfrak{L}+\frac{2}{m_s^2r}\left(2\mathfrak{L}+\mathfrak{L}^2\right)\right)~,
\end{equation}
so that, at $r=\rstar$,
\begin{equation}\label{eq:Phi perp at rstar}
    \Phi_\perp=\rstar+\frac{q}{\rstar}~,\qquad\Phi_\perp'=p\left(1+\frac{4}{(m_s\rstar)^2}\right)-\frac{q}{\rstar^2}~,\qquad p\equiv1+\frac{\Lambda}{2}~.
\end{equation}
The change of $\rstar$ changes $\mathfrak{L}$ to $\mathfrak{L}-s$, while $\vartheta_1^i$ stays fixed. Matching the coefficients of $r\mathfrak{L}$, $r$ and $1/r$ in Eq.~\eqref{eq:Phi perp bulk} then gives
\begin{equation}\label{eq:running parameters}
    \frac{d(\Lambda\bar{\vartheta}_1^i)}{ds}=0~,\qquad\frac{d\bar{\vartheta}_1^i}{ds}=\frac{\Lambda}{2}\,\bar{\vartheta}_1^i~,\qquad\frac{d(q\bar{\vartheta}_1^i)}{ds}=\frac{4+2\Lambda}{m_s^2}\,\bar{\vartheta}_1^i~,
\end{equation}
and the coefficients of $\mathfrak{L}/r$ and $\mathfrak{L}^2/r$ agree with these. The first two relations give Eqs.~\eqref{eq:running}.

At $m_s\rstar\gg1$, the integral in Eq.~\eqref{eq:mu perp} is dominated by $1/m_s\ll r<\rstar$, where $F=\eta$ and $\Phi_\perp=r(1+\Lambda\mathfrak{L}/2)$ at leading order. It is $-\eta^2\rstar^2(1/2-\Lambda/8)$. By Eq.~\eqref{eq:Phi perp at rstar}, the terms at $r=\rstar$ with $\Phi_\perp$ are $-\eta^2\rstar^2p$ and $\eta^2\rstar^2p^2$, and the term with $A_\perp$ is smaller by a factor of order $(m_s\rstar)^{-4}$. Eq.~\eqref{eq:mu perp} thus gives $\mu_\perp\simeq(3\pi/8)\,\eta^2\Lambda^2\rstar^2$, the first term of Eq.~\eqref{eq:mu perp form}.

We now find the running of $S_{\rm bulk}$. At $r>\rstar$, $\widetilde{H}_\mu=-\sqrt{2}R_{\rm ext}^2\partial_\mu(\vartheta+\Theta)/\eta$ and Eq.~\eqref{eq:R_ext sol.} make the integrand of $S_{\rm bulk}$ equal to $\eta^2\partial_\mu(\vartheta+\Theta)\partial^\mu(\vartheta+\Theta)-3\eta^2(\partial_\mu(\vartheta+\Theta)\partial^\mu(\vartheta+\Theta))^2/m_s^2$, through order $m_s^{-2}$. Inside the tube, the uniform $\widetilde{H}^i$ of Eq.~\eqref{eq:H tilde across} gives the term $(\pi\rstar^2F^4/\eta^2)\,{\Phi_\perp'}^2\bar{\vartheta}_{1\,i}\bar{\vartheta}_1^i$ at $r=\rstar$, per unit worldsheet volume. In a normal frame with $\Omega_a=0$, $\partial_\mu(\vartheta+\Theta)\partial^\mu(\vartheta+\Theta)=1/r^2+2r^{-2}\partial_\varphi\vartheta+\delta^{ij}\partial_{u^i}\vartheta\,\partial_{u^j}\vartheta$ in this sector, and $\mathcal{D}=1+u^i\kappa_i$, its second-order part giving terms in $\mathcal{R}$ only. The averages over $\varphi$ of $\delta^{ij}\partial_{u^i}\vartheta_1\partial_{u^j}\vartheta_1$, $(\partial_\varphi\vartheta_1)^2$ and $u^i\kappa_i\partial_\varphi\vartheta_1$ are $({\Phi_\perp'}^2+\Phi_\perp^2/r^2)/2$, $\Phi_\perp^2/2$ and $\Lambda r\Phi_\perp/2$, times $\bar{\vartheta}_{1\,i}\bar{\vartheta}_1^i$. At $r=\rstar$, the terms in $\bar{\vartheta}_{1\,i}\bar{\vartheta}_1^i$ of the integrand of $S_{\rm bulk}$, multiplied by $\mathcal{D}$ and averaged over $\varphi$, are then
\begin{equation}\label{eq:bulk integrand at rstar}
    \eta^2\bar{\vartheta}_{1\,i}\bar{\vartheta}_1^i\left[\frac{p^2+1}{2}+\Lambda+\frac{1}{(m_s\rstar)^2}\left(p^2-9-6\Lambda+\frac{\Lambda}{2}\,m_s^2q\right)\right]~.
\end{equation}
At fixed physical field, the integral over $r>\rstar$ changes by $-2\pi\rstar^2$ times Eq.~\eqref{eq:bulk integrand at rstar}, per unit $s$. With Eqs.~\eqref{eq:Phi perp at rstar}, \eqref{eq:running parameters} and $F(\rstar)^4=\eta^4(1-4/(m_s\rstar)^2)$, the two parts sum to
\begin{equation}\label{eq:dSbulk}
    \frac{dS_{\rm bulk}}{ds}=\pi\eta^2\int d^D\!\sigma\sqrt{-\gamma}\,\bar{\vartheta}_{1\,i}\bar{\vartheta}_1^i\left[\frac{3\Lambda^2}{4}\,\rstar^2+\frac{1}{m_s^2}\left(8+6\Lambda-\frac{\Lambda^2}{2}-2\Lambda m_s^2q\right)\right]~.
\end{equation}

The change of $\rstar$ also moves the part of $B_{\rm sing}$ constant in $r$ into $B_{\rm reg}$, so that, at fixed $r$, $dB_{{\rm reg}\,1\cdots D}/ds$ equals $-\partial_s\langle B_{{\rm sing}\,1\cdots D}\rangle_r$. We integrate Eq.~\eqref{eq:B_sing average radial} as in appendix~\ref{app:coupling second order}, but at general $r$. On the equation of motion, the terms of $\langle B_{{\rm sing}\,1\cdots D}\rangle_r$ in $\bar{\vartheta}_{1\,i}\bar{\vartheta}_1^i$ are, besides terms proportional to $r^2$,
\begin{equation}\label{eq:B_sing r on shell}
    -\sqrt{2}\,\eta\sqrt{-\gamma}\,\bar{\vartheta}_{1\,i}\bar{\vartheta}_1^i\left[\frac{\Lambda q}{2}\,\mathfrak{L}-\frac{1}{m_s^2}\left(4\mathfrak{L}+\Lambda\mathfrak{L}\left(4+\mathfrak{L}\right)+\Lambda^2\left(\frac{\mathfrak{L}}{4}+\frac{\mathfrak{L}^2}{2}+\frac{\mathfrak{L}^3}{6}\right)\right)\right]~.
\end{equation}
The terms proportional to $r^2$ change by terms that vanish at $u=0$. With $\partial_s\mathfrak{L}=-1$ and Eqs.~\eqref{eq:running parameters}, the terms in $\mathfrak{L}$ and $\mathfrak{L}^2$ cancel in the change of Eq.~\eqref{eq:B_sing r on shell}, as required for the change of $B_{\rm reg}$ to be regular at $u=0$. The term in $\Lambda q\mathfrak{L}$ is needed for this cancellation. The coupling to $B_{\rm reg}$ thus changes by
\begin{equation}\label{eq:dBreg}
    \frac{d}{ds}\left(-2\sqrt{2}\,\pi\eta\int d^D\!\sigma\,B_{{\rm reg}\,1\cdots D}\right)=-\frac{4\pi\eta^2}{m_s^2}\int d^D\!\sigma\sqrt{-\gamma}\,\bar{\vartheta}_{1\,i}\bar{\vartheta}_1^i\left(4+4\Lambda+\frac{\Lambda^2}{4}-\frac{\Lambda}{2}\,m_s^2q\right)~.
\end{equation}

By Eqs.~\eqref{eq:running parameters}, $\Lambda^2\bar{\vartheta}_{1\,i}\bar{\vartheta}_1^i$ does not run. With Eq.~\eqref{eq:mu perp form}, the term in $\mu_\perp$ of Eq.~\eqref{eq:Gamma_ws reduced} changes by
\begin{equation}\label{eq:dmuperp}
    \frac{d}{ds}\left(-\int d^D\!\sigma\sqrt{-\gamma}\,\mu_\perp\bar{\vartheta}_{1\,i}\bar{\vartheta}_1^i\right)=-\pi\eta^2\int d^D\!\sigma\sqrt{-\gamma}\,\bar{\vartheta}_{1\,i}\bar{\vartheta}_1^i\left[\frac{3\Lambda^2}{4}\,\rstar^2+\frac{1}{m_s^2}\left(\frac{d\mathsf{R}}{ds}+\Lambda\mathsf{R}\right)\right]~.
\end{equation}
The other terms of $\Gamma_{\rm w.s.}$ do not contribute to this sector on the equation of motion. In the sum of Eqs.~\eqref{eq:dSbulk}, \eqref{eq:dBreg} and \eqref{eq:dmuperp}, the terms in $\rstar^2$ cancel, and so do the terms with $q$. The rest cancels if and only if Eq.~\eqref{eq:R flow} holds. With $d\Lambda/ds=-\Lambda^2/2$, Eq.~\eqref{eq:R solution} is its general solution, as $\Lambda^2$ solves the homogeneous equation.

\section{Vortex (n=1)}
\label{app F}

Here we give the details of \S~\ref{sec:string eom}. For the numbers, we take $n=1$ and the potential of Eq.~\eqref{def:example V}.

\subsection{Vortex profile}\label{app:coreprofile}
For the potential of Eq.~\eqref{def:example V}, $V'(F^2)=\lambda(F^2-\eta^2)$ and $m_s^2=2\lambda\eta^2$. With $n=1$, and in units with $\eta=m_s=1$, Eq.~\eqref{eq:vortex eq - F(r)} reads
\begin{equation}\label{eq:vortex eq n=1}
    F''+\frac{F'}{r}-\frac{F}{r^2}-\frac{1}{2}\left(F^2-1\right)F=0~,
\end{equation}
with $F(0)=0$ and $F\rightarrow1$ as $r\rightarrow\infty$. The numerical solution has $c_{\rm V}=0.4124$ in Eq.~\eqref{eq:F small r}, and at large $r$ it follows $F=1-r^{-2}-\tfrac{9}{2}\,r^{-4}+\mathcal{O}(r^{-6})$ of Eq.~\eqref{def:F profile expansion}.

\subsection{Translation of the string}\label{app:translation variation}
At first order and $a_{\rm loc}=0$, the terms of the action with $a_{{\rm ext}\,1}$ and $\vartheta_1$ inside the tube are those of Eq.~\eqref{eq:a theta quad action} quadratic in them, and those from the term $u^i\kappa_i$ of $\mathcal{D}$ that give the sources $\kappa^iF'$ and $(n/r)F^2\tilde{\kappa}^i$ in Eqs.~\eqref{eq:k=1 equations}. After the integral over $\varphi$ and integrations by parts in $r$, their variation is
\begin{equation}\label{eq:translation variation interior}
\begin{split}
    -2\pi\int d^D\!\sigma\sqrt{-\gamma}\int_0^{\rstar}\!dr\,r&\left[\left(\mathcal{A}_1a^i_{{\rm ext}\,1}+\frac{2nF}{r^2}\,\tilde{\vartheta}^i_1-\kappa^iF'\right)\delta a_{{\rm ext}\,1\,i}\right.\\[3pt]
    &\left.+\left(-\frac{1}{r}\frac{\partial}{\partial r}\left(rF^2\frac{\partial\vartheta^i_1}{\partial r}\right)+\frac{F^2}{r^2}\,\vartheta^i_1-\frac{2nF}{r^2}\,\tilde{a}^i_{{\rm ext}\,1}-\frac{n}{r}F^2\tilde{\kappa}^i\right)\delta\vartheta_{1\,i}\right]
\end{split}
\end{equation}
plus terms at $r=\rstar$. By Eqs.~\eqref{eq:k=1 equations}, the brackets are $c^iF'$ and $(n/r)F^2\tilde{c}^i$. With $\delta a^i_{{\rm ext}\,1}=-F'\varepsilon^i$, $\delta\vartheta^i_1=-(n/r)\tilde{\varepsilon}^i$ and $\tilde{c}_i\tilde{\varepsilon}^i=c_i\varepsilon^i$ (appendix~\ref{app:fields inside the tube}), Eq.~\eqref{eq:translation variation interior} gives Eq.~\eqref{eq:translation variation}.

The terms at $r=\rstar$ do not vanish. Among them, the term $F^2\delta^{ij}\partial_{u^i}\vartheta\,\partial_{u^j}\vartheta$ of Eq.~\eqref{eq:a theta quad action} gives $-2\pi\int d^D\!\sigma\sqrt{-\gamma}\,[rF^2\,\partial_r\vartheta^i_1\,\delta\vartheta_{1\,i}]_{r=\rstar}$, which is of the same order as Eq.~\eqref{eq:translation variation}, since $\delta\vartheta_1^i=-(n/\rstar)\tilde{\varepsilon}^i\neq0$ there. The change of $a_{\rm ext}$ and $\vartheta$ also extends to $r>\rstar$. There, their equations of motion hold without the translation term, and the variation of the action reduces to terms at $r=\rstar$. By the continuity of $a_{\rm ext}$, $\vartheta$ and their radial derivatives, these are the terms from inside with the opposite sign. The two cancel, and $\delta S$ is given by Eq.~\eqref{eq:translation variation}.

\subsection{Core tension}\label{app:core tension}
Multiplying Eq.~\eqref{eq:vortex eq - F(r)} by $r^2F'$ gives $d[r^2F'^2-n^2F^2-r^2V(F^2)]/dr=-2rV(F^2)$. Integrating it from $r=0$ gives, for any radius $R$,
\begin{equation}\label{eq:Derrick}
    \int_{r<R}\!d^2u\,V(F^2)=\pi\left[n^2F(R)^2-R^2F'(R)^2+R^2\,V\!\left(F(R)^2\right)\right]~.
\end{equation}
This is the Derrick identity of the vortex. As $R\rightarrow\infty$, it gives $\int\!d^2u\,V=\pi n^2\eta^2$. At $R=\rstar$, expanding the potential around $\eta^2$ and using Eq.~\eqref{def:F profile expansion} gives $\int_{r<\rstar}\!d^2u\,V=\pi n^2\eta^2[1-n^2/(m_s\rstar)^2]$, up to terms of order $\eta^2(m_s\rstar)^{-4}$. Since $I_\varepsilon^0(\rstar)=2\pi I+\int_{r<\rstar}d^2u\,V$, Eq.~\eqref{def:M} then gives $2\pi M=I_\varepsilon^0(\rstar)-2\pi n^2\eta^2-\pi n^4\eta^2/(m_s\rstar)^2$. Meanwhile, Eq.~\eqref{def:mu core} reads
\begin{equation}\label{eq:mu core tail}
    \mucore(\rstar)=I_\varepsilon^0(\rstar)+2\pi\int_{\rstar}^\infty\!dr\,r\left(\mathcal{E}_{\rm T}-\frac{n^2\eta^2}{r^2}\right)~,
\end{equation}
with $\mathcal{E}_{\rm T}$ of Eq.~\eqref{eq:coreaction_frozen}. By Eq.~\eqref{def:F profile expansion}, the integrand is $-n^4\eta^2/(m_s^2r^3)$ at leading order, so that $\mucore(\rstar)=I_\varepsilon^0(\rstar)-\pi n^4\eta^2/(m_s\rstar)^2$. Hence $2\pi M=\mucore(\rstar)-2\pi n^2\eta^2$. Directly from Eqs.~\eqref{def:M} and \eqref{def:F profile expansion}, $dM/d\ln\rstar=n^2F(\rstar)^2+\rstar^2F'(\rstar)^2+2n^4\eta^2/(m_s\rstar)^2=n^2\eta^2$.

For $n=1$, the profile of appendix~\ref{app:coreprofile} gives
\begin{equation}\label{eq:mu core n=1}
    \lim_{L\rightarrow\infty}\left[\frac{I_\varepsilon^0(L)}{2\pi\eta^2}-\ln(m_sL)\right]=0.0343~,
\end{equation}
so that $\mucore(\rstar)=2\pi\eta^2[\ln(m_s\rstar)+0.0343]$ and $M=\eta^2[\ln(m_s\rstar)-0.9657]$.

\end{document}